\documentclass[a4paper,aps,pre,reprint,superscriptaddress,showpacs,showkeys,floatfix,amsmath,amssymb,longbibliography]{revtex4-2}

\usepackage{graphicx}
\usepackage{dcolumn}
\usepackage{bm}
\usepackage{float}
\usepackage[hidelinks]{hyperref}
\usepackage{booktabs}

\usepackage{xcolor}
\usepackage{accents}
\usepackage{ragged2e}
\usepackage{comment}
\usepackage{seqsplit}

\usepackage[paperwidth=210mm,paperheight=297mm,centering,hmargin=2cm,vmargin=2.5cm]{geometry}

\usepackage{cellspace}
\graphicspath{{img/}}

\begin{document}

\title{oxDNA3: Introducing sequence-dependent curvature and elasticity\\into a coarse-grained DNA model}

\author{Andrea Bonato}
\affiliation{Department of Physics, SUPA, University of Strathclyde, Glasgow, UK}
\affiliation{School of Physics and Astronomy, SUPA, University of Edinburgh, Edinburgh, UK}
\author{Thomas E.\ Ouldridge}
\affiliation{Centre for Synthetic Biology, Department of Bioengineering, Imperial College London, UK}
\author{Ard A.\ Louis}
\affiliation{Rudolf Peierls Centre for Theoretical Physics, University of Oxford, UK}
\author{Jonathan P.\ K.\ Doye}
\affiliation{Physical and Theoretical Chemistry Laboratory, Department of Chemistry, University of Oxford, South Parks Road, Oxford, UK}
\author{Lorenzo Rovigatti}
\affiliation{Department of Physics, Sapienza University of Rome, Italy}
\author{Michael Matthies}
\affiliation{Department of Bioscience, Technical University Munich, Germany}
\author{Oliver Henrich}
\email{oliver.henrich@strath.ac.uk}
\affiliation{Department of Physics, SUPA, University of Strathclyde, Glasgow, UK}

\keywords{Coarse-grained molecular dynamics, physics-based models, DNA nanotechnology, biomolecular interactions}

\pacs{05.10.-a, 45.10.-b, 87.14.gk, 87.15.A-, 87.15.ap}

\begin{abstract}
\noindent DNA sequence encodes not only genetic information but also structural and mechanical information through sequence-dependent variations in duplex geometry and elasticity. These variations give rise to intrinsic curvature, heterogeneous flexibility and sequence-specific responses to mechanical stress that play important roles in genome organisation, protein-DNA interactions and DNA nanotechnology. Existing coarse-grained DNA models generally capture thermodynamics and large-scale mechanics well, but are rarely explicitly designed to reproduce the sequence dependence of DNA shape and elasticity.
Here we introduce oxDNA3, a coarse-grained DNA model that incorporates sequence-dependent structure and mechanics into the oxDNA framework. Guided by atomistically informed predictions from cgNA+, experimental measurements and nearest-neighbour thermodynamics, we introduce physically motivated sequence-dependent interactions that generate variations in local geometry and elasticity without imposing target structures through external restraints. The resulting model reproduces sequence-dependent roll, tilt, twist and rise, captures sequence-specific intrinsic curvature and elastic heterogeneity, and yields persistence lengths consistent with experimental measurements while largely retaining the thermodynamic accuracy and computational efficiency of previous oxDNA models. oxDNA3 provides a unified description of DNA thermodynamics, structure and mechanics across multiple length scales, extending the applicability of coarse-grained simulations to problems where sequence-dependent DNA shape and elasticity are central.
\end{abstract}

\maketitle

\section{Introduction}

\noindent The structure and mechanics of nucleic acids emerge from the interplay between local base chemistry and long-range polymer physics. Although DNA is often represented as a regular B-form double helix, it is now well established that its equilibrium structure and elastic response depend sensitively on nucleotide sequence \cite{olson_dna_1998}. Individual base-pair steps exhibit distinct preferences for helical coordinates such as roll, tilt and twist, leading to sequence-dependent variations in local geometry. These local structural biases accumulate over longer distances and can generate intrinsic curvature, bending anisotropy, sequence-dependent flexibility and heterogeneous torsional response. Such effects play important roles in nucleosome organisation \cite{Zhurkin85, freeman_dna_2014}, DNA-protein recognition \cite{rohs_role_2009, rohs_origins_2010}, gene regulation \cite{reymer_sequencedependent_2018, Kim18,Basu22} and the architectural organisation of genomes \cite{misteli_self_2020}. They are also increasingly relevant to the design and behaviour of DNA nanostructures \cite{Iric2018, Chandrasekhar2026}, where local sequence choices can influence global shape, assembly pathways and mechanical stability.

A longstanding challenge in nucleic-acid modelling is to describe these sequence-dependent structural and mechanical properties while simultaneously retaining an accurate representation of thermodynamics and large-scale conformational behaviour. Atomistic molecular dynamics simulations \cite{ivani_parmbsc1_2016} can provide detailed information on DNA structure and elasticity, but the accessible system sizes and timescales remain limited for many problems involving large nucleoprotein complexes, DNA condensation, self-assembly or DNA nanotechnology. At the opposite extreme, continuum elastic models \cite{Bustamante94,marko_stretching_1995,MorozNelson1997} efficiently capture polymer-scale behaviour but cannot resolve the molecular origins of sequence-dependent structure. Coarse-grained approaches occupy an intermediate position, seeking to combine molecular resolution with computational efficiency.

A variety of coarse-grained models of nucleic acids have therefore been developed. Models such as Martini \cite{Uusitilo15} emphasise compatibility with biomolecular environments including proteins and membranes, while nucleotide-level models such as 3SPN \cite{Hinckley13,Freeman14} explicitly represent DNA structure, mechanics and hybridisation. At higher levels of abstraction, mrDNA \cite{Maffeo20} incorporates models at multiple levels of resolution and, like the Martini DNA model, requires harmonic interactions to obtain the helical structure of DNA. Other approaches, including the cgNA family of models \cite{Petkeviciute14,Sharma23,Sharma23b,sharma_sequencedependent_2026} focus specifically on sequence-dependent duplex geometry and elasticity by parameterising harmonic descriptions directly from atomistic simulation data. These approaches have been recently extended to include systematically coarse-grained multi-resolution models of DNA \cite{skoruppa_systematic_2025} and DNA-protein interactions \cite{skoruppa_theoretical_2026}, and have each proven successful within their respective domains, reflecting different compromises between structural resolution, thermodynamic realism and computational cost.

In this work we focus on the oxDNA family of coarse-grained models. oxDNA represents each nucleotide as a rigid body with interactions that describe the backbone connectivity, hydrogen bonding, stacking, cross-stacking, coaxial stacking, excluded volume and screened electrostatics. The model was originally developed to reproduce the thermodynamics, structure and mechanics associated with duplex formation \cite{ouldridge_structural_2011} and has since become widely used in DNA nanotechnology \cite{Sharma17,Benson18,Benson19,Snodin19,Vetturini25}, self-assembly \cite{Snodin16,saha_modular_2025} and systems involving applications of strand displacement \cite{Khara18,walbrun_singlemolecule_2024}. Subsequent developments introduced sequence-dependent thermodynamics \cite{sulc_sequencedependent_2012}, improved duplex geometry and an implicit treatment of salt-dependent electrostatics \cite{snodin_introducing_2015}, while preserving the computational efficiency required for large-scale simulations.  The model has also been extended to incorporate simple interactions with proteins \cite{procyk_coarsegrained_2021}, and to include DNA damage in the form of thymine dimers \cite{lim_interplay_2022}.   

The oxDNA framework has also been adapted to develop a model for RNA \cite{sulc_nucleotidelevel_2014}, which has been used to study strand displacement~\cite{Sulc15} and RNA nanotechnology~\cite{elonen_algorithmic_2022,tran_genetic_2025}. More recently a hybrid DNA-RNA model has been developed \cite{ratajczyk_coarsegrained_2024}, which was able to successfully capture the strong effects of sequence on the kinetics of DNA–RNA strand  displacement observed in experiment~\cite{ratajczyk_controlling_2025}.

In parallel, a range of simulation packages \cite{Rovigatti15,henrich_coarse_2018,poppleton_oxdna_2023,krueger_fitting_2026} and design workflows \cite{suma_tacoxdna_2019,poppleton_design_2020,sengar_primer_2021,poppleton_oxdnaorg_2021,poppleton_oxdna_2023,bohlin_design_2022} include the oxDNA family of models.  These developments have facilitated widespread usage of oxDNA, particularly within the DNA nanotechnology community.

Despite these successes, an important limitation remains. While current versions of oxDNA  include  sequence dependent energetic interactions, they do not explicitly include sequence-specific differences in geometry and elasticity.  Nucleotides of different chemical classes share the same effective geometry, and structural features such as intrinsic curvature, sequence-dependent roll, tilt and twist, groove variation, and heterogeneous bending stiffness have not been explicit parameterisation targets in the development of the model. Consequently, while current versions of oxDNA reproduce many average mechanical properties of DNA, they cannot fully address phenomena that depend directly on sequence-specific structure and elasticity. Examples include intrinsic DNA bending, sequence-dependent cyclisation \cite{Vafabakhsh12b}, aspects of nucleosome positioning and the mechanical component of protein-DNA recognition.
On length scales well above the persistence length, DNA is well described as a homogeneous worm-like chain. At the base-pair to helical-turn scale, where most biological deformations occur, its mechanics depend strongly on sequence \cite{marin-gonzalez_molecular_2021}. Individual motifs can differ markedly. For instance A-tracts combine intrinsic curvature with high local stiffness, pyrimidine–purine steps -- notably TpA -- act as flexible hinges, whereas CpG-rich regions are comparatively rigid \cite{marin-gonzalez_molecular_2021,biswas_impact_2023}. These differences originate in the balance between base-pairing, base-stacking and backbone interactions \cite{chen_mechanical_2023}. They affect the free energy cost of DNA looping and cyclisation, help determine nucleosome positioning and favour nucleosome formation on flexible sequences and nucleosome-depleted regions at rigid ones \cite{biswas_impact_2023}. Sequence also sets the structural polymorphism of the duplex, which underlies recognition by ligands and proteins \cite{darosa_sequencedependent_2021}. Because protein binding often deforms DNA, recognition has a mechanical component. The sequence-dependent deformation energy adds to the chemical readout of the sequence \cite{biswas_impact_2023,harris_physical_2026}. Systematic, large-scale simulations now map this sequence dependence at the oligomer level, and show that the local sequence context modulates the stiffness of individual steps \cite{battistini_hexabc_2026}.

The objective of this work is  to introduce sequence-dependent structure and elasticity into the oxDNA framework while maintaining the successful thermodynamic description and computational efficiency of previous versions. To achieve this goal, we extend the model in several ways. We introduce distinct effective geometries for purine and pyrimidine nucleotides, incorporate interaction parameters that depend on the flanking sequence, redesign the cross-stacking interaction to control sequence-dependent roll, and introduce sequence-dependent modulation of structural and elastic properties derived from helical-coordinate statistics. Parameterisation is guided by a combination of thermodynamic information from the SantaLucia nearest-neighbour model \cite{SantaLucia04}, experimentally measured mechanical properties and structural predictions from cgNA+ \cite{Sharma23, sharma_sequencedependent_2026}, which provide a compact representation of sequence-dependent DNA geometry and elasticity inferred from atomistic simulations.

The resulting model, oxDNA3, combines thermodynamic accuracy with a substantially improved representation of sequence-dependent DNA structure and mechanics. We show that the model reproduces sequence-dependent variations in helical coordinates, generates realistic intrinsic curvature and elastic heterogeneity, captures experimentally relevant persistence lengths, and retains the robust thermodynamic behaviour that has underpinned previous generations of oxDNA. These features extend the applicability of the model towards biological and biophysical problems where sequence-dependent DNA shape and mechanics are central, while preserving its usefulness for large-scale simulations and DNA nanotechnology applications.

The paper is organised as follows. In Sec.~\ref{sec:oxdna3_model} we describe the design of oxDNA3, in particular how we map from the atomistic to coarse-grained representation and how various interactions were modified from oxDNA2 to feature sequence-specific curvature and elasticity. In Sec.~\ref{sec:parametrisation} we outline our parameterisation strategy and workflow, define the cost function used in the training, describe the numerical optimisation procedure, the algorithms used and the resulting optimisation framework. In Sec.~\ref{sec:single_stranded_dna} we present results for single-stranded DNA, focussing primarily on stacking behaviour, whereas in Sec.~\ref{sec:double_stranded_dna} we consider double-stranded DNA, in particular the transition temperature of duplex formation, the duplex geometry in terms of helical coordinates and further observables, including the pitch length, groove widths, persistence lengths and elastic moduli. We also compare oxDNA3 directly to DNA origami structures obtained from cryo-EM. In Sec.~\ref{sec:discussion_conclusions} we summarise the properties of the oxDNA3 model and discuss its features in context with other results. Further details of the model and results are provided as Supplementary Data.

\section{Materials and Methods}\label{sec:materials_methods}

\subsection{oxDNA3 Model}\label{sec:oxdna3_model}

\begin{figure}[htbp!]
\centering
\includegraphics[width=0.45\textwidth]{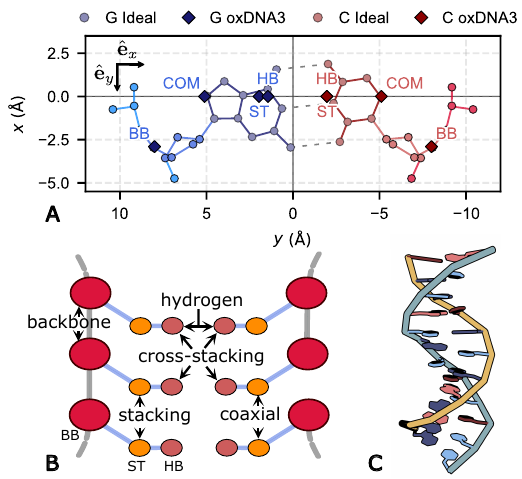}
\caption{(A) An ideal oxDNA3 base pair overlaid on ideal nucleotide atomic coordinates, projected onto the $x$–$y$ plane. Base atoms come from the Tsukuba standard reference geometry; sugar and phosphate atoms come from the Arnott fibre B-DNA model~\cite{chandrasekaran_arnott_1996} (generated with 3DNA~\cite{lu_3dna_2003}; see Supplemental Data Sec.~\ref{Ssec:phosphate_mapping}). $\hat{\textbf e}_x$ and $\hat{\textbf e}_y$ are the oxDNA base and binormal vectors. (B) Schematic diagram of the backbone, hydrogen-bonding, stacking, cross-stacking and coaxial-stacking interactions. The model also has excluded-volume and Debye–H\"uckel electrostatic interactions, which are not shown. (C) Rendering of a snapshot from an oxDNA3 simulation, using a mapping to atomic coordinates as in panel A. BB, backbone site; COM, centre of mass; ST, stacking site; HB, hydrogen-bonding site.}
\label{fig:oxdna3_sketch}
\end{figure}

\subsubsection{Overview}\label{sec:overview}

\noindent oxDNA3 is designed to capture the correct thermodynamics of DNA duplex formation and accurate structural and mechanical properties of ssDNA and B-form dsDNA in a three-dimensional, dynamical, coarse-grained representation. These objectives lend themselves to a top-down approach where an appropriate functional form for the model potential is chosen and then parameterised to reproduce structural and thermodynamic properties. However, since oxDNA3 has also been fitted to finer-grained all-atom force fields via cgNA+, it incorporates additional features that are more generally found in bottom-up models.

oxDNA3 belongs to the category of rigid-base models where each nucleotide, consisting of the nucleobase and the sugar-phosphate group, is described  by a single rigid body with a position and an orientation. Each nucleotide has a specified base identity and interacts with its neighbours in the strands through specific interactions for backbone connectivity and stacking. Non-neighbouring nucleotides interact through pairwise potentials for hydrogen bonding, cross-stacking, coaxial stacking, excluded volume and electrostatics. All interactions depend on the relative positions and orientations of the nucleotides, with distances being measured with respect to three sites, namely the backbone, stacking and hydrogen-bonding sites.
A schematic diagram outlining some of these interactions as well as a sketch of an ideal oxDNA3 duplex and base pair geometry overlaid on the standard reference geometry of the Tsukuba convention \cite{olson_standard_2001} are shown in Fig.~\ref{fig:oxdna3_sketch}. The exact form of the oxDNA3 potential is rather involved. Thus, we provide the full details in Supplementary Data Sec. \ref{Ssec:oxdna3_potential}.

Compared to oxDNA2, the oxDNA3 model has been modified in a number of ways to enable sequence-specific structure and elasticity to be accurately captured. First, the nucleotide geometry has been modified to account for the different size of purines and pyrimidines (see Sec.~\ref{sec:oxdna3_nucleotide}).

Second, rather than depending solely on the sequence of the two interacting nucleotides, many interaction parameters are now modulated by the sequence of the flanking nucleotides.
Depending on the exact interaction this change results in a dependence on tetramer sequences, or on dual base steps (one base step on the Watson strand, the other on the Crick strand). These changes were made for: the equilibrium distance and stiffness of the FENE backbone, the collision diameters and cutoffs in the excluded volume interaction, the equilibrium distances and cutoffs in the radial modulation factors of the stacking interaction as well as the stiffness and ranges in their angular counterparts, and equivalent parameters in the cross-stacking interaction. We adopted this tetramer-dependent parameter formulation only after establishing that relying solely on the types of the two directly interacting nucleotides was insufficient to accurately capture the target structural properties (see Fig.~\ref{Sfig:internal_coords_oxdna2_vs_oxdna3}).

Third, the cross-stacking interaction has been redesigned. In order to allow for the modulation of roll angles between two consecutive base pairs in a hybridised duplex (see Sec.~\ref{sec:helical_coordinates}), we introduced a dependence on the polarity of the interacting strands: two cross-stacking nucleotides interact differently depending on whether they are in the $3'$ or in the $5'$ direction of the two interacting strands (see Sec.~\ref{sec:roll_xstk}).

Fourth, in oxDNA3 the strength of the coaxial-stacking depends on the types of nucleotides stacked across a nick, and the model now allows $3'3'$- and $5'5'$-blunt-end stacking (see Sec.~\ref{sec:coaxialstacking}).

Finally, the hydrogen bonding interaction has been re-parameterised to simultaneously fit the model to sequence-dependent thermodynamic, structural and mechanical data (see Sec.~\ref{sec:roll_xstk}). The alignment of the base normals carries in oxDNA3 also a dependence on the base-pair type.
The implicit electrostatic interaction in oxDNA3 is identical to its oxDNA2 counterpart.


For a complete list of the parameters targeted to modulate specific helical coordinates, and the stage of the parameterisation procedure at which this modulation was introduced (see Sec.~\ref{sec:parametrisation}), we refer the reader to Supplementary Data Sec. \ref{Ssec:oxdna3_potential} and \ref{Ssec:parameter_treatment}.

\subsubsection{Atomistic-to-Coarse-Grained Mapping}\label{sec:oxdna3_nucleotide}

\noindent The fundamental building blocks of DNA and RNA are the purine and pyrimidine nucleobases.   
Purine bases such as adenine and guanine contain a 6-membered pyrimidine and a 5-membered imidazole rings fused together.
Pyrimidine bases such as cytosine and thymine (or uracil in RNA) are slightly smaller as they contain just one 6-membered pyrimidine ring.
The complementary nucleobases adenine and thymine as well as guanine and cytosine can form purine-pyrimidine base pairs with very similar geometry.

As in oxDNA2, a nucleotide in oxDNA3 is described by four sites, namely the notional centre of mass (COM) and three sites that are used as reference points for the stacking (ST), hydrogen bonding (HB) and backbone (BB) interaction.  However, unlike in oxDNA2, some of them differ in purine and pyrimidine bases to reflect the different size of the nucleobases.

These four sites move together as a rigid body, and define a nucleotide reference frame with orthonormal basis vectors $\hat{\bm{e}}_x$, $\hat{\bm{e}}_y$ and $\hat{\bm{e}}_z$.  
$\hat{\bm{e}}_x$ points from the COM to the hydrogen bonding site,
$\hat{\bm{e}}_y$ is the orthogonal vector in the plane defined by COM, HB and BB sites (positive in the direction from the COM to the BB site), and $\hat{\bm{e}}_z = \hat{\bm{e}}_x \times \hat{\bm{e}}_y$ defines the plane of the base.
These basis vectors are normalised to one oxDNA length unit, which corresponds to 8.518\,\text{\r{A}}, as in the other versions of the model.

The precise coordinates of all interaction sites relative to the COM are given in Table~\ref{tab:site_coordinates}. An overlay of these interaction sites with the coordinates of atoms in an idealised base pair is given in Fig. \ref{fig:oxdna3_sketch}A.

\begin{table*}[ht!]
    \centering
    \caption{Coordinates of the oxDNA3 interaction sites relative to the nucleotide COM for purine (R) and pyrimidine (Y) bases. Coordinates are given in the nucleotide reference frame defined by $\hat{\bm{e}}_x$, $\hat{\bm{e}}_y$, and $\hat{\bm{e}}_z$.}
    \label{tab:site_coordinates}
    \begin{tabular}{lcc}
        \toprule
        Site & Purine (R) & Pyrimidine (Y) \\
        \midrule
        Backbone (BB)
        & $\Delta_{\mathrm{COM,R-BB}}
           = -0.34\,\hat{\bm{e}}_x + 0.3408\,\hat{\bm{e}}_y$
        & \hspace*{0.75cm}$\Delta_{\mathrm{COM,Y-BB}}
           = -0.34\,\hat{\bm{e}}_x + 0.3408\,\hat{\bm{e}}_y$ \\[0.5ex]

        Stacking (ST)
        & $\Delta_{\mathrm{COM,R-ST}}
           = 0.37\,\hat{\bm{e}}_x$
        & $\Delta_{\mathrm{COM,Y-ST}}
           = 0.37\,\hat{\bm{e}}_x$ \\[0.5ex]

        Hydrogen bonding (HB)
        & $\Delta_{\mathrm{COM,R-HB}}
           = 0.43\,\hat{\bm{e}}_x$
        & $\Delta_{\mathrm{COM,Y-HB}}
           = 0.37\,\hat{\bm{e}}_x$ \\
        \bottomrule
    \end{tabular}
\end{table*}

The backbone-site coordinates relative to the COM are identical to those in oxDNA2, while the stacking and hydrogen-bonding sites have been adjusted. These adjustments allow purine and pyrimidine bases to behave differently, and allow the model to better capture the magnitude of propeller twist, which arises from a competition between optimal stacking and hydrogen-bonding geometries.

We emphasise that these sites only serve as reference positions for the relative orientations and distances of the nucleotides by which the idealised, effective interactions are defined. In addition, the COM of the oxDNA3 nucleotides does not coincide with the COM of atomistic nucleotides.

\subsubsection{Helical Coordinates}\label{sec:helical_coordinates}

\noindent The Tsukuba convention \cite{olson_standard_2001} uses the positions of key atoms to establish a specific, right-handed reference frame for each individual base, base pair and base pair step. 
These reference frames serve as the basis for the consistent calculation of 12 key coordinates that describe the overall helical structure of nucleic acids. These are split into intra-base-pair coordinates, which quantify the relative alignment and orientation of two bases within the same base pair: shear, stretch and stagger (translations) and buckle, propeller and opening (rotations), and inter-base-pair coordinates describing the transformation between consecutive base pair frames: shift, slide and rise (translations) and tilt, roll and twist (rotations).

To calculate the helical parameters of a system with atomistic resolution~\cite{Sharma23b}, we first calculate, for each oxDNA nucleotide in a simulated duplex, the rigid-body transformation that best superimposes the corresponding idealised base coordinates onto the nucleotide (as in Fig.~\ref{fig:oxdna3_sketch}A).
Having accounted for the flipping of bases in one of the strands relative to the other, these base frames are used to define a mid-base-pair frame that is an effective average of the individual base frames.  
Intra-base-pair coordinates are calculated using the relative properties of the base frames, and inter-base-pair coordinates are calculated using the relative properties of the mid-base-pair frames.
The complete details of these calculations are provided in Supplementary Data Sec.~\ref{Ssec:tsukuba}.

Beyond enabling the computation of helical coordinates, mapping oxDNA nucleotides onto ideal atomic coordinates (Fig.~\ref{fig:oxdna3_sketch}A) permits the bases in a simulated configuration to be rendered as aromatic rings, as illustrated in Fig.~\ref{fig:oxdna3_sketch}C and adopted throughout the manuscript.

\subsubsection{The Helical Coordinates `Roll', `Tilt' and `Twist' and Their Modulation in oxDNA3}\label{sec:roll_xstk}

\noindent Among the twelve helical coordinates defined by the Tsukuba convention, the inter-base-pair rotations roll, tilt and twist are the most important determinants of sequence-dependent DNA structure and mechanics.
Twist is the rotation around the helical axis, roll is the rotation of a nucleotide around the axis from the centre of the helix toward the backbone, and tilt is the rotation around the third axis that is perpendicular to the two previous ones. 

Variations in these coordinates control intrinsic curvature, bending anisotropy and torsional elasticity, all of which contribute directly to experimentally observable properties such as persistence lengths and sequence-induced bending. By contrast, other helical coordinates, such as shear, shift or stagger, exhibit smaller sequence-dependent effects on large-scale duplex mechanics and were therefore not targeted explicitly during parameterisation. Therefore, oxDNA3 was designed primarily to reproduce the sequence-dependent means and fluctuations of roll, tilt and twist, together with the mean rise.

A central challenge is that these coordinates should emerge naturally from the physical interactions responsible for duplex formation, rather than from harmonic constraints that bias the system towards a predetermined structure. Consequently, we sought to identify interaction terms within oxDNA whose modification could produce realistic sequence-dependent behaviour.

\begin{figure}[htbp!]
\centering
\includegraphics[width=0.495\textwidth]{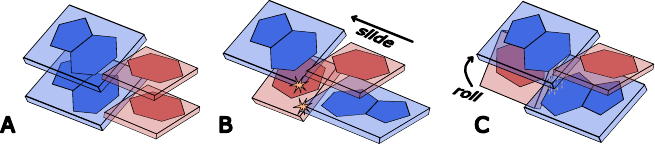}
\caption{(A) Two base pairs with identical propeller twist. (B) In a purine-pyrimidine base step positive slide and zero roll can prevent a steric clash between the purine bases. (C) An alternative way to accommodate the purine bases is zero or small negative slide and positive roll.}
\label{fig:roll_slide}
\end{figure}

Previous studies have suggested that sequence-dependent roll originates largely from the interplay between propeller twist and steric interactions within purine-pyrimidine steps ~\cite{calladine_understanding_2004}. In propeller-twisted base pairs, diagonally opposed purines can approach each other closely across a base-pair step. DNA can relieve the resulting steric conflict either through lateral displacement (slide) or by adopting positive roll (see Fig.~\ref{fig:roll_slide}), which allows the purines to stack more favourably across the diagonal.

\begin{figure}[htbp!]
\centering
\includegraphics[width=0.495\textwidth]{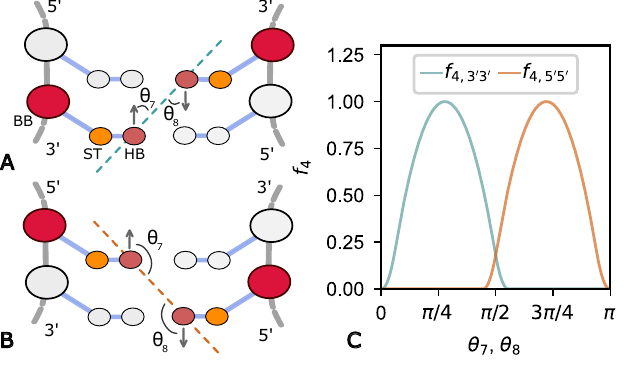}
\caption{New asymmetric cross-stacking interaction in oxDNA3. (A,B) Two cross-stacked nucleotides interact differently depending on whether they are closer towards the $3'$- or $5'$-end of the DNA strand. (C) The equilibrium angles in the $f_4(\theta_7)$ and $f_4(\theta_8)$ modulation factors differ in $3'3'$- and $5'5'$-direction and are close to $\pi/4$ and $3\pi/4$, respectively. This is used to break the symmetry in the cross-stacking interaction and introduces a dependence on polarity. See Figure~\ref{fig:angles_and_vectors} and Refs. \cite{ouldridge_coarsegrained_2011,ouldridge_structural_2011} for a definition of these angles.}
\label{fig:asymm_crst_stk_fun_fo_scheme}
\end{figure}

Capturing this mechanism required two modifications. First, the nucleotide geometry and the relative stiffness of the orientational interactions that favour face-to-face alignment of hydrogen-bonded bases and coplanar stacking of neighbouring bases were adjusted so that oxDNA3 produces a more realistic average propeller twist than oxDNA2. This change was introduced as a preconditioning step and was not itself the subject of detailed fitting (see Sec. \ref{sec:parameter_workflow}). Second, the cross-stacking interaction was redesigned and strengthened relative to oxDNA2. The new interaction distinguishes between the 3'3'- and 5'5'-diagonals of a base-pair step (see Fig.~\ref{fig:asymm_crst_stk_fun_fo_scheme}) and carries a strong sequence dependence that includes the identities of the flanking bases. This modification enhances the preference for favourable diagonal purine stacking and therefore provides a physically motivated mechanism for generating sequence-dependent positive roll angles. The equilibrium angles and strengths of the asymmetric cross-stacking interaction were subsequently fitted to reproduce the mean roll angles predicted by cgNA+.

Furthermore, the stiffness of the orientational component of the stacking interaction governing the alignment of the normals of stacked bases provides a handle to modulate the local bending stiffness of the duplex. We therefore introduced a tetramer-dependent modulation of this stiffness and fitted it to reproduce the sequence-dependent variation in the standard deviations of roll and tilt from cgNA+ (see Sec. \ref{sec:parameter_workflow}).

\begin{figure}[htbp!]
\centering
\includegraphics[width=0.495\textwidth]{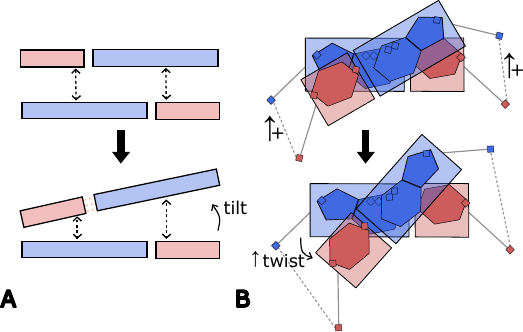}
\caption{Regulating tilt and twist in oxDNA3. (A) Non-zero tilt is introduced by making the stacking equilibrium distance asymmetric across complementary base-pair steps. (B) Twist angles are regulated by modulating the backbone equilibrium distance.}
\label{fig:tilt_twist}
\end{figure}

Non-zero tilt arises when the effective rise of a base-pair step differs between the two strands of the duplex (see Fig.~\ref{fig:tilt_twist} A). To introduce this mechanism into oxDNA3, we broke the strand-complementarity symmetry of the stacking interaction by allowing different equilibrium stacking distances and interaction strengths on the two strands. This asymmetry generates equilibrium tilt angles while maintaining the correct average rise. To accommodate the modified equilibrium stacking distances, we also made the excluded-volume interactions between the bases of bonded nucleotides tetramer dependent and parameterised them accordingly.

The twist angle is determined primarily by the geometric competition between base stacking and the length constraint imposed by the sugar-phosphate backbone (see Fig.~\ref{fig:tilt_twist} B). For a given stacking separation, changes in the preferred backbone length alter the degree to which the duplex must wind in order to satisfy both interactions simultaneously.

We therefore used the equilibrium length of the backbone interaction as the principal control parameter for sequence-dependent twist, while excluded-volume parameters also influence twist indirectly through steric effects.
In addition, the stiffness of the backbone interaction provides a convenient handle for tuning torsional elasticity. Both quantities were made tetramer-dependent and fitted to reproduce the sequence-dependent mean twist and twist fluctuations. Prior to this fitting procedure, the average backbone stiffness was adjusted as a preconditioning step to recover realistic torsional persistence lengths.

Overall, these modifications provide physically motivated control over the principal structural and mechanical degrees of freedom of duplex DNA. Roll is regulated predominantly through sequence-dependent cross-stacking and realistic propeller twist, tilt through asymmetric stacking geometries, and twist through the balance between stacking and backbone constraints. Other model changes that were introduced solely to establish a realistic structural baseline, such as the adjustment of propeller twist and the increase in the overall importance of cross-stacking, were applied prior to fitting and should be viewed as preconditioning steps rather than fitted observables. The functional form of the new interactions are provided in Supplementary Data Sec. \ref{Ssec:interactions}.

\subsubsection{Coaxial Stacking Interaction}\label{sec:coaxialstacking}

\noindent Coaxial stacking describes the tendency of nucleobases belonging to separate DNA segments to stack across a discontinuity in the backbone, such as a nick, gap or duplex junction. Although not required for the formation of a continuous duplex, coaxial stacking provides an important source of thermodynamic stabilisation and plays a central role in the assembly and structure of many DNA nanotechnology systems, including nicked duplexes, multi-arm junctions and tiled assemblies.

In oxDNA2, the coaxial-stacking interaction was sequence independent and acted only across conventional $3'$-$5'$ strand continuations. While this description captures the average stabilising effect of coaxial stacking, experimental studies have shown that stacking across strand junctions depends strongly on sequence and can differ substantially between base-step identities. Moreover, blunt-ended DNA duplexes are known to exhibit favourable terminal stacking interactions that contribute to duplex association and higher-order assembly.

To account for these effects, oxDNA3 introduces two modifications. First, the strength of the coaxial-stacking interaction depends on the identities of the nucleotides stacked across the junction. Rather than introducing an independent set of parameters, we exploit the close physical relationship between coaxial stacking and conventional base stacking and derive the sequence dependence directly from the stacking interaction. In this way, base steps that are strongly stacked within a strand also tend to form stronger coaxial-stacking contacts across a nick.

Second, the interaction has been generalised to allow stacking between two $3'$-termini or two $5'$-termini. This extension enables the description of blunt-end stacking and therefore the reversible association of duplexes through terminal base stacking. Such interactions are important in many self-assembled DNA systems and contribute to the stability of duplex aggregates, crystals and nanostructures.

These modifications preserve the physical interpretation of the original oxDNA coaxial-stacking interaction while extending its applicability to sequence-dependent and end-to-end stacking phenomena. Full details of the functional form and parameterisation are provided in Supplementary Data Sec. \ref{Ssec:oxdna3_potential} and \ref{Ssec:further_results}.

\subsection{Parameterisation Strategy}\label{sec:parametrisation}

\subsubsection{Overview of the Parameterisation Workflow}

\noindent The aim of the oxDNA3 parameterisation is to reproduce both the thermodynamic properties of duplex formation and the sequence-dependent structural and mechanical behaviour of double-stranded DNA. Achieving this requires simultaneously capturing local equilibrium geometry, local elastic fluctuations and long-range mechanical properties while retaining the computational efficiency of the oxDNA framework. To this end, the parameterisation combines information from three complementary sources: the SantaLucia nearest-neighbour model, the cgNA+ model and experimental measurements of DNA elasticity.

The SantaLucia nearest-neighbour model provides the thermodynamic reference used to constrain duplex stability and melting behaviour.
The interaction modifications described in Sec.~\ref{sec:roll_xstk} provide largely independent control over roll, tilt, rise and twist, allowing these observables to be targeted during optimisation while reducing parameter degeneracy. 
Sequence-dependent equilibrium structures and local mechanical fluctuations are obtained from the cgNA+ model, which provides an atomistically informed description of DNA geometry and elasticity. Finally, experimentally determined bending and torsional persistence lengths are used to constrain the overall magnitude of long-range flexibility. While the cgNA+ model captures local sequence-dependent trends, atomistic force fields are known to overestimate DNA stiffness in some regimes. Consequently, local sequence-dependent behaviour is taken from cgNA+, whereas long-range elastic properties are constrained separately using experimental measurements.

The parameterisation procedure consists of four stages. First, selected sequence-independent parameters are preconditioned to establish realistic baseline values of propeller twist, cross-stacking interactions and torsional stiffness. Second, sequence-dependent geometric parameters are optimised to reproduce the targeted helical-coordinate statistics predicted by cgNA+. Third, thermodynamic parameters are optimised against duplex melting temperatures obtained from the SantaLucia nearest-neighbour model. Finally, the geometric and thermodynamic optimisation stages are iterated until convergence and the resulting model is validated against structural, mechanical and thermodynamic observables that were not explicitly included in the fitting process. The relationship between the optimised parameters and their targeted observables is summarised in Table \ref{Stab:parameters} while the individual optimisation stages and their associated parameter sets are described in the following sections.

\subsubsection{Thermodynamic Cost Function}\label{sec:thermocost}

SantaLucia's nearest-neighbour (NN) model \cite{SantaLucia04} predicts DNA duplex stability and melting temperatures, i.e. the transition temperature of duplex formation, using thermodynamic parameters for the entropy and enthalpy changes associated with the formation of base-pair stacks and the initiation of duplex stems. It takes into account sequence, salt concentration and certain structural motifs such as strand nicks, mismatches and overhangs, and is the basis of widely-used structure prediction tools such as Nupack~\cite{Dirks07}.

As in previous oxDNA models, our thermodynamic cost function is based on the deviation of oxDNA3 from the nearest-neighbour model's predictions. More specifically, we minimise the mean squared error (MSE) of the melting temperatures between SantaLucia's prediction $T_{\text{NN}}$ and our calculated melting temperature $T_{\text{ox}}$,
\begin{equation}
C_{\Gamma}(\{S\}) = \sum^3_{i=1}\frac{1}{L_i} \sum_{j=1}^{L_{i}} \left( T_{\text{ox}}(S^{n_i}_j) - T_{\text{NN}}(S^{n_i}_j) \right)^2, 
\label{eq:thermocost} 
\end{equation}
where $\{S\}$ represents the library of sequences used for thermodynamic training, and the subscript $\Gamma$ indicates that $T_\text{ox}$, and hence $C$, depends on the parameter set $\Gamma$. This training set is partitioned into three sub-libraries, $\{S^{n_i}\}$, containing $L_{i}$ duplexes of length $n_{i}$. Specifically, we use $L_1=129$ duplexes of $n_1=5$ base pairs, $L_2=26$ duplexes of $n_2=8$ base pairs, and $L_3=26$ duplexes of $n_3=15$ base pairs, each contributing one third to the total cost function.
This formulation ensures that each sequence length category contributes equally to the total cost function. Including sequences of different lengths allows us to capture the crucial cooperativity in the duplex formation transition.

For each of the three subsets, 10 representative sequences were selected across equal melting temperature intervals to ensure a comprehensive coverage of the $T_{m}$ landscape (see, for example, Fig.~\ref{Sfig:Tm_8mers} for the distribution of melting temperatures in 8-mers). The remaining sequences in the dataset were generated by padding a De Bruijn sequence, ensuring that each subset covers all possible tetramer types at least twice.
More details on the training libraries and the simulation protocol can be found in Supplementary Data Sec.~\ref{Ssec:training_sequences} and \ref{Ssec:sim_meth}.

\subsubsection{Geometric Cost Function}\label{sec:geocost}

\noindent To match the first two moments of the helical-coordinate distributions of oxDNA3 to the predictions of cgNA+, we minimise the following cost function over the geometric training library $\{S^{G}\}$:

\begin{eqnarray}
\hspace{-0.5cm}J_{\Gamma}\left(\{S^\text{G}\}\right) &=&\nonumber\\
&&\hspace{-2.5cm}\frac{1}{4} \sum_{j=1}^{N_\text{G}} \sum_{i=1}^{k} \left[ \left( \frac{\sigma^{j}_{\text{ox},i}}{\sigma^{j}_{\text{cg},i}} \right)^2 + \left( \frac{\sigma^{j}_{\text{cg},i}}{\sigma^{j}_{\text{ox},i}} \right)^2 - 2 \right] +\nonumber\\
&&\hspace{-2.5cm}\frac{1}{4} \sum_{j=1}^{N_\text{G}} \sum_{i=1}^{k} \left( \mu^{j}_{\text{ox},i} - \mu^{j}_{\text{cg},i} \right)^2 \left( \frac{1}{\left(\sigma^{j}_{\text{cg},i}\right)^2} + \frac{1}{\left(\sigma^{j}_{\text{ox},i}\right)^2} \right),
\label{eq:jeffreys_diagonal}
\end{eqnarray}
where the index $j$ runs over the $N_{\text{G}}$ sequences $S_j$ of the training library and the index $i$ over the $k$ helical coordinates being optimised. Here, $\mu^{j}_{\text{ox},i}$ and $\sigma^{j}_{\text{ox},i}$ are the average and standard deviation of the $i$-th helical coordinate of sequence $S_j$ in oxDNA3, and $\mu^{j}_{\text{cg},i}$ and $\sigma^{j}_{\text{cg},i}$ are the corresponding cgNA+ predictions. For coordinates where we only optimise the mean (rise), we set $\sigma^{j}_{\text{ox},i} = \sigma^{j}_{\text{cg},i}$. This removes the variance-mismatch term, and the mean-squared-error term then has a constant weight that does not depend on the model's variance during minimisation.

Eq.~\ref{eq:jeffreys_diagonal} follows from the symmetrised relative entropy (Jeffreys divergence) of the oxDNA3 distribution of helical coordinates with respect to the cgNA+ one. A full derivation of this expression is given in Supplementary Data Sec.~\ref{Ssec:geocost}.

The geometric training library $S^\text{G}$ contains $N_\text{G} = 16$ sequences, each 24 base pairs long with GC ends to prevent fraying. The sequences were chosen so that all monomers, dimers and trimers appear with approximately equal frequencies, and all 256 tetramers appear at least once on both strands. This library was introduced in Ref.~\cite{patelli_sequencedependent_2019} and was also used to train cgNA+~\cite{Sharma23b}. Further details are given in Supplementary Data Sec.~\ref{Ssec:training_sequences}.

To reconcile the sequence-dependent helical coordinates predicted by all-atom simulations with the requirements of DNA nanostructures and the experimental long-range stiffness, we included additional prescriptions in the optimisation procedure. These are listed and motivated in the next section.

\subsubsection{Numerical Optimisation Procedure}\label{sec:parameter_workflow}

\noindent The model parameters were obtained through an iterative optimisation procedure combining geometric and thermodynamic fitting. 

{\it Preconditioning:}
In general, we initialised our optimisation runs with the oxDNA2 parameter set, with several sequence-independent modifications. First, the cross-stacking interaction strength $k_\mathrm{cross}$ (cf. Supplementary Data Sec. \ref{Ssec:oxdna3_potential}) was increased compared to oxDNA2 in order to amplify its relative strength with respect to the stacking interaction and to facilitate the emergence of the newly introduced sequence-dependent features. To recover realistic sequence-averaged propeller twist prior to optimisation, a preconditioning step was performed on the stacking parameters $a_{\mathrm{stack},5}$ $a_{\mathrm{stack},6}$ and the base-pair-dependent hydrogen-bonding parameter $a^{ij}_{\mathrm{hbond},4}$, which regulate the angular modulation widths of the corresponding interactions. Likewise, the backbone parameter $\Delta_{\mathrm{backbone}}$, which controls the stiffness of the FENE interaction, was preoptimised to improve the torsional persistence length. Parameters classified as "Preconditioned" in Table \ref{Stab:parameters} were fixed following the preconditioning stage and were not subsequently reoptimised unless explicitly stated otherwise.

{\it Geometric Optimisation:}
The geometric optimisation targeted sequence-dependent helical-coordinate statistics derived from the cgNA+ model. Specifically, the optimisation sought to reproduce the means of rise, roll, tilt and twist together with the corresponding coordinate-wise marginal fluctuations of roll, tilt and twist.
To minimise the geometric cost function, we approximated its gradient in parameter space using histogram reweighting \cite{ferrenberg_new_1988}. This method estimates observables at conditions that are not directly simulated by rescaling their probability distribution in a reference state using the ratio of the Boltzmann weights at the target and reference states. As the approach is reliable as long as sampled and target distributions overlap sufficiently, a few optimisation steps can be performed in this way before full resampling of the distributions of helical coordinates becomes necessary.
Parameter updates were then chosen to reduce the geometric objective function while maintaining physically reasonable interaction strengths and preserving model stability. 

To account for the known overstiffness of the all-atom force fields underlying cgNA+, we dynamically shift $\sigma_{\text{cg},i}^{2}$ so that its sequence-wide average coincides with that of oxDNA3. This shifting is applied coordinate-wise; for instance, the reference values $\sigma_{\text{cg},i}^{2}$ for the roll coordinate are shifted to match the sequence-averaged variance $\langle \sigma^2_{\text{ox}}\rangle_{\text{roll}}$. This procedure successfully captures the local, sequence-dependent variations predicted by the reference model while freeing their absolute average magnitudes. Consequently, this allows us to tune the macroscopic, long-range flexibility, specifically the bending and torsional persistence lengths, to values in line with experimental measurements (approximately 50~nm and 100~nm, respectively).

For the longitudinal persistence length, this is achieved by bounding, during optimisation, the tetramer-dependent stacking parameter $a^{3'(i)ij\,5'(j)}_\mathrm{stack,4}$. Likewise, while optimising the tetramer-dependent values of the backbone parameter $\Delta_{\mathrm{backbone}}$, its average over all tetramers, $\langle\Delta_{\mathrm{backbone}}\rangle$, was kept fixed to preserve a torsional persistence length consistent with experimental observations.

A similar constraint was used in the training of the twist angles, where a small parameterisation offset of $-0.5^{\circ }$ between observed and targeted twist angles was introduced to maintain a global average helical pitch compatible with oxDNA2. This has been done to avoid unphysical torsional strain when simulating large-scale nanostructures or DNA origami assemblies and creates a helical pitch length that is consistent with that observed in experiments.

While many parameters in oxDNA3 were reparameterised or reoptimised relative to oxDNA2, not all were treated as independent optimisation variables. Several are constrained by continuity and differentiability requirements (see Supplementary Data Sec. \ref{Ssec:oxdna3_potential}), reciprocity relations in the cross-stacking interaction, or specific design choices. The latter category includes: (i) the bonded excluded volume size $\sigma_{\mathrm{base}}$, which is modulated on a tetramer basis while maintaining a constant value of $\sigma_{\mathrm{base}}-r^0_{\mathrm{stack}}$; (ii) the stacking cutoff positions ($r^c_{\mathrm{stack}}$, $r^{\mathrm{low}}_{\mathrm{stack}}$, $r^{\mathrm{high}}_{\mathrm{stack}}$), which are shifted together with $r^0_{\mathrm{stack}}$ so that changes in equilibrium stacking distance do not alter the functional form of the interaction; (iii) the radial cross-stacking cutoffs for the $3'3'$ and $5'5'$ interactions, which are treated analogously; and (iv) the angular cutoff positions defined through the $\Delta\theta^*$ parameters of the $f_4$ modulation functions, which are chosen such that the modulation assumes the same value at the cutoff for all tetramers.
Throughout the optimisation procedure, constrained parameters were updated whenever the corresponding free parameters evolved. Iterations were repeated until no statistically significant improvement in the geometric objective function could be achieved.

{\it Thermodynamic Optimisation:}
Once satisfactory geometric agreement had been obtained, thermodynamic parameters were refined against duplex melting temperatures predicted by the SantaLucia nearest-neighbour model. Thermodynamic observables were evaluated using Virtual Move Monte Carlo simulations combined with replica exchange. The optimisation targeted agreement across the complete nearest-neighbour thermodynamic dataset while preserving the geometric properties established during the previous optimisation stage.
The dimer-dependent stacking strength $\eta^{ij}_{\text {stack}}$ was additionally restricted to produce sequence-dependent stacking propensities that were neither close to zero nor unity (see Fig.~\ref{fig:stacking_propensity}).
Because certain interaction parameters influence both structure and thermodynamics, the geometric and thermodynamic fitting stages were alternated when necessary.

After optimisation of duplex geometry and thermodynamics, the sequence-dependent coaxial-stacking interaction was parameterised in two stages. First, the average coaxial-stacking strength, $\bar{k}_{\text{coax}}$, was determined by matching expected melting temperatures of nicked hairpins and the corresponding coaxial-stacking propensities (Sec.~\ref{Ssec:further_results} and Fig.~\ref{Sfig:coaxial_prop}).
Sequence dependence was then introduced by modulating the average coaxial stacking strength $\bar{k}_{\text{coax}}$ with the dimer-dependent stacking strength $\eta_{\text{stack}}^{ij}$ (see Eqs. \eqref{Seq:coax} and \eqref{Seq:coax_blunt}).
This procedure preserves the target average coaxial-stacking strength while inheriting the sequence dependence of the stacking interaction.

{\it Convergence and Validation:}
The optimisation was considered converged when further parameter updates produced no meaningful improvement in either the geometric or thermodynamic objective functions while maintaining agreement with the experimental long-range mechanical constraints. Starting with a geometric optimisation phase, we alternated between geometric and thermodynamic fitting until the geometric cost function was reduced to a few percent of its initial value based on the oxDNA2 parameter set, the relative error with respect to cgNA+ fell below 0.1 \text{\r{A}}, and the root-mean-square deviation between calculated melting temperatures and nearest-neighbour predictions reached approximately 2.9\,K (see Fig.~\ref{fig:random_24mer}H and Fig.~\ref{fig:melting_duplexes}).

Because geometric and thermodynamic observables depend on different simulation protocols and exhibit distinct computational costs (see Sec.~\ref{sec:implementation_software}), the two objective functions were minimised iteratively rather than combined into a single composite objective. Geometric optimisation relies on molecular-dynamics-derived helical-coordinate statistics and can exploit configuration reweighting over multiple optimisation steps, whereas thermodynamic optimisation requires repeated sampling of duplex melting transitions using enhanced-sampling techniques. 
The final parameter set was then validated against structural, mechanical and thermodynamic observables that were not explicitly included in the fitting procedure, providing an independent assessment of model transferability and predictive capability.

\subsubsection{Implementation and Software}\label{sec:implementation_software}

\noindent The vastly increased number of model parameters makes minimising the cost function in Eq.~\eqref{eq:jeffreys_diagonal} an expensive undertaking. In general, computationally inexpensive gradient-free optimisation methods cease to be effective and have to be abandoned in favour of gradient-based methods. We used the limited-memory Broyden-Fletcher-Goldfarb-Shanno (L-BFGS) algorithm and its implementation in Python's \texttt{scipy.optimize} library. This approach, however, requires frequent calculation of the potential energy, which can become prohibitively expensive in an extended parameter space. To tackle this problem, we made use of the \texttt{PyTorch} framework and outsourced the calculation of the energy to an NVIDIA RTX 4090 GPU, which brought the time of a single iteration step down from 8-12 hours using CPU only to several minutes when using the hybrid approach.

Crucially, the hardware demands and computational bottlenecks of the geometric and thermodynamic optimisation domains are fundamentally mismatched, making a combined cost function impractical. Indeed, thermodynamic optimisation requires a massive memory footprint to store the extensive pool of configurations necessary to reliably calculate the melting temperature; this task is naturally best suited for high-memory CPU clusters. Conversely, because tuning the structural properties of the model involves a large number of parameters, the geometric optimisation runtime is overwhelmingly dominated by computing high-dimensional gradients, a task that scales exceptionally well on massively parallel architectures, strictly requiring modern GPUs.

The final result of the optimisation, \textit{i.e.} the oxDNA3 model, is distributed under the GNU General Public License (GPL), and available through our standalone code environment \cite{oxdna_standalone} and the CG-DNA package in LAMMPS (Large-scale Atomic/Molecular Massively Parallel Simulator) \cite{oxdna_lammps}. The code repositories contain also the parameters in form of potential files (LAMMPS) and preprocessor macros (standalone code).

\section{Results}

\noindent In addition to benchmarking oxDNA3 against experimental measurements and fitting targets, we investigate a range of structural and mechanical observables that characterise the behaviour of the model across different length scales. Although direct experimental comparisons are not available in every case, understanding these emergent properties is important because oxDNA3 is intended as a predictive model. Such analyses therefore provide a useful assessment of the physical realism, internal consistency and transferability of the parameterisation beyond the quantities used during fitting.

\subsection{Single-Stranded DNA}\label{sec:single_stranded_dna}

\subsubsection{Stacking Propensity}

\noindent We begin the discussion of the properties of oxDNA3 with single-stranded DNA. In oxDNA3, the stacking interaction strengths were optimize during the thermodynamic parameterisation phase to reproduce melting temperatures. However, the final sequence-dependent values of these strengths were also actively shaped by the geometric optimisation steps. This structural and energetic coupling directly dictates the emergent, sequence-specific single-stranded stacking propensities of the model. The use of both structural and thermodynamic features lifts a degeneracy that is present when fitting only to the predictions of the SantaLucia nearest-neighbour model, which does not discriminate between complementary steps (e.g., $\eta^{\text{AC}}_{\text{stack}} = \eta^{\text{GT}}_{\text{stack}}$).  In oxDNA2 \cite{snodin_introducing_2015}, the only complementary stacks differentiated in this way were AA and TT steps, leveraging additional data on the stability of hairpin loops. In oxDNA3, we generalise this principle by systematically removing complementarity symmetry across the entire set of stacking strengths (e.g., allowing $\eta^{\text{AC}}_{\text{stack}} \neq \eta^{\text{GT}}_{\text{stack}}$), letting the optimiser to naturally determine the directional strand disparities.

\begin{figure}[htbp!]
\centering
\includegraphics[width=0.495\textwidth]{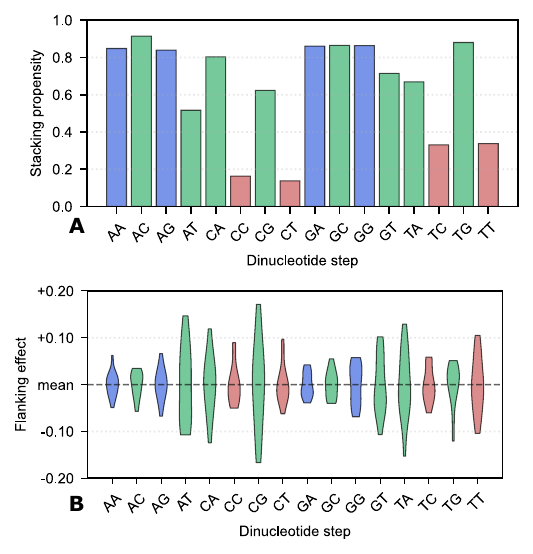}
\caption{Base step-dependent stacking propensity in ssDNA computed at temperature $T$ = 300 K and salt concentration $\rho_s$ = 0.15 M. (A) Stacking propensity as fraction of stacked dinucleotide steps averaged over all flanking sequences.  (B) Violin plot of the distribution around the above mean values giving evidence of the influence of flanking sequences. Colour coding is as follows: blue refers to two purine bases, red to two pyrimidine bases and green to purine-pyrimidine stacks. Base steps read $3^\prime$ to $5^\prime$.}
\label{fig:stacking_propensity}
\end{figure}

To quantitatively evaluate the stacking behaviour of single-stranded DNA, we simulated all 256 possible tetramers. The central base step located within the middle of each tetramer was classified as stacked whenever its instant stacking potential energy dropped to 6\% or less of its absolute minimum value in line with previous work \cite{sulc_sequencedependent_2012}.

Fig.~\ref{fig:stacking_propensity}A illustrates the mean single-stranded stacking propensity in oxDNA3 across all 16 dinucleotide base steps, averaged over all variations of their flanking bases. The emergent stacking propensities follow a clear purine-versus-pyrimidine structural hierarchy. Consecutive purine steps (blue bars) exhibit a strong thermodynamic tendency to remain stacked, whereas consecutive pyrimidine base steps (red bars) show noticeably reduced stacking values. Combinations of mixed purine-pyrimidine base steps (green bars) naturally bridge the higher-to-intermediate regime. This global trend aligns  with base-size arguments in structural biology, where the larger, highly aromatic surfaces of purines maximise hydrophobic and dispersion-driven overlap, while the smaller physical footprint of pyrimidines inherently promotes weaker, more flexible stacking steps. The stacking propensity averaged over all dinucleotide steps is $0.648$, corresponding to $\Delta G_\mathrm{stack}\simeq$-0.364 kcal$\cdot$mol$^{-1}$ at a salt concentration $\rho_s$ = 0.15 M and temperature $T$=300 K.

We should note that stacking in oxDNA3 is reduced compared to oxDNA2. Averaged over all dinucleotide steps, and at a salt concentration $\rho_s$ = 0.5 M at which oxDNA2 was parameterised, we obtain for the ssDNA stacking free energy in oxDNA3 $\Delta G_\mathrm{stack}\simeq$-0.389 kcal$\cdot$mol$^{-1}$.
The corresponding value in oxDNA is $\Delta G_\mathrm{stack}\simeq$-0.623 kcal$\cdot$mol$^{-1}$ \cite{ouldridge_coarsegrained_2011}. The oxDNA model with sequence-dependent stacking and hydrogen bonding, often referred to as oxDNA1.5, reports a value of $\Delta G_\mathrm{stack}\simeq$-0.826 kcal$\cdot$mol$^{-1}$ \cite{sulc_sequencedependent_2012}. This can be assumed to be very similar to the value in oxDNA2.

While the core stacking energy well depths carry only an explicit base-step dependence, other parameters (such as the backbone and stacking resting distances) depend on the neighbouring sequence environment. Consequently, the distinct influence of flanking sequence types arises as a collective, emergent property of the model. The specific impact of the local sequence context is highlighted in Fig.~\ref{fig:stacking_propensity}B, which displays the distribution of stacking propensities across the different flanking combinations using violin plots. The highly varied geometries of these distributions, where some base steps display narrow, highly localised profiles and others show elongated, multimodal shapes, highlight that stacking propensities depend sensitively on the identity of the flanking nucleotides.

The dinucleotide sequence-dependent behaviour of the nucleotide stacking propensity is summarised in Table~\ref{tab:stacking_propensity}. For simplicity, we list all 16 base steps sorted in strictly descending order of their emergent oxDNA3 stacking propensities and compare our values to stacking free energies derived from all-atom molecular dynamics simulations \cite{brown_stacking_2015} and high-throughput experimental assays on the stacking across a nicked backbone ~\cite{punnoose_highthroughput_2023}. Overall, the relative stacking propensity follows the broadly observed trend.

Notably, the experimental values neglect directional strand effects, while the dinucleoside data extracted from Ref.~\cite{brown_stacking_2015} lacks a rigorous distinction between the $3'$- and $5'$-directions. Consequently, columns three and four in Table~\ref{tab:stacking_propensity} contain values for only the ten unique un-directed base steps. Furthermore, neither reference details the explicit impact of flanking sequences on local base-step flexibility. Extended, fine-grained representations of the complete oxDNA3 tetramer stacking propensities are provided in Supplementary Fig.~\ref{Sfig:stacking_propensity_detail}.

\begin{table}[htbp!]
\centering
\begin{tabular}{|c|c|c|c|}
\hline
oxDNA3 &  Ref.~\cite{brown_stacking_2015} DNMP & Ref.~\cite{brown_stacking_2015} NS & Ref.~\cite{punnoose_highthroughput_2023}\\\hline
\textcolor{green}{AC} \;(-1.41) & \textcolor{blue}{GG} \;(-1.65)   & \textcolor{blue}{GG} \;(-2.66)  &  \textcolor{blue}{GA} \;(-2.3) \\\hline
\textcolor{green}{TG} \;(-1.19) & \textcolor{green}{TG} \;(-1.59)  & \textcolor{blue}{AG} \;(-2.54)   &  \textcolor{blue}{AA} \;(-2.3)  \\\hline
\textcolor{green}{GC} \;(-1.11) & \textcolor{green}{CG} \;(-1.52) & \textcolor{green}{GT} \;(-2.46) &  \textcolor{green}{GC} \;(-2.1) \\\hline
\textcolor{blue}{GA}  \;(-1.08) & \textcolor{green}{TA} \;(-1.50) & \textcolor{blue}{AA} \;(-2.41)    &  \textcolor{green}{AC} \;(-1.9) \\\hline
\textcolor{blue}{GG}  \;(-1.10) & \textcolor{blue}{GA} \;(-1.26)   & \textcolor{green}{AT} \;(-2.25)  &  \textcolor{blue}{GG} \;(-1.8)  \\\hline
\textcolor{blue}{AA}  \;(-1.03) & \textcolor{blue}{AG} \;(-1.26)   & \textcolor{green}{CG} \;(-2.24)  &  \textcolor{green}{GT} \;(-1.7) \\\hline
\textcolor{blue}{AG}  \;(-0.99) & \textcolor{blue}{AA} \;(-0.89)   & \textcolor{green}{AC} \;(-2.06)  &  \textcolor{green}{AT} \;(-1.5)  \\\hline
\textcolor{green}{CA} \;(-0.84) & \textcolor{green}{CA} \;(-0.72) & \textcolor{red}{CT} \;(-2.01)    &  \textcolor{red}{TT} \;(-0.8)  \\\hline
\textcolor{green}{GT} \;(-0.55) & \textcolor{red}{TC} \;(-0.68)  & \textcolor{red}{CC} \;(-1.93)   &  \textcolor{red}{CC} \;(-0.6)  \\\hline
\textcolor{green}{TA} \;(-0.42) & \textcolor{red}{TT} \;(-0.57)  & \textcolor{red}{TT} \;(-1.82)   &  \textcolor{red}{CT} \;(-0.5)  \\\hline
\textcolor{green}{CG} \;(-0.30) & \textcolor{green}{GC} \;(-0.40) & &\\\hline
\textcolor{green}{AT} \;(0.04) & \textcolor{green}{GT} \;(-0.37) & &\\\hline
\textcolor{red}{TT} \;(0.42) & \textcolor{green}{AT} \;(-0.29) & &\\\hline
\textcolor{red}{TC} \;(0.40) & \textcolor{green}{AC} \;(-0.27) & &\\\hline
\textcolor{red}{CC} \;(0.97) & \textcolor{red}{CT} \;(-0.23) & &\\\hline
\textcolor{red}{CT} \;(1.09) & \textcolor{red}{CC} \;(0.00) & & \\\hline
\end{tabular}
\caption{Relative stacking propensity in oxDNA3 (at $\rho_s$ = 0.15 M, $T$ = 300 K) compared to computed stacking propensities of dinucleoside monophosphates (DNMP) and unconnected nucleosides (NS) \cite{brown_stacking_2015} (at $\rho_s$ = 0.15 M, $T$ = 298 K) and measured stacking propensities across a nick in dsDNA \cite{punnoose_highthroughput_2023} (at $\rho_s \simeq$ 0.15 M, $T$ = 21$^\circ$ C). The table shows a qualitative comparison, listing the base steps in decreasing order of stacking propensity or stacking free energy, respectively. $\Delta G_{\text stack}$ is given in brackets and units of kcal$\cdot$mol$^{-1}$. Note that the DNMP base steps are written in the reverse order compared to Ref.~\cite{brown_stacking_2015}, to match the oxDNA3 convention of reading steps $3^\prime$ to $5^\prime$.
Ref. \cite{punnoose_highthroughput_2023} does not distinguish between $3'$- and $5'$-directionality and we inverted the sequence in some of their base step labels. The colour coding is the same as in Fig.~\ref{fig:stacking_propensity}.}
\label{tab:stacking_propensity}
\end{table}

\subsubsection{End-To-End Distance}

\noindent The global end-to-end distance ($R_{\text{ete}}$) of single-stranded DNA is closely related to its local stacking propensity. While heavily stacked nucleotides align into rigid, extended pseudo-helical segments that increase $R_{\text{ete}}$, unstacked nucleotides act as highly flexible hinges that allow the single strand to become more compact. These regions of stacked and unstacked nucleotides vary in size and location over time. Homopolymers composed of polypyrimidines or polypurines exhibit on average divergent mechanical profiles due to their contrasting stacking propensities \cite{sulc_sequencedependent_2012}. Furthermore, the sequence dependence introduced in the stacking resting distances fundamentally modulates the local step height or rise, directly influencing this global contour length. This effect is also more noticeable in homopolymers. That said, these effects are generally less pronounced as they scale down with reduced stacking propensity. The following overview is therefore primarily motivated by our endeavour to fully characterise the new model.   

\begin{figure}[htbp!]
\centering
\includegraphics[width=0.495\textwidth]{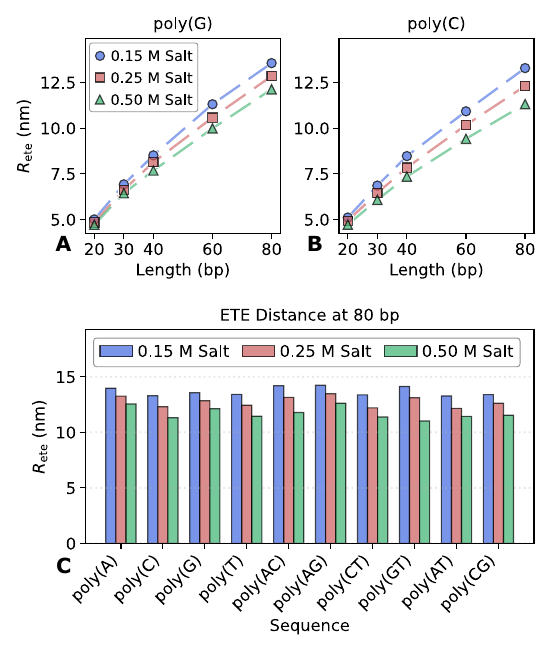}
\caption{(A,B) Average end-to-end distance of poly-G (A) and poly-C (B) sequences as a function of length at three different salt concentrations, $\rho_\text{s}=0.15$\,M, $0.25$\,M and $0.5$\,M. (C) Average end-to-end distance at 80 bp of all independent homopolymers up to the base step level.}
\label{fig:ete}
\end{figure}

Figs.~\ref{fig:ete}A and B show the average end-to-end distance for poly-C and poly-G homopolymers of different lengths across a range of salt concentrations. We focus specifically on poly-C and poly-G because in previous versions of the oxDNA model, the stacking interaction strengths of GG and CC steps were set to be identical due to strand-complementarity symmetry, while in oxDNA3 they are found to be close to the two opposite ends of the stacking-strength spectrum. At low salt concentrations, the prominent electrostatic repulsion stretches both polymers out, causing their $R_{\text{ete}}$ values to approximately agree. However, as the salt concentration increases, the Debye-H\"uckel electrostatics become heavily screened, leaving the polymer conformation to be dominated by its local structural interactions. The resulting relative decrease in $R_{\text{ete}}$ is notably more pronounced in the polypyrimidine poly-C than in the polypurine poly-G. Similar plots detailing the end-to-end distances of the remaining independent homopolymers are provided in Supplementary Fig.~\ref{Sfig:ete_detailed}.

Fig.~\ref{fig:ete}C depicts the average end-to-end distance of 80-nucleotide-long strands featuring the 10 independent sequence repeats up to the dimeric level. This set comprises the 4 homopolymers poly-A, poly-C, poly-G, and poly-T alongside the 6 independent alternating heteropolymers, such as poly-AC, evaluated at salt concentrations of $\rho_\text{s}=0.15$, $0.25$, and $0.5$~M. To isolate stacking effects and prevent the formation of non-canonical secondary structures (such as hairpins or bulges driven by self-hybridisation), poly-AT and poly-CG strands were simulated with their hydrogen-bonding interactions explicitly switched off. In all sequence combinations, we observe a steady contraction of the end-to-end distance as the salt concentration increases. We also confirm the overarching effects of sequence-dependent stacking by observing that polypyrimidine strands consistently display lower $R_{\text{ete}}$ values than polypurines.

\subsection{Double-Stranded DNA}\label{sec:double_stranded_dna}

\subsubsection{Melting Temperatures}

\noindent Besides introducing aspects of sequence-specific structure and elasticity in oxDNA3, it was of paramount importance that the new model retained the excellent thermodynamic properties for which its predecessors, oxDNA and oxDNA2, are known. Accurate predictions of DNA melting temperatures are readily available through SantaLucia's nearest-neighbour model, which has been trained and tested against many duplex and hairpin-forming sequences across varied salt and oligonucleotide concentrations. 
The nearest neighbour model naturally captures the pronounced length dependence of DNA duplex melting for oligomers ranging from 5-20 nucleotides, which arises from  the reduced cost of forming subsequent base pairs after the first contact is made.
The training library is described in Sec.~\ref{sec:thermocost} and Supplementary Data Sec.~\ref{Ssec:training_sequences}.

\begin{figure}[htbp!]
\centering
\includegraphics[width=0.4\textwidth]{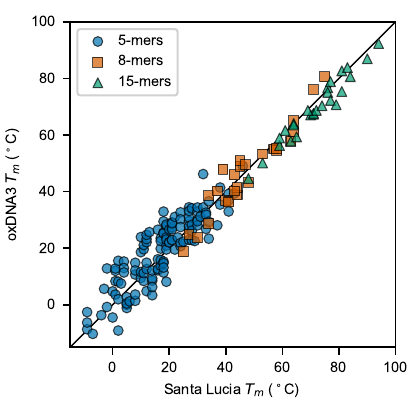}
\caption{Melting temperature of dsDNA in oxDNA3: each simulated temperature of duplex formation in oxDNA3 is shown against the corresponding predicted value in the SantaLucia nearest-neighbour model.}
\label{fig:melting_duplexes}
\end{figure}

Fig.~\ref{fig:melting_duplexes} shows the simulated melting temperatures in oxDNA3 of dsDNA 5-, 8-, and 15-mers of the training set plotted against the predictions of the SantaLucia nearest-neighbour model. The overall root-mean-square deviation (RMSD) is approximately 2.9 K, which is primarily dominated by the shorter 5-mers. Crucially, this excellent agreement between oxDNA3 and SantaLucia is not confined to a narrow temperature band but extends smoothly across the entire melting temperature landscape, demonstrating high predictive accuracy from low to high thermal stabilities.

It is worth pointing out that very short strands, which have a lower melting temperature $T_m$, are well known to show more variation in $T_m$. This is because the same difference in the duplex formation free energy $\Delta G^0$ translates into a bigger difference in $T_m$. The variation is also attributed to the higher fraction of terminal base pairs in short strands and their deviation from the strictly cooperative, two-state behaviour, where strands are treated as either completely denatured or fully hybridised that is typically observed in longer duplexes. Furthermore, SantaLucia's model itself is inherently bounded by an experimental uncertainty of approximately 1.6 K \cite{SantaLucia04}.

We also investigated the average melting temperature difference between oxDNA3 and the SantaLucia model for different dsDNA strand lengths and salt concentrations as a function of the effective charge, $q_\mathrm{eff}$, in our implicit electrostatic interaction (cf. Supplementary Data Sec. \ref{Ssec:electrostatics}).
The results are shown in Supplementary Fig.~\ref{Sfig:average_mT_vs_q} and serve primarily to support our decision that the value $q_\mathrm{eff}=0.815$ for the effective charge used in oxDNA2 still leads to a very good agreement with our thermodynamic target.
Finally, the melting temperature differences resulting from specific non-canonical motifs, such as single dangling bases, terminal mismatches, and internal mismatches, are reported in Supplementary Data Table~\ref{Stab:Tm_diff_motifs}.

Summarising, the performance of oxDNA3 in accurately capturing the thermodynamics of duplex formation is slightly worse that that of oxDNA2, but it is overall very satisfactory given that oxDNA3 captures a range of geometric properties, which we will focus on in the next section.

\subsubsection{Duplex Geometry}

\begin{figure*}[htbp!]
\centering
\includegraphics[width=0.995\textwidth]{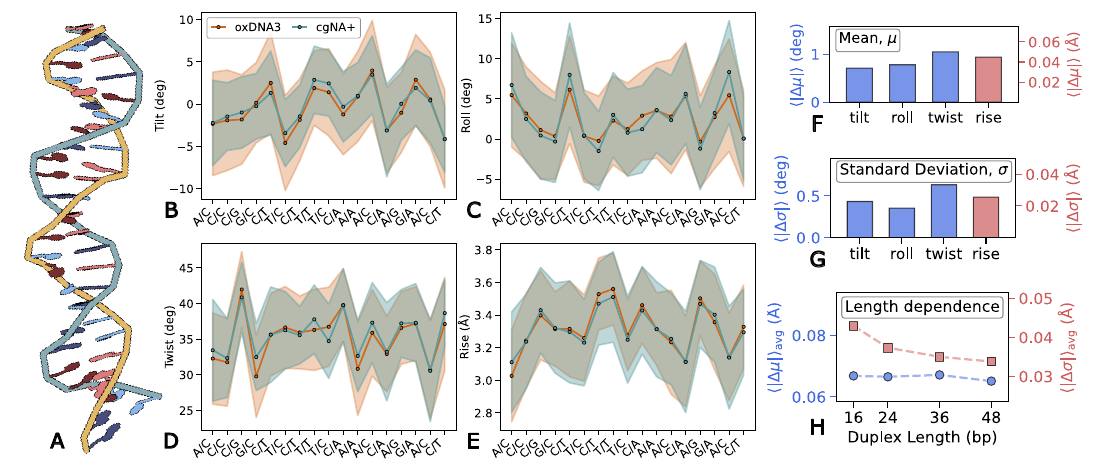}
\caption{(A) A representative random 24-mer duplex. (B-E) Sequence-dependent mean and standard deviation of the helical coordinates tilt (B), roll (C), twist (D) and rise (E) of a random 24-bp oligomer in oxDNA3 and cgNA+. The sequence read $3^\prime$ to $5^\prime$. (F,G) Average absolute deviation of the means (F) and standard deviations (G) from cgNA+ computed from 48 random 24-mers. (H) Absolute deviation averaged over the four helical coordinates, with angles converted into arc lengths~\cite{petkeviciute_dna_2012}, as a function of duplex length.}
\label{fig:random_24mer}
\end{figure*}

\noindent Double-stranded DNA is well characterised as a semi-flexible polymer whose curvature and elasticity depend explicitly on its nucleotide sequence. Incorporating these sequence-dependent mechanical properties was the primary objective driving the development of the third-generation oxDNA3 model. We achieve this by tuning the mean and standard deviation of a subset of the model's helical coordinates to match (scaled) cgNA+ predictions. To validate our parameterisation and assess the predictability of the model, we first inspect the mean structures of randomly generated sequences outside the training library.

Accordingly, Figures~\ref{fig:random_24mer}B–E show the mean values and standard deviations of the inter-base-pair coordinates tilt, roll, twist, and rise for a randomly generated 24-mer (depicted in Fig.~\ref{fig:random_24mer}A). As detailed in Sec.~\ref{sec:geocost}, the terminal three base steps were omitted from the analysis to avoid end-fraying artefacts. Red lines and shaded regions depict the means and standard deviations in oxDNA3, while blue profiles represent the corresponding values from cgNA+.

Overall, we find very good agreement in both sequence dependence and magnitude between the two models. This agreement demonstrates that oxDNA3 can dynamically reproduce the local structural distributions derived from more detailed all-atom force fields, at least at the level of individual means and variances. 

It should be emphasised that, while the sequence-dependent variations in the standard deviations nicely shadow those of cgNA+, their average absolute magnitudes are systematically larger in oxDNA3, most noticeably for tilt (Fig.~\ref{fig:random_24mer}B). This discrepancy is a deliberate design choice: while we extracted local sequence-dependent flexibility (the standard deviations) from cgNA+, we targeted long-range macroscopic flexibility in line with experimental consensus values rather than all-atom models. Specifically, oxDNA3 was parameterised to match the experimental average bending persistence length of approximately 50~nm. This value implies considerably more flexibility than the persistence length observed in cgNA+~\cite{Sharma23b}, which inherits the known stiffness of the underlying all-atom AMBER parmbsc1 force field~\cite{ivani_parmbsc1_2016}. We will address this scale bridging in greater detail in Sec.~\ref{sec:lb_moduli_forcext}.

In Figures~\ref{fig:random_24mer}F and G, we extend our analysis by evaluating the average absolute deviation of the mean, $\langle \|\Delta \mu\|\rangle$, and of the standard deviation, $\langle\Delta\sigma\rangle$, between oxDNA3 and cgNA+ across the four helical coordinates. These estimations are extracted from 48 random sequences of 24 base pairs from outside the training set. Per base step, the average absolute deviations of the means for the tilt, roll, and twist angles are below or around 1$^{\circ }$, while the rise distance deviates by approximately $0.04~\AA\ $from the cgNA+ reference.

\begin{figure*}[htbp!]
\centering
\includegraphics[width=0.995\textwidth]{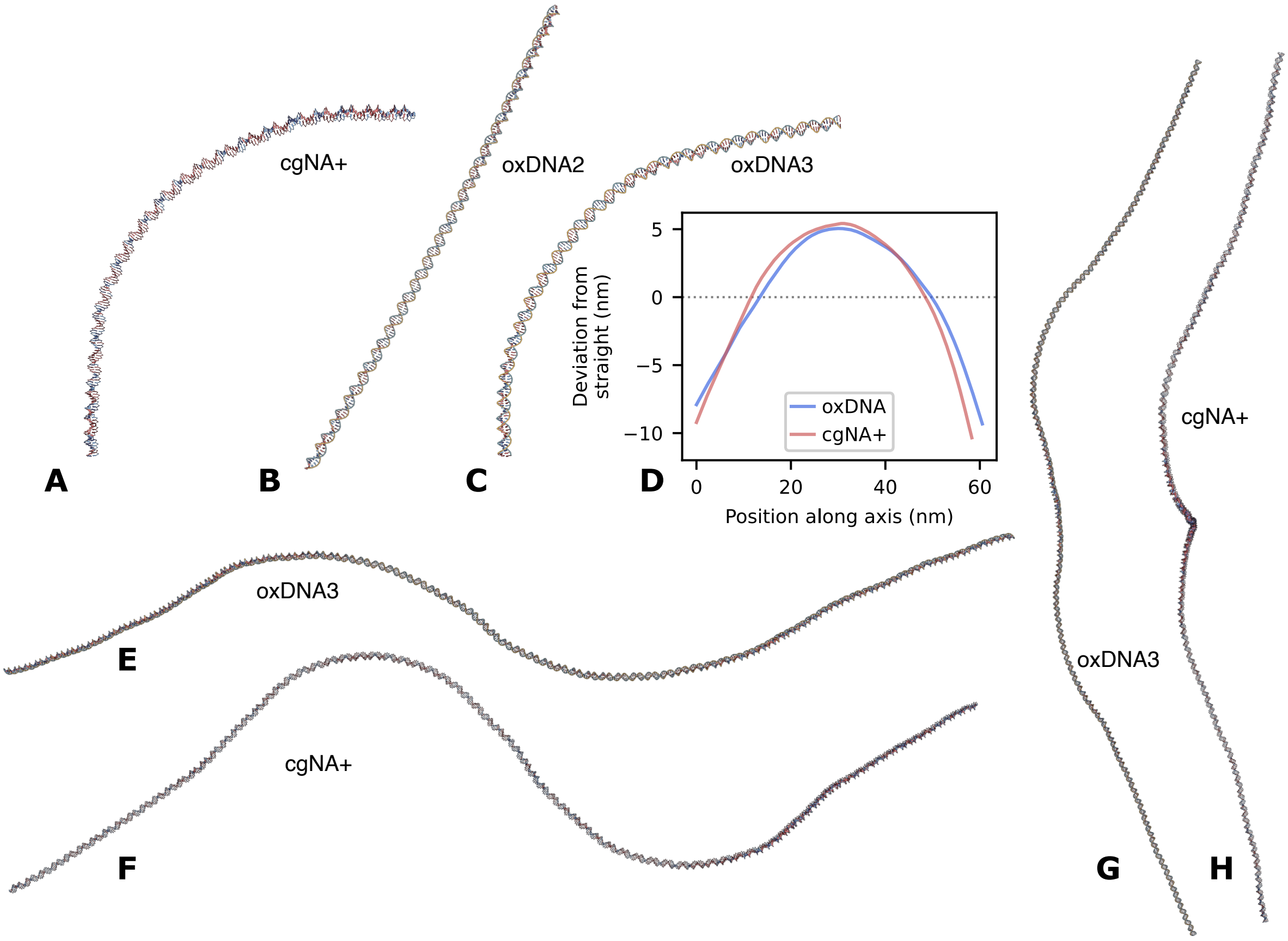}
\caption{(A,B,C,D) Average shape of a 222 bent tract of Crithidia fasciculata in cgNA+ (A), oxDNA2 (B) and oxDNA3 (C), and bending profile in cgNA+ and oxDNA3 (D). The sequence is given in Supplementary Data Sec.~\ref{Ssec:training_sequences}. (E,F,G,H) Composite sequence, alternating three straight DNA tracts to two bent tracts reverse of the one studied in Ref.~\cite{desantis_sequencedependent_2013} obtained with oxDNA3 (E) (G) and cgNA+ (F) and (H) from two different view angles. The oxDNA2 and oxDNA3 simulations were run at $T=300$\,K, and $\rho_\text{s}=0.15$\,M.}
\label{fig:fasciculata}
\end{figure*}

For the average standard deviation shown in Fig.~\ref{fig:random_24mer}G, we introduced a small coordination-wise offset in oxDNA3 to align its average standard deviation with the cgNA+ values. This adjustment is necessary to isolate the structural local variance from the previously discussed global discrepancy between the targeted experimental bending persistence length and the all-atom reference. Finally, in Fig.~\ref{fig:random_24mer}H, we report these deviations for random sequences outside the training set of varying lengths 16, 24, 36 and 48 base pairs. To estimate the overall deviation from the target, we create a unified deviation parameter, which is the average over the four helical coordinates with angles converted into arc lengths following a previously established convention~\cite{petkeviciute_dna_2012}. While $\langle \vert{}\Delta \mu\vert{}\rangle$ remains constant across the four sets of simulations, $\langle\Delta \sigma\rangle$ systematically decreases with sequence length. This trend demonstrates the excellent structural scalability of the model, confirming that its accuracy is robustly maintained when extrapolating to longer sequences.

To assess how well our model reproduces the three-dimensional intrinsic
geometry of the target model, we simulated a DNA fragment from
\textit{Crithidia fasciculata} (see Supplementary Data Sec.~\ref{Ssec:training_sequences}), whose periodically repeated
poly(A) tracts give it a pronounced intrinsic bend.
We reconstruct the intrinsic (average) shape of a simulated oxDNA sequence in
two steps. First, we measure the average inter-base-pair helical coordinates
at each base-pair step, $\mu^{\text{inter}}_n = (\theta^{\text{inter}}_n,
\xi^{\text{inter}}_n)$, where $\theta$ and $\xi$ denote the rotational and
translational coordinates, respectively. Second, using the method applied in the cgNA+ model to reconstruct the ground state, we rebuild the duplex by
chaining ideal planar base pairs (zero intra-base-pair coordinates; see
Fig.~1A), placing each base pair relative to the previous one according to the recursive formulas of Eq.~\ref{Seq:rebuild_shape}
(see Supplementary Data Sec.~\ref{Ssec:tsukuba}). Fig.~\ref{fig:fasciculata}A--C compare the intrinsic shapes predicted by
cgNA+, oxDNA2 and oxDNA3. All three shapes are nearly planar, so we show a
single view, orthogonal to the best-fit plane of the cgNA+ and oxDNA3 shapes.
Whereas oxDNA2 is essentially straight, oxDNA3 reproduces the intrinsic bend
predicted by cgNA+ with high accuracy. This is quantified in
Fig.~\ref{fig:fasciculata}D, which shows the deviation of the helical axis
from a straight line for cgNA+ and oxDNA3, obtained by projecting each
intrinsic shape onto its best-fit plane and subtracting the best-fit straight
line. The oxDNA3 bending profile closely follows that of cgNA+, confirming
the quality of the parameterisation.

In Fig.~\ref{fig:fasciculata}E--H we also compare oxDNA3 and cgNA+ for a more
complex sequence, taken from Ref.~\cite{desantis_sequencedependent_2013},
in which three intrinsically straight tracts alternate with two bent ones,
giving an S-shaped intrinsic geometry. We show the shapes from two viewpoints,
``front'' (E, F) and ``side'' (G, H), rotated by roughly $90^\circ$ with
respect to each other. oxDNA3 captures the bending profile in both
directions, although the front view shows that its curved tracts bend
slightly less than in cgNA+. 
We traced the main source of deviations from cgNA+ to the twist offset of approximately -0.5$^\circ$ per base-pair step, which we introduced to avoid unphysical torsional strain in DNA nanostructures.
Finally, these results support our choice to prioritise the three rotational
coordinates (tilt, roll and twist) and rise in the optimisation, at the
expense of shift and slide: the former are sufficient to reproduce the
intrinsic curvature.

\subsubsection{Pitch Length and Groove Widths}

\begin{figure*}[htbp!]
\centering
\includegraphics[width=0.9\textwidth]{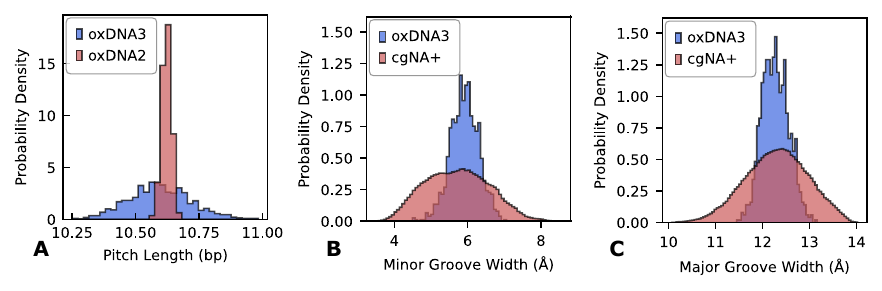}
\caption{(A-C) Probability distribution of the sequence-dependent pitch length (A) and major (B) and minor groove width (C) of 78-mers containing cumulatively all pentamers at least twice.}
\label{fig:pitch_and_groove_hist}
\end{figure*}

\begin{figure*}[htbp!]
\centering
\includegraphics[width=0.955\textwidth]{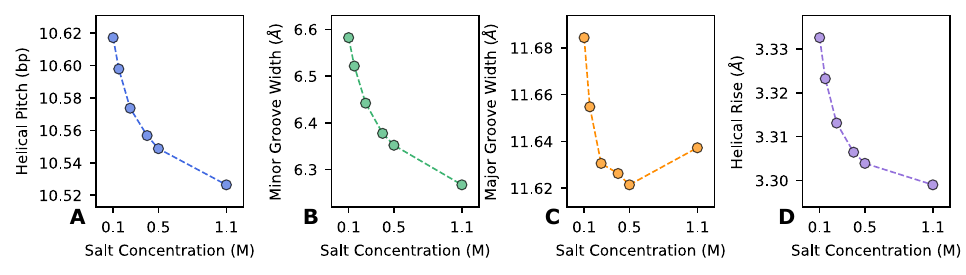}
\caption{(A-D) Dependence of the pitch length (A), minor (B) and major groove width (C) and helical rise (D) on the salt concentration. The results are averages from eight random 200-mers.}
\label{fig:groove_pitch_saltdep}
\end{figure*}

\noindent An indirect benefit of the good agreement between the local helical coordinates in oxDNA3 and cgNA+ is that oxDNA3 naturally captures higher-order structural features. Even though our parameterisation targeted only the single-step inter-base-pair parameters, finer properties like major/minor groove widths and the helical pitch length are organically contained in oxDNA3, a direct consequence of macro-structural properties being geometrically dictated by the local coordinates. For instance, the global helical pitch length is a direct consequence of how local twist step-sizes propagate across consecutive base pairs.

To quantify these effects across a diverse sequence space, we generated a De Bruijn sequence of order 5 and padded it into 16 distinct 78-mers. This construction guarantees that every possible pentamer motif is represented at least once in the testing library. Pentamers were selected because they span roughly half a turn of a standard B-DNA double helix and represent a sequence space that can be comfortably sampled. To eliminate end effects, the terminal five base steps on both sides of each strand were omitted from the analysis. Finally, because the local pitch values depend heavily on the exact coordinate framework utilised, all calculations of the pitch length adopted the ``Triad II'' definition described by Skoruppa et al.~\cite{Skoruppa17}.

Fig.~\ref{fig:pitch_and_groove_hist}A shows the probability density of the pitch length, yielding an average value of approximately 10.58 base pairs in oxDNA3 at a physiological salt concentration of $\rho_\text{s} = 0.15$ M. In contrast, the same calculation for oxDNA2 produces a highly peaked distribution centred around an average value of 10.60 base pairs, indicating a near-total absence of sequence-dependent pitch variation. The pitch length distribution in oxDNA3 spans a range that is 6 to 8 times wider than that of oxDNA2, with a maximum-to-minimum variation of about 0.8 base pairs, inheriting the fine-grained variance and details from all-atom force fields via cgNA+.

Figures~\ref{fig:pitch_and_groove_hist}B and C depict the corresponding distributions for the minor and major groove widths, respectively. Compared to cgNA+, where the minor and major groove widths cover spans of 4–8~$Å$ and 10.2–14~$Å$, the distributions generated by oxDNA3 are narrower. This relatively restricted range is mainly due to the absence of explicit phosphate groups and their associated degrees of freedom.
Because oxDNA3 lacks explicit phosphate atoms, tracking these groove widths required reconstructing phosphate positions from the rigid body frames using a mapping protocol detailed in Supplementary Data Sec.~\ref{Ssec:phosphate_mapping}. The local groove widths were subsequently evaluated using the standard Curves+ algorithmic convention~\cite{lavery_conformational_2009}.

We also investigated the dependence of these structural parameters on the salt concentration. Figures~\ref{fig:groove_pitch_saltdep}A–D show the results for the mean pitch length, minor and major groove widths, and helical rise, respectively. All observables decrease monotonically with rising salt concentration (except for the outlier in Fig.~\ref{fig:groove_pitch_saltdep}C). This general compaction is driven by the increasingly screened implicit electrostatic interactions at higher ionic strengths. For instance, the change in pitch length across the simulated salt range (Fig.~\ref{fig:groove_pitch_saltdep}A) matches trends previously reported for oxDNA2 as well as recent experimental observations~\cite{cruz-leon_twisting_2022, storm_dna_2026}. Similarly, the slight contraction of the helical rise shown in Fig.~\ref{fig:groove_pitch_saltdep}D closely tracks the behaviour of oxDNA2, an effect that has been also observed in all-atom simulations \cite{cruz-leon_twisting_2022}.

Notably, the minor groove width exhibits a substantially more pronounced variation across the salt concentration range than the major groove. This heightened sensitivity is expected, as the narrower baseline geometry of the minor groove concentrates a stronger negative electrostatic potential between the flanking backbones. Consequently, electrostatic screening dampens the strong local phosphate-phosphate repulsion within the minor groove more effectively, allowing it to narrow significantly more than the major groove as the duplex over-winds. This subtle effect provides further evidence of the intrinsic strengths of oxDNA3.

\subsubsection{Persistence Lengths, Elastic Moduli and Force-Extension Curve}\label{sec:lb_moduli_forcext}

\noindent While the sequence-dependent features of local elasticity were captured by matching the standard deviations of the model's inter-base-pair rotations to the predictions of cgNA+, assessing the long-range elastic behaviour of oxDNA3 DNA duplexes required investigating the predicted macroscopic bending and torsional persistence lengths.

A recent, systematic comparison of atomistic DNA force fields found that practically all of them overestimate the bending persistence length compared to experiments \cite{roldan-pinero_systematic_2024}. This fact indirectly affects our parameterisation through the underlying relationship between cgNA+ and the AMBER parmbsc1 force field. Thus, we adapted the optimisation approach to obtain a good match with the experimental consensus values of bending and torsional persistence length while, at the same time, retaining as much as possible of the predicted sequence dependence of cgNA+ in the standard deviations.

First, we recall that the DNA elastic moduli for tilt-tilt, $A^\text{t}$, roll-roll, $A^\text{r}$, twist-twist, $C$ and  twist-roll deformations, $G$, are length-scale-dependent.
This scale dependence, which is even seen in double-stranded worm-like chain models of biopolymers \cite{everaers_fluctuations_1995}, but is in DNA dominated by the effect of next-to-nearest neighbour interactions \cite{Skoruppa21}, can be extracted via the Fourier-transform of the stiffness matrix, also known as $q$-stiffness, and used to calculate the bending and torsional persistence lengths \cite{nomidis_twistbend_2017}. A significant advantage of working in Fourier space is also that surprisingly accurate values for these moduli can be extracted from remarkably short dsDNA strands \cite{laeremans_insights_2024}.

\begin{figure}[htbp!]
\centering
\includegraphics[width=0.48\textwidth]{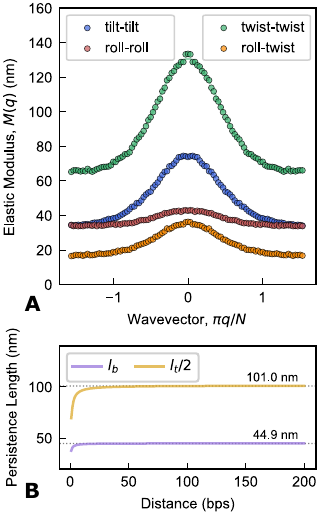}
\caption{(A) Fourier-space or $q$-stiffness of a random 200-bp duplex: The image gives the tilt-tilt ($A^t$), roll-roll ($A^r$), twist-twist ($C$) and twist-roll ($G$) moduli as function of the Fourier-space momentum component $q$. (B) Average length dependence of the longitudinal and torsional persistence length of eight random 200-bp sequences.}
\label{fig:random_moduli_lp}
\end{figure}

Fig.~\ref{fig:random_moduli_lp}A shows the Fourier-space entries of the $q$-stiffness $A^\text{t}_q, A^\text{r}_q, C_q$ and $G_q$ for tilt, roll, twist and twist-roll coupling \cite{Marko94}, respectively, averaged over eight random 200-bp duplexes in oxDNA3.
The dominating modulus across all $q$-vectors is the twist-twist modulus, leading to a torsional persistence length $l_\text{t}/2$ that is typically a factor 2-2.5 larger than the bending persistence length $l_\text{b}$.
Looking at the remaining elastic terms, the tilt-tilt modulus $A^\text{t}_q$ is larger than the roll-roll modulus $A^\text{r}_q$ on longer length scales ($q\to0$), but reaches comparable values on shorter length scales ($q\to\pm\pi/2$). 
This convergence of tilt and roll $q$-stiffness reflects the local limit: the non-local contributions that make tilt stiff at long wavelengths vanish, leaving tilt governed mainly by the same local backbone-bending physics as roll \cite{Skoruppa21}.
This behaviour also means that `rolling' is the soft mode of deformation and dominates the bending persistence length $l_\text{b}$, whereas `tilting' acts as the stiffer mode.

Fig.~\ref{fig:random_moduli_lp} B depicts the average bending and torsional persistence length $l_\text{b}$ and $l_\text{t}/2$ in oxDNA3 versus the distance in base pairs, obtained from $q$-dependent moduli \cite{Skoruppa21} calculated individually for each of the eight sequences considered and subsequently averaged.
The asymptotic values of $l_\text{b}\approx44.9$ nm and $l_\text{t}/2\approx101.0$ nm, respectively, are reached over distances of about 50 base pairs (see also Supplementary Fig.~\ref{Sfig:lp_seqdep}). These values are in excellent agreement with the established experimental consensus, where $l_\text{b} \approx 42\text{--}50$ nm and $l_\text{t}/2 \approx 90\text{--}110$ nm \cite{bryant_structural_2003, laeremans_insights_2024}.
The individual moduli and persistence lengths of the eight replicas were almost identical, with asymptotic values within $0.3$ nm of the collective average.

Notably, the introduction of major and minor grooves in oxDNA2 inherently generates a non-zero twist-bend (twist-roll) coupling parameter, $G_{q}$ \cite{nomidis_twistbend_2017}. This structural asymmetry couples the thermal bending and twisting modes, which consequently depresses the effective torsional persistence length.
In the parameterisation of oxDNA3, we resolved this limitation by increasing the intrinsic twist stiffness $C$ via a slightly stiffer backbone during the preconditioning step.

\begin{figure}[htbp!]
\centering
\includegraphics[width=0.49\textwidth]{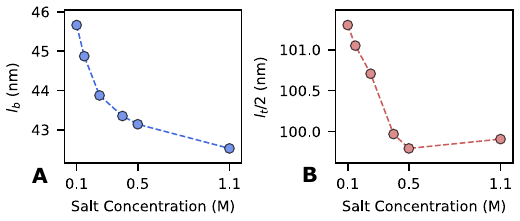}
\caption{(A,B) Dependence of the longitudinal persistence length $l_\text{b}$ (A) and torsional persistence length $l_\text{t}/2$ (B) on the salt concentration. Every point is obtained by averaging over eight 200-mers.}
\label{fig:lp_saltdep}
\end{figure}

We also measured the dependence of the bending and torsional persistence lengths on the salt concentration. The results, shown in Fig.~\ref{fig:lp_saltdep} A and B, respectively, are for salt concentrations between $\rho_\text{s}=0.1$ and 1.1~M, and based on eight 200 bp long random sequences. Up to salt concentrations of $\rho_\text{s}=0.5$~M the decrease in bending persistence length is very comparable to oxDNA2 and around 5.5-6\%, but levels off slightly more quickly than in oxDNA2 at higher salt concentrations. Overall, this decrease in bending persistence length with increasing salt concentration is compatible with experimentally reported values \cite{dong_origin_2024}.

The torsional persistence length is only weakly affected by the salt concentration and decreases by around 1.5\% up to salt concentrations of $\rho_\text{s}$ = 0.5 M, which mirrors the decrease in torsional stiffness reported for oxDNA2, but is smaller than the 5-10\% decrease in monovalent salt between $\rho_\text{s}$ = 0.1 M and 0.5 M that has been measured in experiments \cite{kriegel_probing_2017}.

\begin{figure}[htbp!]
\centering
\includegraphics[width=0.49\textwidth]{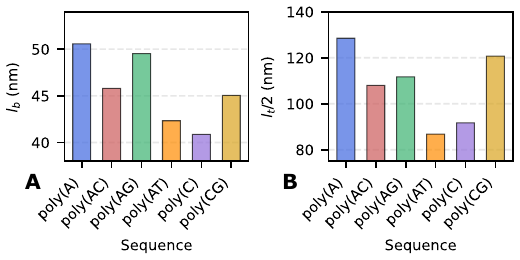}
\caption{(A,B) Sequence-dependent bending persistence length (A) and torsional persistence length $l_\text{t}/2$ (B) of 200-bp-long homopolymer tracts. Note that the scale on the $y$ axis does not start from zero.}
\label{fig:seqdep_lp}
\end{figure}

Fig.~\ref{fig:seqdep_lp} A and B depict the asymptotic values of the bending and torsional persistence lengths $l_\text{b}$ and $l_\text{t}$ in oxDNA3 across various homopolymer tracts. Two sequences, poly(A) (identical to poly(T) due to complementarity) and poly(AT), stand out: despite sharing the same AT-content, poly(A) emerges as the stiffest sequence, with the longest bending and torsional persistence length, whereas poly(AT) is noticeably softer. The torsional persistence lengths shown in Fig.~\ref{fig:seqdep_lp} B broadly follow the relative sequence dependence of the bending persistence lengths. Note that we utilised the unique base-pairing functionality available in our model to obtain these data. This feature guarantees that nucleotides can only hybridise with a dedicated partner to form regular duplexes, thereby eliminating self-hybridisation and preventing structural defects, such as those arising from strand translocation, within the duplexes. This configuration allows for a direct comparison to cgNA+, as a similar filtering was applied during its parameterisation.

\begin{figure}[htbp!]
\centering
\includegraphics[width=0.45\textwidth]{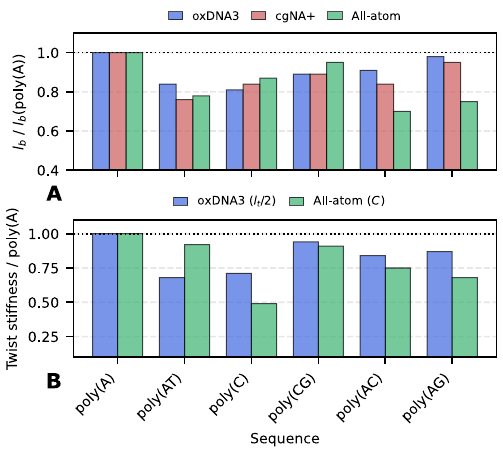}
\caption{(A,B) Comparison between relative bending persistence length (A) and torsional stiffness (B) in oxDNA3, cgNA+ and all atoms measurements.}
\label{fig:seqdep_lp_comp}
\end{figure}

It is instructive to compare these findings to other published results \cite{Sharma23b, gardasevic_impact_2024}. Due to the above mentioned discrepancies between all-atom simulations and experiments, we do this in an indicative, semi-quantitative manner.
Table~\ref{tab:sd_lb} shows the relative bending persistence lengths $l_\text{b}$ in oxDNA3, cgNA+ and all-atom simulations normalised to the respective values of poly(A) tracts with absolute values in nm given in brackets for reference. For a simpler visual comparison, the same relative data is also shown in Fig.~\ref{fig:seqdep_lp_comp} A.
First of all, oxDNA3 reproduces the fact that poly(A) is the stiffest sequence. Based on this normalisation, there is good or very good agreement in the relative values between oxDNA3 and cgNA+ for poly(C), poly(CG) and poly(AG) tracts. Conversely, poly(AT) and poly(AC) tracts show a modest disagreement of 7-8\%.  
The agreement between cgNA+ and all-atom simulations is good or very good for poly(AT), poly(C) and poly(CG) tracts, but a larger discrepancy emerges for poly(AC) and poly(AG) tracts. This observation is somewhat surprising given that both datasets are directly or indirectly derived from AMBER parmbsc1 force field.

\begin{table}[htbp!]
\centering
\begin{tabular}{|c|c|c|c|}
\hline
& $l_\text{b}$ oxDNA3 & $l_\text{b}$ cgNA+ \cite{Sharma23b} & $l_\text{b}$ all-atom \cite{gardasevic_impact_2024} \\
\hline\hline
A  & 1.0  (50.57) & 1.0 (86.14)  & 1.0  (75.48) \\
\hline
AT & 0.84 (42.36) & 0.76 (65.72) & 0.78 (58.97) \\
\hline
C  & 0.81 (40.90) & 0.84 (72.19) & 0.87 (65.40) \\
\hline
CG & 0.89 (45.10) & 0.89 (76.50) & 0.95 (71.79) \\
\hline
AC & 0.91 (45.81) & 0.84 (71.93) & 0.70 (52.67) \\
\hline
AG & 0.98 (49.55) & 0.95 (81.83) & 0.75 (56.61) \\
\hline
\end{tabular}
\caption{Sequence-dependent bending persistence lengths $l_\text{b}$ of various homopolymer tracts in oxDNA3, cgNA+ and all-atom simulations with the AMBER parmbsc1 force field at temperature $T$ = 300 K and salt concentrations $\rho_s$=150 mM (oxDNA3 and cgNA+) and 200 mM (all-atom), respectively. The relative values have been normalised against the bending persistence length of the poly(A) tract. The values in brackets are absolute values in nm. We converted cgNA+ values from base pairs to nm assuming an average rise of 0.34 nm per base pair.}
\label{tab:sd_lb}
\end{table}

The results presented in Table~\ref{tab:sd_lt} compare the relative torsional persistence lengths $l_\text{t}/2$ in oxDNA3 to the twist moduli $C$ in all-atom simulations with absolute values in nm given in brackets for reference. Similarly, for a simpler visual comparison the relative data is given in Fig.~\ref{fig:seqdep_lp_comp} B.
The results are slightly more mixed. The comparison should, however, be regarded as only indicative. First, it is not clear whether the $C$ of Ref.~\cite{gardasevic_impact_2024}, obtained by inverting the covariance matrix of bending, twisting and stretching variables, corresponds to the effective twist stiffness that includes twist--bend coupling, as $l_\text{t}/2$ does, or to a bare stiffness that does not; it also includes stretching, which our framework~\cite{Skoruppa21} does not. Second, $C$ is averaged over sub-fragments of $\gtrsim 10$,bp, a range in which the torsional persistence length has not yet plateaued, either in our model or in the all-atom analysis of Ref.~\cite{Skoruppa21}.

Applying the same normalisation with respect to poly(A) tracts, we obtain again poly(A) as the stiffest sequence, and observe reasonable agreement between oxDNA3 and all-atom simulations for the relative values of poly(CG) and poly(AC) tracts, whereas the relative results for poly(AT), poly(C) and poly(AG) tracts differ more significantly, by more than 20\%. Based on the reasonable agreement of relative persistence lengths between oxDNA3 and cgNA+ in Table \ref{tab:sd_lb}, we argue that some of these differences might be inherited from cgNA+. However, concrete data of the torsional persistence length or twist moduli in cgNA+ is currently unavailable.

\begin{table}[htbp!]
\centering
\begin{tabular}{|c|c|c|}
\hline
& $l_\text{t}/2$ oxDNA3 &  $C$ all-atom \cite{gardasevic_impact_2024}\\
\hline\hline
A  & 1.0  (128.51) &  1.0  (120.00) \\
\hline 
AT & 0.68 (86.89)  &  0.92 (110.74) \\
\hline
C  & 0.71 (91.76)  &  0.49 (59.12)  \\
\hline
CG & 0.94 (120.81) &  0.91 (110.29) \\
\hline
AC & 0.84 (107.97) &  0.75 (89.56)  \\
\hline
AG & 0.87 (111.76) &  0.68 (81.62)  \\
\hline
\end{tabular}
\caption{Sequence-dependent torsional persistence length $l_\text{t}/2$ (oxDNA3) and twist modulus $C$ (all-atom simulations with the AMBER parmbsc1 force field, Ref.~\cite{gardasevic_impact_2024}) of various homopolymer tracts. No results are available for cgNA+. The relative values have been normalised against the torsional persistence length or twist modulus of the poly(A) tract. The values in brackets are absolute values in nm.}
\label{tab:sd_lt}
\end{table}

We complete our analysis of the elastic properties of oxDNA3 with a look at force-extension curves. For this purpose we simulated 10 random 150-bp duplexes at $T=23^\circ$~C and applied forces up to 40 pN (see SI Sec.~\ref{Ssec:sim_meth} for full details of the simulation protocol).

Fitting the averaged extension of the sequences to an extensible worm-like chain (EWLC) model~\cite{odijk_stiff_1995} (see Eq.~\ref{ewlc}) produces a stretch modulus
$K=2141$ pN, a bending persistence length $l_\text{b}=53.6$ nm and a contour length $l_0=42.6$ nm. These values are close to the published oxDNA2 results of $K = 2708$ pN, $l_\text{b} = 49.3$ nm, and $l_0 = 44.6$ nm \cite{chhabra_computing_2020}, with oxDNA3 duplexes emerging, from this dataset, slightly more extensible and shorter on average.

Notably, while the stretch modulus $K$ in oxDNA3 represents an improvement over oxDNA2 by shifting closer to the experimental window of $1000\text{ pN} \le K \le 1500\text{ pN}$ \cite{deltoro_accurate_2014, dohnalova_temperature_2024}, the model remains significantly overstiff along its contour.

\begin{figure}[htbp!]
\centering
\includegraphics[width=0.495\textwidth]{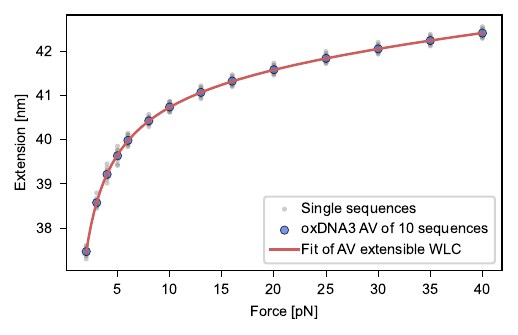}
\caption{Force-extension curve. Shown is the average extension of 10 random sequences in oxDNA3 and a fit with the extensible wormlike chain model. AV, average; WLC, worm-like chain.}
\label{fig:force_extension}
\end{figure}

From the force–extension measurements, we can also extract an estimate of the average base-pair rise by dividing the fitted contour length ($l_{0}$) by the number of base pairs. For oxDNA3, we obtain a value between $3.35\text{ \AA}$ (from the fit of the average extension) and $3.30\text{ \AA}$ (from the average of the individual fits to the extension). For comparison, the average base-pair rise in sequence-averaged oxDNA2 is $3.46\text{ \AA}$. While the oxDNA3 values are in relatively good agreement with the average rise of $3.35\text{ \AA}$ reported for several all-atom force fields (including AMBER parmbsc1, CHARMM36, and DES-Amber) \cite{tucker_development_2022}, they are slightly lower than, and incompatible with, the average rise of $3.4\text{ \AA}$ observed in high-precision force–extension experiments \cite{deltoro_accurate_2014}. However, the aforementioned average rise in all-atom simulations was itself found to be approximately $0.1\text{ \AA}$ larger than the rise reported in experimental X-ray reference structures, although these are not captured in solution environment conditions. Consequently, providing a definitive assessment of how well the base-pair rise in oxDNA3 aligns with other methodologies remains challenging.

\subsubsection{Comparison with Cryo-EM Structures}

\begin{figure*}[htbp!]
\centering
\includegraphics[width=0.995\textwidth]{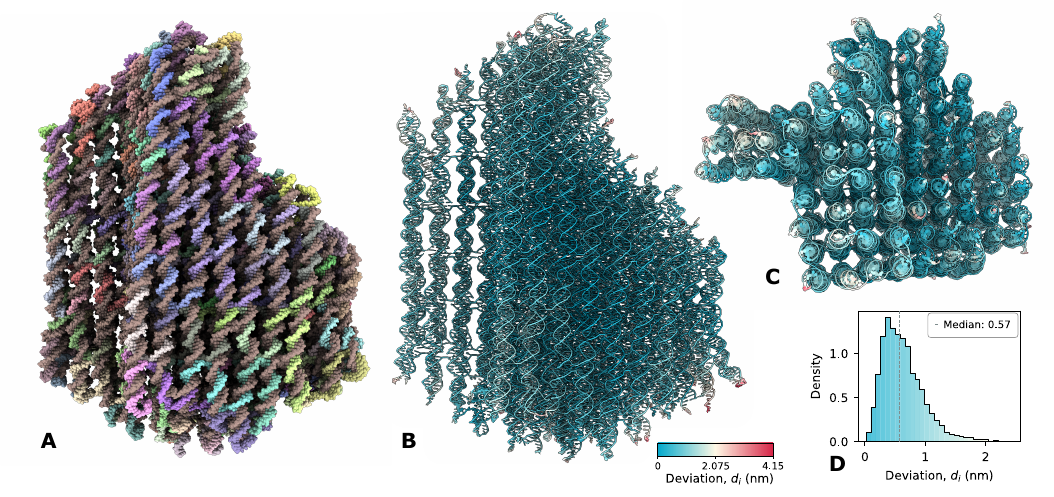}
\caption{DNA origami pointer. (A) Cryo-EM reference structure, coloured by strand. (B, C) Two orientations of the mean structure from one oxDNA3 trajectory, coloured by the per-nucleotide deviation $d_i$ from the reference structure in (A). (D) Histogram of $d_i$ for the scaffold nucleotides, obtained from three trajectories, coloured on the same scale as (B, C).}
\label{fig:pointer}
\end{figure*}

\noindent The oxDNA model has been extensively used to study the structural and mechanical properties of DNA nanostructures, ranging from simple motifs to large-scale origami designs, owing to its ability to capture sequence-averaged structural and mechanical properties of short duplexes on the nucleotide-level at fraction of the computational cost of all-atom simulations.
With the introduction of oxDNA3, it is important to verify that this updated force field does not compromise the quality of structural predictions for nanostructures relative to its predecessor. As a simple consistency test, we simulated a multi-layer DNA origami pointer nanostructure \cite{kube2020revealing, pdb_7are} (PDB ID 7ARE, see Fig.~\ref{fig:pointer}A) with oxDNA3, using as reference the PDB structure.

In all analyses, configurations were aligned on the scaffold nucleotides only, so that the flexible single-stranded staple overhangs, which are designed to prevent unspecific interactions between structures, do not distort the superposition of the structure's core.
To assess the global stability of the structure, we computed the RMSD of each frame from the reference over three independent trajectories. After equilibration, the RMSD fluctuated around a steady value, with a time-averaged RMSD (over all nucleotides) of approximately 1.03 nm.

To assess local deviations, we computed the mean structure of each trajectory, aligned it to the reference, and analysed the per-nucleotide deviation $d_i = \lVert \langle \mathbf{r}_i \rangle - \mathbf{r}_{\mathrm{ref},i} \rVert$,
where $\langle \mathbf{r}_i \rangle$ is the time-averaged position of nucleotide $i$ after alignment. As shown in Fig.~\ref{fig:pointer}B--D, the mean structure agrees well with the reference: the median $d_i$ over the scaffold nucleotides is 0.57 nm, with smaller values at the core of the structure and larger values towards its edges.
We stress that this comparison is intended only as a simple consistency check on a single, well-characterised nanostructure, rather than a comprehensive benchmark of oxDNA3 across varied nanostructure classes.

\section{Discussion and Conclusions}\label{sec:discussion_conclusions}

\noindent Coarse-grained models of DNA occupy a range of positions along a trade-off between resolution and accessible time and length scales. The oxNA suite of models, to which oxDNA3's predecessor oxDNA2 belongs, was designed to sit between all-atom and continuous models: one rigid body per nucleotide, with bespoke backbone, stacking, excluded volume, hydrogen-bonding, cross-stacking, coaxial stacking and implicit electrostatic interaction, tuned to reproduce primarily the thermodynamics of the duplex formation and a good representation of ssDNA and dsDNA average structure.
This resolution has made it particularly suited for structural transitions, strand displacement kinetics, and nanostructure design. Its principal weakness, addressed here in the development of oxDNA3, is the flip side of that design choice. Because oxDNA2 nucleotides are geometrically identical regardless of base identity, and its interactions carry only base-step dependence and do not depend on the flanking sequence, the model reproduces average duplex structure and mechanics but not the sequence-dependent curvature and elasticity that are well established experimentally and atomistically, and which are increasingly implicated in biological regulation via the mechanical code of the genome and in sequence-specific protein-DNA recognition.

oxDNA3 is best understood as an attempt to import into the oxDNA framework the sequence-specific structural and mechanical features of DNA as captured by the cgNA+ model, which provides an efficient and highly accurate description of small fluctuations about the duplex reference state at all-atom resolution, without sacrificing the thermodynamic fidelity and the particle-based, dynamical character of the previous versions of the model.
In this sense oxDNA3 is a genuinely complementary development to cgNA+ rather than a competitor to it. cgNA+ remains the more accurate, detailed and comprehensive description of small fluctuations about the ground state, while oxDNA3 aims to reproduce those same statistics dynamically, in a model that can also simulate denaturation, large deformations and multi-strand assemblies that are permanently outside cgNA+'s scope.

The central methodological change in oxDNA3 is the introduction of parameters that depend not just on the sequence of a pair of interacting nucleotides, but on their tetramer context, \textit{i.e.} the flanking bases on either side on the same strand or, for cross-stacking, on the dual base step spanning both strands.
This has been applied to the backbone, excluded-volume, stacking and cross-stacking interactions. The cross-stacking interaction in particular has been qualitatively redesigned. Rather than the strand-symmetric form used in oxDNA2, oxDNA3 differentiates cross-stacking along the 3'3'- and 5'5'-diagonals of a base-pair step, providing the physical mechanism through which sequence-dependent roll emerges from the cooperative interplay of cross-stacking and propeller twist, rather than being imposed by mandate.
Similar adaptations have been made to accommodate sequence-specific tilt, twist and rise.
Complementing this, the nucleotide geometry itself was revised to reflect the true size difference between purine and pyrimidine bases, with distinct hydrogen-bonding site placements for the two base classes, replacing the single geometry used for all nucleotides in oxDNA2.

The parameterisation was correspondingly reformulated to fit a dual-objective optimisation. A thermodynamic cost function penalises deviations of simulated melting temperatures from SantaLucia's nearest-neighbour predictions, exactly as in previous oxDNA versions.
A new geometric cost function, based on the Jeffreys divergence between the distributions of helical coordinates in oxDNA3 and in cgNA+, drives the sequence-specific structural and mechanical fit. An analytic expression for this divergence and its gradient and configurational reweighting make a gradient-based optimisation in the vastly increased parameter space tractable.
The two objectives were optimised iteratively rather than jointly, reflecting their very different computational costs, and the resulting high-dimensional optimisation of the geometric cost function was made practicable through a GPU-based implementation of the workflow using the PyTorch framework.

Many parameters that are sequence-independent or depend only on the sequence of the base step in previous versions of oxDNA now carry a dependence on the tetramer sequence or dual-base step. While this change increases the number of model parameters significantly, it would be incorrect to regard all of them as independent and freely tunable. A more appropriate interpretation is that we incorporate a sequence-specific modulation of certain parameters that control distinct physical features, taking into account that the way in which two nucleotides in a base step interact does not only depend on their sequence, but it is also influenced by their flanking neighbours. We introduced this influence directly into the interactions at the base-step level.

The resulting model was shown to reproduce a substantial range of sequence-dependent phenomena.
The stacking propensities in ssDNA exhibit a purine-purine/purine-pyrimidine/pyrimidine-pyrimidine hierarchy that emerged from the training and is in qualitative agreement with both all-atom and experimental data.
Sequence-dependent means and covariances of tilt, roll, twist and rise are in good quantitative agreement with cgNA+ for random duplexes that were not used in the training.
Consequently, oxDNA3 features sequence dependence in pitch length, minor and major groove width, and salt-dependent helical parameters, which were all essentially sequence-independent in oxDNA2.

Sequence-dependent bending and torsional persistence lengths in oxDNA3 differentiate, for example, the stiffer poly(A) from the softer poly(AT) tracts despite identical base composition, again in agreement with commonly accepted experimental and simulation results.
These new structural features are present in oxDNA3 while the familiar thermodynamic accuracy against SantaLucia's predicted melting temperatures, with an RMSD of around 2.9 K across 5-, 8- and 15-mers, is retained.

As a consistency check, we also verified that oxDNA3 reproduces the cryo-EM structure of a multi-layer DNA origami pointer well, with a median per-nucleotide deviation of 0.57 nm from the reference.

Taken together, the results support our central claim that sequence-specific curvature and elasticity can be added to the oxDNA framework as an emergent consequence of modified, directionally- and context-dependent pairwise interactions, rather than by imposing sequence-dependent structure directly, while retaining the thermodynamic behaviour that has made oxDNA useful for nanotechnology applications.
This is consistent with our first-principles philosophy for coarse-grained modelling of nucleic acids, which identifies the minimal set of physical ingredients that is sufficient to reproduce the target phenomenology.

Some limitations of oxDNA3 are worth summarising at this point.
First, the geometric target of cgNA+ itself is a fit to the AMBER parmbsc1 force field, which is known to overestimate the bending persistence length relative to the experimental consensus value. oxDNA3 addresses this by deliberately targeting the experimental persistence length rather than matching cgNA+ exactly by introducing an offset to the target values.
Moreover, several interactions rely on symmetrisation or averaging approximations where no direct sequence-dependence data is available, for instance the coaxial stacking at blunt ends or parameter values for terminal base steps where no complete tetramer is defined. These pragmatic choices should be regarded as provisional and not fully based on first principles.
Furthermore, the absence of explicit phosphate groups in oxDNA3's rigid-base representation means groove widths must be reconstructed rather than measured directly. The resulting distributions are narrower than those in cgNA+, but it is currently unknown whether this reflects a genuine model limitation of oxDNA3 or is simply due to the loss of the additional backbone degrees of freedom that are present in cgNA+.
Finally, the force-extension stretch modulus, while closer to experimental values than in oxDNA2, remains appreciably higher than measured values, indicating that some aspects of dsDNA extensibility are not yet fully captured.

Looking forward, oxDNA3's combination of sequence-specific mechanics with the existing capacity for large-scale, dynamical simulation opens several directions, for instance, quantitative studies of sequence-dependent cyclisation probabilities extending previous work and testing whether the newly captured curvature and elasticity resolves known discrepancies with experiment \cite{harrison_identifying_2019}, or validation of model features against very large cryo-EM-resolved assemblies for increased accuracy.
In the longer term, the sequence-specific structural accuracy demonstrated here is a natural prerequisite for a more general-purpose coupling of oxDNA to coarse-grained protein models, where indirect readout of DNA shape and mechanics by proteins is often sequence-critical.
The model's availability and versatility should make these extensions accessible to the wider community.

\section{Code Availability}

\noindent oxDNA3 is part of the LAMMPS CG-DNA package, which is available for download through the LAMMPS website at \url{https://www.lammps.org} and also available from the oxDNA standalone code repository at \url{https://github.com/lorenzo-rovigatti/oxDNA}.

\section{Acknowledgements}

\noindent This work was supported by the UK Engineering and Physical Sciences Research Council [grant number EP/V06231X/1].
We acknowledge very helpful discussions with J. Maddocks, R. Sharma, E. Carlon, and E. Skoruppa.
Results were obtained using the ARCHIE-WeSt High-Performance Computing Facility (\url{https://www.archie-west.ac.uk}) based at the University of Strathclyde.

\bibliography{references}

\clearpage









\setcounter{section}{0}
\def\thesection{\Alph{section}}
\def\thesubsection{\arabic{subsection}}
\def\thesubsubsection{\alph{subsubsection}}

\setcounter{figure}{0}
\setcounter{table}{0}
\setcounter{equation}{0}
\renewcommand{\thefigure}{S\arabic{figure}}
\renewcommand{\theHfigure}{S\arabic{figure}}
\renewcommand{\thetable}{S\Roman{table}}
\renewcommand{\theHtable}{S\Roman{table}}
\renewcommand{\theequation}{S\arabic{equation}}
\renewcommand{\theHequation}{S\arabic{equation}}

\setlength{\parindent}{0pt}
\setlength{\parskip}{1em}

\onecolumngrid

\begin{center}
{\Large\bf Supplementary Data}\\
{\Large oxDNA3: Introducing sequence-dependent curvature and elasticity\\into a coarse-grained DNA model}
\end{center}

\section{oxDNA3 Potential}\label{Ssec:oxdna3_potential}

\begin{figure*}[htbp!]
\centering
\includegraphics[width=0.995\textwidth]{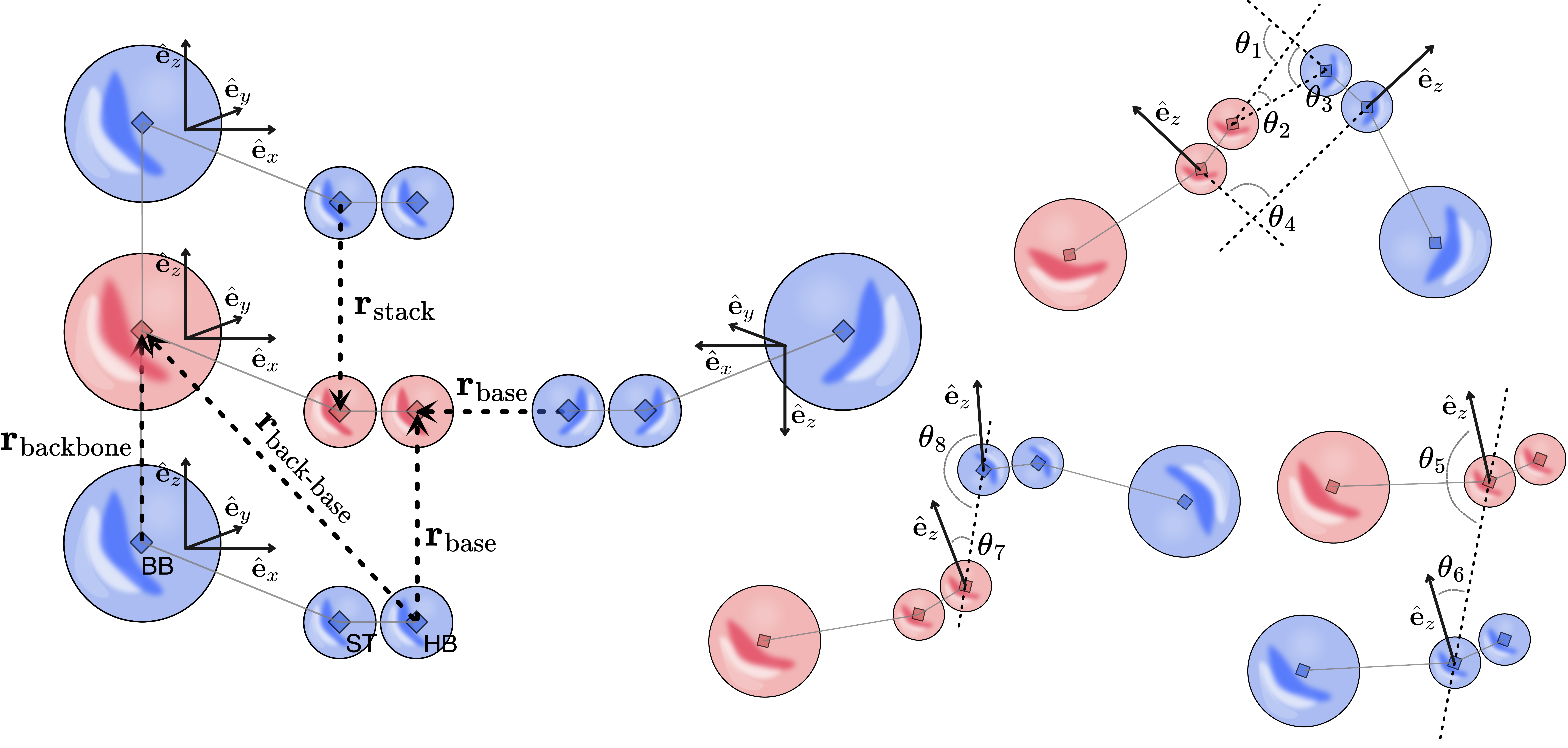}
\caption{Sketch of the angles, $\theta_1$ to $\theta_8$, and vectors, ${\bf r}_{\text {base}}$, ${\bf r}_{\text {stack}}$, ${\bf r}_{\text {backbone}}$ and ${\bf r}_{\text {back-base}}$ (${\bf r}_{\text {base-back}}$ goes from BB of the blue nucleotide to HB of the red) entering the oxDNA3 interaction potentials. The geometric quantities are shown as defined for the interaction acting on the red (labelled) nucleotide. $\hat {\bf{e}}_x$, $\hat {\bf{e}}_y$ and $\hat {\bf{e}}_z$ are the base, binormal and normal oxDNA vectors. BB, backbone site; ST, stacking site; HB, hydrogen-bonding site.}
\label{fig:angles_and_vectors}
\end{figure*}

In this section we provide the definition of the oxDNA3 potential. Sec. \ref{sec:oxdna3_model} in the main text contains a detailed description of its design choices and how it differs from previous versions.\\

\subsection{Basic Potential Forms and Modulation Factors}\label{Ssec:modulation_factors}

The elementary functions used to construct the potentials in oxDNA3 are the same as those used in the previous versions of the model. More specifically, these are the finite extensible nonlinear elastic (FENE) potential used in the backbone interaction to provide connectivity
\begin{equation}
V_\mathrm{FENE}(r,\epsilon,r^0,\Delta)=-\frac{\epsilon}{2}\,\ln{\left(1-\frac{(r-r^0)^2)}{\Delta^2}\right)},
\end{equation}

the Morse potential used in the stacking and hydrogen bonding interaction
\begin{equation}
V_\mathrm{Morse}(r,\epsilon,r^0,a)=\epsilon\,\left(1-\exp{(-(r-r^0)a)}\right)^2,
\end{equation}

the harmonic potential used in the cross-stacking and coaxial stacking interaction
\begin{equation}
V_\mathrm{harm}(r,\kappa,r^0)=\frac{\kappa}{2}\left(r-r^0\right)^2,
\end{equation}

the Lennard-Jones potential used in the excluded volume interaction
\begin{equation}
V_\mathrm{LJ}(r,\epsilon,\sigma)=4\epsilon\left(\left(\frac{\sigma}{r}\right)^{12}-\left(\frac{\sigma}{r}\right)^{6}\right),
\end{equation}

the quadratic potential used for angular modulation
\begin{equation}
V_\mathrm{mod}(\theta, a, \theta^0) = 1-a(\theta-\theta^0)^2,
\end{equation}

the quadratic smoothing potential used to generate continuously differentiable continuations of truncated potentials 
\begin{equation}
V_\mathrm{smooth}(x, b, x^\text{c}) = b(x-x^\text{c})^2
\end{equation}
where $x,x^\text{c}$ can be either a distance or angle and its respective cutoff, and the Debye-H\"uckel potential used to model the implicit electrostatic interaction
\begin{equation}
V_\mathrm{DH}(r, T, I)=\frac{(q_\mathrm{eff}\,e)^2}{4\pi\epsilon_0\epsilon_\text{r}} \cdot \frac{\exp(-r/\lambda_{DH}(T,I))}{r}
\end{equation}
where $q_\mathrm{eff}$ is the effective charge,
\begin{equation}\label{eq:DH_lambda}
\lambda_\mathrm{DH}(T,I)=\sqrt{\frac{\epsilon_0\epsilon_\text{r} k_B T}{2\, N_A\,e^2\, I}}
\end{equation}
is the Debye screening length, $k_B$ is the Boltzmann constant, $\epsilon_0$ and $\epsilon_\text{r}$ are, respectively, the vacuum and relative dielectric permittivity, $e$ is the elementary charge, $N_A$ is Avogadro's number and $I$ is the ionic strength.

These basic functional forms are combined into the following six modulation factors. 
The radial part of the stacking and hydrogen bonding interaction is given by the modulation factor $f_1$:
\begin{equation}
f_1(r) = \left\{\
\begin{array}{lll}
V_\mathrm{Morse}\left(r,\epsilon,r^0,a\right) - V_\mathrm{Morse}\left(r^\text{c},\epsilon,r^0,a\right) &\mbox{if } r^\mathrm{low}\leq r\leq r^\mathrm{high},\\
\epsilon V_\mathrm{smooth}\left(r,b^\mathrm{low},r^\mathrm{c,low}\right) &\mbox{if } r^\mathrm{c,low} <r<r^\mathrm{low},\\
\epsilon V_\mathrm{smooth}\left(r,b^\mathrm{high},r^\mathrm{c,high}\right) &\mbox{if } r^\mathrm{high} <r<r^\mathrm{c,high},\\
0 & \mbox{otherwise}.
\end{array} \right.
\label{eq:f_1}
\end{equation}
Imposing the continuity and differentiability of $f_1$ implies
\begin{equation}
b^\mathrm{low} = \frac{a^2\left[e^{-a\left(r^\mathrm{low}-r^0\right)}-e^{-2a\left(r^\mathrm{low}-r^0\right)}\right]^2}{\left[\left(1-e^{-a\left(r^\mathrm{low}-r^0\right)}\right)^2-\left(1-e^{-a\left(r^\mathrm{c}-r^0\right)}\right)^2\right]},
\label{eq:bl_f1}
\end{equation}

\begin{equation}
r^\mathrm{c,low} = -\frac{a}{b^\mathrm{low}}\left(e^{-a\left(r^\mathrm{low}-r^0\right)}-e^{-2a\left(r^\mathrm{low}-r^0\right)}\right)+r^\mathrm{low},
\label{eq:rcl_f1}
\end{equation}
and analogous expressions for $b^\mathrm{high}$ and $r^\mathrm{c,high}$. 

The radial part of the cross-stacking and coaxial stacking potential is defined by the modulation factor $f_2$:
\begin{equation}
f_2(r) = \left\{\
\begin{array}{lll}
V_\mathrm{harm}\left(r,k,r^0\right) - V_\mathrm{harm}\left(r^\text{c},k,r^0\right) &\mbox{if } r^\mathrm{low}\leq r\leq r^\mathrm{high},\\
k V_\mathrm{smooth}\left(r,b^\mathrm{low},r^\mathrm{c,low}\right) &\mbox{if } r^\mathrm{c,low} <r<r^\mathrm{low},\\
k V_\mathrm{smooth}\left(r,b^\mathrm{high},r^\mathrm{c,high}\right) &\mbox{if } r^\mathrm{high} <r<r^\mathrm{c,high},\\
0 & \mbox{otherwise}.
\end{array} \right.
\label{eq:f_2}
\end{equation}
Imposing the continuity and differentiability of $f_2$ implies
\begin{equation}
b^\mathrm{low} = \frac{1}{2}\frac{r^0-r^\mathrm{low}}{r^\mathrm{c,low}-r^\mathrm{low}},
\label{eq:bl_f2}
\end{equation}
and
\begin{equation}
r^\mathrm{c,low} = r^\mathrm{low}-\frac{1}{r^\mathrm{low}-r^0}\left[(r^\mathrm{low}-r^0)^2-(r^\text{c}-r^0)^2\right],
\label{eq:rcl_f2}
\end{equation}
and analogous expressions for $b^\mathrm{high}$ and $r^\mathrm{c,high}$.

The radial part of the excluded volume interaction is regulated by the modulation factor $f_3$:
\begin{equation}
f_3(r) = \left\{\
\begin{array}{lll}
V_\mathrm{LJ}\left(r,\epsilon,\sigma\right) &\mbox{if } r\leq r^*,\\
\epsilon V_\mathrm{smooth}\left(r,b,r^\text{c}\right) &\mbox{if } r^* < r \leq r^\text{c},\\
0 & \mbox{otherwise}.
\end{array} \right.
\label{eq:f_3}
\end{equation}
Imposing the continuity and differentiability of $f_3$ implies 
\begin{equation}\label{eq:b_f3}
b = \frac{4 \left(6 \left(\sigma/r^*\right)^7 - 12 \left(\sigma/r^*\right)^{13}\right)^2}{\sigma^2\left(\left(\sigma/r^*\right)^{12} - \left(\sigma/r^*\right)^6\right)}
\end{equation}
\begin{equation}\label{eq:rc_f3}
r^\text{c} = r^* - \frac{2 \sigma \left(\left(\sigma/r^*\right)^{12} - \left(\sigma/r^*\right)^6\right)}{6 \left(\sigma/r^*\right)^7 - 12 \left(\sigma/r^*\right)^{13}}.
\end{equation}

The angular modulation factor $f_4$ used in the stacking, cross-stacking, coaxial stacking and hydrogen-bonding interaction is defined as
\begin{equation}
f_4(\theta) = \left\{\
\begin{array}{lll}
V_\mathrm{mod}\left(\theta,a,\theta^0\right) &\mbox{if } \theta^0-\Delta\theta^* \leq \theta \leq \theta^0+\Delta\theta^*,\\
V_\mathrm{smooth}\left(\theta,b,\theta^0-\Delta\theta^\text{c}\right) &\mbox{if } \theta^0-\Delta\theta^\text{c} <\theta<\theta^0-\Delta\theta^*,\\
V_\mathrm{smooth}\left(\theta,b,\theta^0+\Delta\theta^\text{c}\right) &\mbox{if } \theta^0+\Delta\theta^* <\theta<\theta^0+\Delta\theta^\text{c},\\
0 & \mbox{otherwise}.
\end{array} \right.
\label{eq:f_4}
\end{equation}
Imposing the continuity and differentiability of $f_4$ implies
\begin{equation}
b = \frac{a\,\Delta\theta^*}{\Delta\theta^\text{c}-\Delta\theta^*}.
\label{eq:b_f4}
\end{equation}
and
\begin{equation}
\Delta\theta^\text{c} = \frac{1}{a\,\Delta\theta^*},
\label{eq:dts_f4}
\end{equation}

The angular modulation factor $f_5$ used in the stacking and coaxial stacking interaction is calculated via
\begin{equation}
f_5(x) = \left\{\
\begin{array}{lll}
1.0 & \mbox{if } x \geq 0 ,\\
V_\mathrm{mod}(x,a,0) & \mbox{if } x^* < x < 0, \\
V_\mathrm{smooth}(x,b,x^\text{c}) & \mbox{if } x^\text{c} < x < x^*,\\
0 & \mbox{otherwise},
\end{array} \right.
\end{equation}
where, depending on the interaction, the argument $x$ is the cosine or negative cosine of an angle, i.e. $x=\pm \cos{(\phi)}$. Imposing the continuity and differentiability of $f_5$ implies
\begin{equation}
b = \frac{a^2 {x^*}^2}{1-a\, {x^*}^2};
\end{equation}
and
\begin{equation}
x^\text{c} = \frac{1}{a\, x^*}.
\end{equation}

The angular modulation factor $f_6$ used in the coaxial stacking interaction is defined as 
\begin{equation}
f_6(\theta)= \left\{\
\begin{array}{lll}
\frac{A}{2}(\theta-B)^2 &\mbox{if }\theta \ge B,\\
0 & \mbox{otherwise}.
\end{array} \right.
\end{equation}

\subsection{Interactions}\label{Ssec:interactions}

The functions and modulations defined in Sec. \ref{Ssec:modulation_factors} are combined to produce the oxDNA3 potential:
\begin{eqnarray}
V_\mathrm{oxDNA3} &=& \sum_{nn} \left(V_\mathrm{backbone} + V'_\mathrm{excv} + V_\mathrm{stack}\right)\nonumber\\
&+&  \sum_\mathrm{other\; pairs} \left(V_\mathrm{excv} + V_\mathrm{hbond} + V_\mathrm{cross-stack} + V_\mathrm{coax-stack} + V_\mathrm{elec}\right).
\end{eqnarray}
where the terms $V_\mathrm{backbone}, V_\mathrm{excv}, V_\mathrm{stack}, V_\mathrm{hbond}, V_\mathrm{cross-stack}, V_\mathrm{coax-stack}$ and $V_\mathrm{elec}$ account for the backbone connectivity, excluded volume, stacking, hydrogen bonding, cross-stacking, coaxial stacking and implicit electrostatic interaction, respectively. Here, $\sum_{nn}$ runs over all backbone-bonded pairs  and $\sum_\mathrm{other\; pairs}$ runs over all other interacting pairs.\\

Consider two interacting nucleotides, $i$ and $j$. A subset of the model 
parameters regulating their interactions depends either solely on the 
identity of the interacting bases themselves, or also on the type of their flanking nucleotides. Focusing on these sequence-dependent parameters, we distinguish between two cases depending on whether $i$ and $j$ are backbone-adjacent or not:

\begin{enumerate} 
    \item If the nucleotides $i$ and $j$ are backbone-adjacent, 
    assuming an implicit $3' \to 5'$ polarity ($3'-ij-5'$), the relevant 
    sequence is formed by the $3'$-neighbour of $i$, $3'(i)$, 
    nucleotides $i$ and $j$, and the $5'$-neighbour of $j$, $5'(j)$. 
    
    \item If the nucleotides $i$ and $j$ are not backbone-adjacent, 
    the relevant parameters depend not only on the types of $i$ and 
    $j$, but, depending on the specific parameter, also on the identities of either their respective $3'$-neighbours ($3'(i)$ and $3'(j)$)
    or their respective $5'$-neighbours ($5'(i)$ and $5'(j)$).
\end{enumerate}

In the formulation below, a parameter $\epsilon$ that depends on the types of the four nucleotides $l, i, j, k$ forming a tetramer is denoted with the superscript $lijk$. For example, mapping these positions to the sequence context where $l = 3'(i)$ and $k = 5'(j)$, if 
$\text{type}(3'(i)) = \text{A}$, $\text{type}(i) = \text{C}$, 
$\text{type}(j) = \text{T}$, and $\text{type}(5'(j)) = \text{G}$, then the 
parameter is written as $\epsilon^{3'(i)ij5'(j)} = \epsilon(\text{ACTG})$. 

Practically, every tetramer-dependent parameter represents a set of 256 distinct values. Each value regulates the interaction between two specific nucleotide types embedded within a unique local sequence context, and is optimised or constrained during parameterisation.

Similar considerations hold true for parameters depending solely on the types of the interacting nucleotides $i$ and $j$; in this case, we adopt the notation $\epsilon^{ij}$.

\subsubsection{Backbone Connectivity}\label{Ssec:backbone_connectivity}

The backbone sites (BB site in Fig. \ref{fig:angles_and_vectors}) of two consecutive nucleotides on the same strand are bonded via the finitely-extensible nonlinear elastic (FENE) potential, which maintains backbone connectivity:
\begin{equation}
V_\mathrm{backbone} = V_\mathrm{FENE}(r_\mathrm{backbone},\epsilon_\mathrm{backbone}, r^{0,3'(i)ij\,5'(j)}_\mathrm{backbone}, \Delta^{3'(i)ij\,5'(j)}_\mathrm{backbone}).
\end{equation}
Here, $r_\mathrm{backbone}$ is the distance between the two interacting sites (see Fig. \ref{fig:angles_and_vectors}), $r^{0,3'(i)ij\,5'(j)}_\mathrm{backbone}$ specifies the equilibrium distance, and $\Delta^{3'(i)ij\,5'(j)}_\mathrm{backbone}$ controls the maximum stretching length. As bases are linked by several covalent bonds in physical DNA, the extensibility of the backbone accounts for both the rotation of these covalent bonds with respect to each other and the elastic extension of the bonds themselves.

\subsubsection{Excluded Volume}\label{Ssec:excluded_volume}

To prevent non-physical strand crossings and interpenetration, it is necessary to incorporate steric interactions.
Between two non-consecutive nucleotides on the same strand excluded volume interactions occur between all combinations of backbone and base (HB site in Fig. \ref{fig:angles_and_vectors}) sites:
 
\begin{eqnarray}
\label{eq:excl_nobn}
V_\mathrm{excv} &=& f_3(r_\mathrm{backbone};\epsilon_\mathrm{excv}, \sigma_\mathrm{backbone} ,r^*_\mathrm{backbone})+ f_3(r_\mathrm{backbone-base};\epsilon_\mathrm{excv}, \sigma_\mathrm{backbone-base} ,r^*_\mathrm{backbone-base})\nonumber\\
&+& f_3(r_\mathrm{base-backbone};\epsilon_\mathrm{excv}, \sigma_\mathrm{base-backbone} ,r^*_\mathrm{base-backbone})+ f_3(r_\mathrm{base};\epsilon_\mathrm{excv}, \sigma_\mathrm{base} ,r^*_\mathrm{base}),
\end{eqnarray}

The first term regulates the interaction between the two backbone sites of the interacting nucleotides, the second and third the interaction between the base site of one nucleotide and the backbone site of the other and $r_\mathrm{backbone}$, $r_\mathrm{base-backbone}$ and $r_\mathrm{backbone-base}$ are the corresponding distances.

Note that, for ease of notation, we have omitted from Eq.~\eqref{eq:excl_nobn} all parameters that are implicitly determined by continuity and differentiability constraints (for $f_3$, these are $b_\mathrm{excv}$ and $r^\mathrm{c}_\mathrm{excv}$, which are set via Eqs.~\eqref{eq:b_f3} and \eqref{eq:rc_f3}). We will adopt this same convention in the formulations below.

If the nucleotides are directly connected via a FENE potential, their backbone sites do not interact by excluded volume. Moreover,  in oxDNA3, some of the parameters regulating their steric interactions are tetramer-dependent:

\begin{eqnarray}
V'_\mathrm{excv} &=& f_3(r_\mathrm{backbone-base};\epsilon_\mathrm{excv}, \sigma_\mathrm{backbone-base} ,r^{*}_\mathrm{backbone-base})\nonumber\\
&+& f_3(r_\mathrm{base-backbone};\epsilon_\mathrm{excv}, \sigma_\mathrm{backbone-base} ,r^{*}_\mathrm{backbone-base})\nonumber\\
&+& f_3(r_\mathrm{base};\epsilon_\mathrm{excv}, \sigma^{3'(i)ij\,5'(j)}_\mathrm{base} ,r^{*,3'(i)ij\,5'(j)}_\mathrm{base})
\end{eqnarray}

Note that, since $\sigma^{3'(i)ij\,5'(j)}$ and $r^{*,3'(i)ij\,5'(j)}$ depend on the tetramer sequence, the omitted constrained parameters $b_\mathrm{excv}$ and $r^\text{c}_\mathrm{excv}$ inherit the same sequence dependence (see Eqs.~\eqref{eq:b_f3} and \eqref{eq:rc_f3})).

\subsubsection{Stacking}\label{Ssec:stacking}

Driven by the hydrophobic effect, the non-polar aromatic bases have a strong tendency to minimise exposure to the aqueous solvent by forming closely packed, coplanar stacks.
The model reproduces this physical mechanism by introducing a stacking interaction between bonded nucleotides.

The stacking potential, $V_\mathrm{stack}$, is given by a radial term which depends on the distance between the stacking sites, $r_\mathrm{stack}$, of the interacting nucleotides, modulated by angular terms that favour the mutual alignment of their base normals ($\hat{\mathbf{e}}_z$ in Fig. \ref{fig:angles_and_vectors}; angle $\theta_4$) and their alignment with the line connecting the two stacking sites ($\theta'_5, \theta'_6$). Specifically, to ensure that the normals of both interacting nucleotides point in the $5'$ direction, the angles entering the functional form of the stacking are conditionally defined. When computing the interaction exerted on a labelled nucleotide (shown in red in Fig. \ref{fig:angles_and_vectors}) by its $3'$ bonded partner, $\theta'_5=\pi-\theta_5$ and $\theta'_6=\theta_6$, where $\theta_5$ and $\theta_6$ are defined as in Fig. \ref{fig:angles_and_vectors}; conversely, if the interacting nucleotide is its $5'$ partner, $\theta'_5=\theta_5$ and $\theta'_6=\pi-\theta_6$.

Right-handed helicity is imposed via additional modulating factors that reduce the interaction to zero as left-handed twist increases. This modulation depends on the angles $\phi_1$ and $\phi_2$, which are the angles formed by $r_{\text{backbone}}$ and the cross products of the normals and the base vectors (namely the vector pointing towards the minor groove) of the two nucleotides ($\mathbf{e}_y$ in Fig. \ref{fig:angles_and_vectors}). If the interacting nucleotide is the $3'$ partner of the labelled nucleotide and $\hat{\bm e}_y$ and $\mathbf{\hat{e}}^\prime_y$ are associated with the labelled and partner nucleotides respectively, then $\mathrm{cos}(\phi_1)=\hat{\bm e}_y\cdot\mathbf{r}_{\text{backbone}}$ and $\mathrm{cos}(\phi_2)=\hat{\bm e}^\prime_y\cdot\mathbf{r}_{\text{backbone}}$. Otherwise, if it is the $5'$ partner, $\mathrm{cos}(\phi_1)=-\hat{\bm e}_y\cdot\mathbf{r}_{\text{backbone}}$ and $\mathrm{cos}(\phi_2)=-\hat{\bm e}^\prime_y\cdot\mathbf{r}_{\text{backbone}}$. $V_{_\mathrm{stack}}$ is defined as follows

\begin{eqnarray}
V_\mathrm{stack} &=& f_1(r_\mathrm{stack};\epsilon^{ij}_\mathrm{stack}(T),a_\mathrm{stack}, r^{0,3'(i)ij\,5'(j)}_\mathrm{stack}, r^{c,3'(i)ij\,5'(j)}_\mathrm{stack}, r^{\mathrm{low},3'(i)ij\,5'(j)}_\mathrm{stack} ,r^{\mathrm{high},3'(i)ij\,5'(j)}_\mathrm{stack})\nonumber\\
&\times& f_4(\theta_4;a^{3'(i)ij\,5'(j)}_\mathrm{stack,4},\theta^0_\mathrm{stack,4},\Delta\theta^{*,3'(i)ij\,5'(j)}_\mathrm{stack,4}) f_4(\theta'_5;a_\mathrm{stack,5},\theta^0_\mathrm{stack,5},\Delta\theta^*_\mathrm{stack,5})\nonumber\\
&\times& f_4(\theta'_6;a_\mathrm{stack,6},\theta^0_\mathrm{stack,6},\Delta\theta^*_\mathrm{stack,6}) f_5(-\cos\phi_1;a_\mathrm{stack,1},-\cos\phi^*_\mathrm{1,stack}) f_5(-\cos\phi_2;a_\mathrm{stack,2},-\cos\phi^*_\mathrm{2,stack})\nonumber.\\
\end{eqnarray}

Note that the implicitly defined parameters $r^\mathrm{c,low}_\mathrm{stack}$, $r^\mathrm{c,high}_\mathrm{stack}$, $b_\mathrm{4, stack}$ and $\Delta\theta^\text{c}_\mathrm{4, stack}$ (Eqs. \eqref{eq:b_f4},\eqref{eq:rcl_f1} and \eqref{eq:dts_f4}) inherit the sequence dependence of $r^{0,3'(i)ij\,5'(j)}_\mathrm{stack}, r^{c,3'(i)ij\,5'(j)}_\mathrm{stack}, r^{\mathrm{low},3'(i)ij\,5'(j)}_\mathrm{stack}, r^{\mathrm{high},3'(i)ij\,5'(j)}_\mathrm{stack}, a^{3'(i)ij\,5'(j)}_\mathrm{stack,4}$ and $\Delta\theta^{*,3'(i)ij\,5'(j)}_\mathrm{stack,4}$.

The stacking strength $\epsilon^{ij}_\mathrm{stack}(T)$ retains the same stepwise sequence dependence (i.e. it depends on the types of the interacting nucleotides) and temperature dependence as previous versions of the model \cite{sulc_sequencedependent_2012,snodin_introducing_2015}:
\begin{equation}
\epsilon^{ij}_\mathrm{stack}(T)=\eta^{ij}_\mathrm{stack}(1.3523 + 2.6717\, k_\text{B} T)
\label{eq:stacking_strength}
\end{equation} 
expressed in oxDNA energy units ($k_bT=0.1$ at $300K$), where $\eta^{ij}_\mathrm{stack}$ is a dimensionless temperature-independent sequence scaling factor reparameterised for oxDNA3.

\subsubsection{Hydrogen Bonding}\label{Ssec:hydrogen_bonding}

Complementary DNA bases interact via hydrogen bonding to form stable base pairs. Specifically, an adenine (A) base binds to a thymine (T) base by establishing two hydrogen bonds, whereas a cytosine (C) base binds to a guanine (G) base via three hydrogen bonds. These hydrogen bonds structurally constrain the bases, biasing them to align within the same plane with antiparallel normals while pointing toward one another.

The model reproduces this base-pairing mechanism through the hydrogen-bonding potential $V_\mathrm{hbond}$, which incorporates a radial term dependent on the distance between the base (or hydrogen bonding) sites of interacting nucleotides $r_\mathrm{base}$. This radial core is modulated by terms that encourage the colinear alignment of all four backbone and hydrogen-bonding sites involved, quantified by the angles $\theta_1, \theta_2$ and $\theta_3$ (Fig. \ref{fig:angles_and_vectors}). An additional factor, regulating the angle $\theta_4$, encourages the base plane normals to remain antiparallel. Finally, modulating terms are included to penalise configurations where the vector connecting the bonding sites deviates significantly from orthogonality with the base normals (measured through the angles $\theta_7$ and $\theta_8$, Fig. \ref{fig:angles_and_vectors}). 

$V_\mathrm{hbond}$ is given by
\begin{eqnarray}
V_\mathrm{hbond} &=& f_1(r_\mathrm{base};\epsilon^{ij}_\mathrm{hbond},a_\mathrm{hbond},r^0_\mathrm{hbond},r^\mathrm{low}_\mathrm{hbond}, r^\mathrm{high}_\mathrm{hbond})\nonumber\\
&\times& f_4(\theta_1;a_\mathrm{hbond,1},\theta^0_\mathrm{hbond,1},\Delta\theta^*_\mathrm{hbond,1})\; f_4(\theta_2;a_\mathrm{hbond,2},\theta^0_\mathrm{hbond,2},\Delta\theta^*_\mathrm{hbond,2})\nonumber\\
&\times& f_4(\theta_3;a_\mathrm{hbond,3},\theta^0_\mathrm{hbond,3},\Delta\theta^*_\mathrm{hbond,3})\; f_4(\theta_4;a^{ij}_\mathrm{hbond,4},\theta^0_\mathrm{hbond,4},\Delta\theta^{*,ij}_\mathrm{hbond,4})\nonumber\\
&\times& f_4(\theta_7;a_\mathrm{hbond,7},\theta^0_\mathrm{hbond,7},\Delta\theta^*_\mathrm{hbond,7})\; f_4(\theta_8;a_\mathrm{hbond,8},\theta^0_\mathrm{hbond,8},\Delta\theta^*_\mathrm{hbond,8})
\end{eqnarray}

As in previous versions of the model \cite{sulc_sequencedependent_2012,snodin_introducing_2015}, the hydrogen-bonding strength, $\epsilon_{\text{hbond}}^{ij}$, depends on the types of the interacting nucleotides $i$ and $j$ within the base pair. Consequently, this parameter is non-zero if and only if the interacting bases are complementary. Because oxDNA3 explicitly distinguishes between the physical sizes of purine and pyrimidine bases, its nucleotide geometry differs from that of oxDNA2. To accommodate this asymmetry, distinct hydrogen-bonding sites are assigned to purines and pyrimidines (see Sec. \ref{sec:oxdna3_nucleotide}).

\subsubsection{Cross-Stacking}\label{Ssec:cross_stacking}

The cross-stacking potential in oxDNA captures the cross-strand stacking of DNA bases across a duplex diagonals, specifically occurring between a base and the complement of one of its covalently bonded partners. In oxDNA3, this interaction not only provides additional thermodynamic stabilisation to the duplex but also helps modulate the relative orientation of adjacent base pairs (e.g., governing roll angles; see Sec. \ref{sec:oxdna3_model}). To achieve this structural tuning, the symmetry of the cross-stacking interaction has been modified. Unlike in oxDNA2, where the cross-stacking potential is symmetric with respect to whether the interacting nucleotide lies in the $3^{\prime }$ or $5^{\prime }$ direction, this directional symmetry is broken in oxDNA3 to distinctively handle a nucleotide's interaction with the complement of its $3^{\prime }$ versus its $5^{\prime }$ partner.

Similarly to the hydrogen-bonding potential, the cross-stacking potential, $V_{\text{cross-stack}}$, is defined by the product of a radial function governing the distance between base interaction sites ($r_{\text{base}}$) and appropriate angular modulations. These modulations govern the alignment of $\mathbf{r}_{\text{base}}$, the backbone-base vectors, and the base normals, captured by the angles $\theta_1$, $\theta_2$, $\theta_3$, and $\theta_4$. While the modulation of $\theta_4$ favours the antiparallel alignment of the base normals, the equilibrium values of $\theta_7$ and $\theta_8$ are chosen to split and regulate the interaction along the two distinct diagonals (see Fig. \ref{fig:asymm_crst_stk_fun_fo_scheme}). 
In the mathematical formulation below, we introduce the subscripts $3'3'$ and $5'5'$ to highlight two separate contributions, distinguishing the parts of the potential that regulate interactions along the $3'$ and $5'$ cross-diagonals within a duplex. The full cross-stacking potential is defined as 

\begin{eqnarray}
V_\mathrm{cross-stack}&=& f_4(\theta_1;a_\mathrm{cross,1},\theta^0_\mathrm{cross,1},\Delta\theta^*_\mathrm{cross,1})\; f_4(\theta_2;a_\mathrm{cross,2},\theta^0_\mathrm{cross,2}, \Delta\theta^*_\mathrm{cross,2}) \;f_4(\theta_3;a_\mathrm{cross,3},\theta^0_\mathrm{cross,3}, \Delta\theta^*_\mathrm{cross,3})\nonumber\\
\times&&\Big\{ f_2(r_\mathrm{base};k_\mathrm{cross},r^{0,3'(i)ij\,3'(j)}_\mathrm{3'3',cross},r^{c,3'(i)ij\,3'(j)}_\mathrm{3'3', cross},r^{\mathrm{low}, 3'(i)ij\,3'(j)}_\mathrm{3'3',cross},r^{\mathrm{high}, 3'(i)ij\,3'(j)}_\mathrm{3'3',cross})\nonumber\\
&&\times f_4(\theta_4;a_\mathrm{3'3',cross,4}^{3'(i)ij\,3'(j)},\theta^{0,3'(i)ij\,3'(j)}_\mathrm{3'3',cross,4}, \Delta\theta^{*,3'(i)ij\,3'(j)}_\mathrm{3'3',cross,4})\nonumber\\
&&\times f_4(\theta_7;a_\mathrm{3'3',cross,7},\theta^0_\mathrm{3'3',cross,7}, \Delta\theta^*_\mathrm{3'3',cross,7}) f_4(\theta_8;a_\mathrm{3'3',cross,8},\theta^0_\mathrm{3'3',cross,8}, \Delta\theta^*_\mathrm{3'3',cross,8})\nonumber\\
&&+f_2(r_\mathrm{base};k_\mathrm{cross},r^{0,5'(i)ij\,5'(j)}_\mathrm{5'5',cross},r^{c,5'(i)ij\,5'(j)}_\mathrm{5'5',cross},r^{\mathrm{low}, 5'(i)ij\,5'(j)}_\mathrm{5'5',cross},r^{\mathrm{high}, 5'(i)ij\,5'(j)}_\mathrm{5'5',cross})\nonumber\\
&&\times f_4(\theta_4;a_\mathrm{5'5',cross,4}^{5'(i)ij\,5'(j)},\theta^{0,5'(i)ij\,5'(j)}_\mathrm{5'5',cross,4}, \Delta\theta^{*,5'(i)ij\,5'(j)}_\mathrm{5'5',cross,4}) \nonumber\\ 
&&\times f_4(\theta_7;a_\mathrm{5'5',cross,7},\theta^0_\mathrm{5'5',cross,7}, \Delta\theta^*_\mathrm{5'5',cross,7}) f_4(\theta_8;a_\mathrm{5'5',cross,8},\theta^0_\mathrm{5'5',cross,8}, \Delta\theta^*_\mathrm{5'5',cross,8})\Big\}.
\end{eqnarray}

Note that all constrained parameters defined through Eqs. \eqref{eq:b_f4} and \eqref{eq:dts_f4} inherit the sequence-dependence of their unconstrained counterparts.

\subsubsection{Coaxial Stacking}\label{Ssec:coaxial_stacking}

Coaxial stacking captures the tendency of stacking across nicked backbones to stabilise the binding of oligomers to duplexes with overhanging single-stranded tails. The interaction is designed to be functionally very similar to conventional stacking. In oxDNA3, the coaxial stacking potential, $V_\mathrm{coax-stack}$, is given by

\begin{eqnarray}
V_\mathrm{coax-stack} = &f_2&(r_\mathrm{stack};k^{ij}_\mathrm{coax}, r^0_\mathrm{coax}, r^\text{c}_\mathrm{coax}, r^\mathrm{low}_\mathrm{coax}, r^\mathrm{high}_{coax})\nonumber\\
\times \Big(&f_4&(\theta_4;a_\mathrm{coax,4},\theta^0_\mathrm{coax,4},\Delta\theta^*_\mathrm{coax,4}) + f_4(\theta_4;a_\mathrm{coax,4},\pi - \theta^0_\mathrm{coax,4},\Delta\theta^*_\mathrm{coax,4})\Big)\nonumber\\ 
\times \Big(&f_4&(\theta_1;a_\mathrm{coax,1},\theta^0_\mathrm{coax,1},\Delta\theta^*_\mathrm{coax,1}) + f_6(\theta_1;A_\mathrm{coax,1},B_\mathrm{coax,1})\Big)\nonumber\\
\times \Big(&f_4&(\theta_5;a_\mathrm{coax,5},\theta^0_\mathrm{coax,5},\Delta\theta^*_\mathrm{coax,5}) + f_4(\pi- \theta_5;a_\mathrm{coax,5},\theta^0_\mathrm{coax,5},\Delta\theta^*_\mathrm{coax,5})\Big)\nonumber\\
\times \Big(&f_4&(\theta_6;a_\mathrm{coax,6},\theta^0_\mathrm{coax,6},\Delta\theta^*_\mathrm{coax,6}) + f_4(\pi- \theta_6;a_\mathrm{coax,6},\theta^0_\mathrm{coax,6},\Delta\theta^*_\mathrm{coax,6})\Big).
\label{eq:coaxial_stacking}
\end{eqnarray}

Compared to previous iterations, oxDNA3 introduces two notable modifications regarding coaxial stacking: the inclusion of sequence dependence in the interaction strength and the enablement of $3'\text{--}3'$ and $5'\text{--}5'$ blunt-end stacking. The coaxial stacking strength, $k^{ij}_{\text{coax}}$, within the $f_2$ modulation factor now depends on the specific nucleotide type of the base step $ij$ across the nick. 

If the nick occurs across a standard $3'\text{--}5'$ or $5'\text{--}3'$ base step, the magnitude of $k^{ij}_{\text{coax}}$ scales with the stacking parameter $\eta^{ij}_{\text{stack}}$ introduced in 
Eq.~\eqref{eq:stacking_strength}, which governs the sequence dependence of the interaction. Specifically, this is expressed as:

\begin{equation}
\label{Seq:coax}
k^{ij}_\mathrm{coax}=\bar{k}_\mathrm{coax}\, \eta^{ij}_{stack},
\end{equation}

where $\bar{k}_{\text{coax}}$ is the average coaxial stacking strength parameterised to best match the melting temperatures predicted by the SantaLucia nearest-neighbour model (see Sec.~\ref{sec:thermocost}). If, instead, the interaction occurs between two $3'$ terminals (a $3'\text{--}3'$ step) or  two $5'$ terminals (a $5'\text{--}5'$ step), which is now enabled by the second $f_4$ modulation factor in the second line of Eq.~\eqref{eq:coaxial_stacking}, oxDNA3 
employs the arithmetic mean of the directional stacking parameters,
\begin{equation}
\label{Seq:coax_blunt}
k^{ij}_\mathrm{coax}=\frac{1}{2} \bar{k}_\mathrm{coax}\, \left(\eta^{ij}_{stack}+\eta^{ji}_{stack}\right).
\end{equation}

\subsubsection{Implicit Electrostatic Interaction}\label{Ssec:electrostatics}

The model treats electrostatic interactions implicitly using Debye-H\"uckel theory, a linearised solution to the Poisson-Boltzmann equation. Although Debye-H\"uckel theory strictly applies to dilute electrolytes with ionic strengths up to $I \le 10^{-2}~\text{mol/L}$, this functional form is chosen to capture the quantitative dependence of critical thermodynamic and mechanical properties, such as the duplex melting temperature ($T_m$) and the bending persistence length ($l_p$), across a broad range of salt concentrations.

This interaction operates between the backbone sites of the nucleotides, which carry the effective negative charges, and depends on their relative distances ($r_{\text{backbone}}$). The implicit electrostatic potential takes the form:

\begin{equation}\label{eq:DH_full}
V_\mathrm{elec}= \left\{\
\begin{array}{lll}
V_\mathrm{DH}(r_\mathrm{backbone},T,I) &\mbox{if } r_\mathrm{backbone}<r^*_\mathrm{DH},\\
V_\mathrm{smooth}(r_\mathrm{backbone}, b_\mathrm{DH}, r_\mathrm{DH}^\text{c}) & \mbox{if } r^*_\mathrm{DH}\le r_\mathrm{backbone}< r^\text{c}_\mathrm{DH},\\
0 & \mbox{otherwise}
\end{array} \right.
\end{equation}

where $r^*_{\text{DH}} = 3\lambda_{\text{DH}}$ represents the cut-off radius where the smoothing potential is takes over and the Debye screening length, $\lambda_{\text{DH}}$, is defined as in Eq.~\eqref{eq:DH_lambda}. This formulation is identical to oxDNA2.

Continuity and differentiability of Eq.~\eqref{eq:DH_full} impose
\begin{equation}
b_\mathrm{DH} = \frac{(q_\mathrm{eff}\, e)^2}{4 \pi \epsilon_0 \epsilon_\mathrm{r}} \cdot \frac{(r^*_\mathrm{DH} + \lambda_\mathrm{DH})^2  e^{-r^*_\mathrm{DH}/\lambda_\mathrm{DH}}}{4 (r^*_\mathrm{DH})^3 \,\lambda_\mathrm{DH}^2}
\end{equation}
and 
\begin{equation}
r^\text{c}_\mathrm{DH} = r^*_\mathrm{DH} \cdot \frac{ r^*_\mathrm{DH} + 3 \lambda_\mathrm{DH}} {r^*_\mathrm{DH} + \mathrm\lambda_{DH}}.
\end{equation}

\section{Optimised Parameters}\label{Ssec:parameter_treatment}

In table~\ref{Stab:parameters} we list all parameters that have been (re)parameterised in oxDNA3.

\begin{table*}[htbp!]
\centering
\begin{tabular}{|S{l}|S{l}|l|l|} 
\hline
Interaction & Parameter & Purpose & How treated\\
\hline
$V_\mathrm{backbone}$ & $r^{0,3'(i)ij\,5'(j)}_\mathrm{backbone}$ & Twist & Optimised\\ 
$V_\mathrm{backbone}$ & $\Delta^{3'(i)ij\,5'(j)}_\mathrm{backbone}$  & Torsional stiffness & Optimised \& constrained\\
\hline
$V'_\mathrm{excv}$ & $\sigma^{3'(i)ij\,5'(j)}_\mathrm{base}$ & Rise \& tilt & Optimised (implicitly)\\
$V'_\mathrm{excv}$ & $r^{*,3'(i)ij\,5'(j)}_\mathrm{base}$ & Rise \& tilt & Optimised (implicitly)\\ 
\hline
$V_\mathrm{stack}$ & $\eta^{ij}_\mathrm{stack}$ & Thermodynamics & Optimised\\
$V_\mathrm{stack}$ & $r^{0,3'(i)ij\,5'(j)}_\mathrm{stack}$ & Rise \& tilt & Optimised\\ 
$V_\mathrm{stack}$ & $r^{c,3'(i)ij\,5'(j)}_\mathrm{stack}$ & Rise \& tilt & Optimised (implicitly)\\
$V_\mathrm{stack}$ & $r^{low,3'(i)ij\,5'(j)}_\mathrm{stack}$ & Rise \& tilt & Optimised (implicitly)\\
$V_\mathrm{stack}$ & $r^{high,3'(i)ij\,5'(j)}_\mathrm{stack}$ & Rise \& tilt & Optimised (implicitly)\\
$V_\mathrm{stack}$ & $a^{3'(i)ij\,5'(j)}_\mathrm{stack,4}$ & Roll & Optimised\\
$V_\mathrm{stack}$ & $\Delta\theta^{*,3'(i)ij\,5'(j)}_\mathrm{stack,4}$ & Roll & Optimised (implicitly)\\
$V_\mathrm{stack}$ & $a_\mathrm{stack,5}$ & Propeller twist & Preconditioned\\
$V_\mathrm{stack}$ & $a_\mathrm{stack,6}$ & Propeller twist & Preconditioned\\
\hline
$V_\mathrm{hbond}$ & $\epsilon^{ij}_\mathrm{hbond}$& Thermodynamics & Optimised\\
$V_\mathrm{hbond}$ & $a^{ij}_\mathrm{hbond,4}$ & Propeller twist & Preconditioned\\
$V_\mathrm{hbond}$ & $\Delta\theta^{*,ij}_\mathrm{hbond,4}$ & Propeller twist & Preconditioned\\
\hline
$V_\mathrm{cross-stack}$ & $r^{0,3'(i)ij\,3'(j)}_\mathrm{3'3',cross}$ & Roll & Optimised\\
$V_\mathrm{cross-stack}$ & $r^{c,3'(i)ij\,3'(j)}_\mathrm{3'3', cross}$ & Roll & Optimised (implicitly)\\
$V_\mathrm{cross-stack}$ & $r^{\mathrm{low}, 3'(i)ij\,3'(j)}_\mathrm{3'3',cross}$ & Roll & Optimised (implicitly)\\
$V_\mathrm{cross-stack}$ & $r^{\mathrm{high}, 3'(i)ij\,3'(j)}_\mathrm{3'3',cross}$ & Roll & Optimised (implicitly)\\
$V_\mathrm{cross-stack}$ & $r^{0,5'(i)ij\,5'(j)}_\mathrm{5'5',cross}$ & Roll & Optimised\\
$V_\mathrm{cross-stack}$ & $r^{c,5'(i)ij\,5'(j)}_\mathrm{5'5', cross}$ & Roll & Optimised (implicitly)\\
$V_\mathrm{cross-stack}$ & $r^{\mathrm{low}, 5'(i)ij\,5'(j)}_\mathrm{5'5',cross}$ & Roll & Optimised (implicitly)\\
$V_\mathrm{cross-stack}$ & $r^{\mathrm{high}, 5'(i)ij\,5'(j)}_\mathrm{5'5',cross}$ & Roll & Optimised (implicitly)\\
$V_\mathrm{cross-stack}$ & $a_\mathrm{3'3',cross,4}^{3'(i)ij\,3'(j)}$ & Roll & Optimised\\
$V_\mathrm{cross-stack}$ & $\theta^{0,3'(i)ij\,3'(j)}_\mathrm{3'3',cross,4}$ & Roll & Optimised\\
$V_\mathrm{cross-stack}$ & $\Delta\theta^{*,3'(i)ij\,3'(j)}_\mathrm{3'3',cross,4}$ & Roll & Optimised (implicitly)\\
$V_\mathrm{cross-stack}$ & $a_\mathrm{3'3',cross,7}$ & Roll & Preconditioned\\
$V_\mathrm{cross-stack}$ & $\theta^0_\mathrm{3'3',cross,7}$ & Roll & Preconditioned\\
$V_\mathrm{cross-stack}$ & $\Delta\theta^*_\mathrm{3'3',cross,7}$ & Roll & Preconditioned\\
$V_\mathrm{cross-stack}$ & $a_\mathrm{3'3',cross,8}$ & Roll & Preconditioned\\
$V_\mathrm{cross-stack}$ & $\theta^0_\mathrm{3'3',cross,8}$ & Roll & Preconditioned\\
$V_\mathrm{cross-stack}$ & $\Delta\theta^*_\mathrm{3'3',cross,8}$ & Roll & Preconditioned\\
$V_\mathrm{cross-stack}$ & $a_\mathrm{5'5',cross,4}^{5'(i)ij\,5'(j)}$ & Roll & Optimised\\
$V_\mathrm{cross-stack}$ & $\theta^{0,5'(i)ij\,5'(j)}_\mathrm{5'5',cross,4}$ & Roll & Optimised\\
$V_\mathrm{cross-stack}$ & $\Delta\theta^{*,5'(i)ij\,5'(j)}_\mathrm{5'5',cross,4}$ & Roll & Optimised (implicitly)\\
$V_\mathrm{cross-stack}$ & $a_\mathrm{5'5',cross,7}$ & Roll & Preconditioned\\
$V_\mathrm{cross-stack}$ & $\theta^0_\mathrm{5'5',cross,7}$ & Roll & Preconditioned\\
$V_\mathrm{cross-stack}$ & $\Delta\theta^*_\mathrm{5'5',cross,7}$ & Roll & Preconditioned\\
$V_\mathrm{cross-stack}$ & $a_\mathrm{5'5',cross,8}$ & Roll & Preconditioned\\
$V_\mathrm{cross-stack}$ & $\theta^0_\mathrm{5'5',cross,8}$ & Roll & Preconditioned\\
$V_\mathrm{cross-stack}$ & $\Delta\theta^*_\mathrm{5'5',cross,8}$ & Roll & Preconditioned\\
\hline
$V_\mathrm{coax}$ & $k^{ij}_\mathrm{coax}$ & Thermodynamics & Optimised\\
\hline
\end{tabular}
\caption{List of all parameters that have been (re)parameterised in oxDNA3, together with the main rationale and the stage at which they enter optimisation.}
\label{Stab:parameters}
\end{table*}

\bigskip
\newpage
\section{Derivation of the Geometric Cost Function}\label{Ssec:geocost}

Let us define $P_\text{cg}(\bm{\phi})$ and $P_{\text{ox},\Gamma}(\bm{\phi})$ as the distributions of the full set of helical coordinates $\bm{\phi }$ of a given double-stranded DNA segment in cgNA+ and oxDNA3, respectively, with the latter depending implicitly on the parameter set $\lbrace \Gamma \rbrace$. In cgNA+, the distributions are assumed to be multivariate Gaussians of the form
\begin{equation}   
P_\text{cg}(\bm{\phi}) = \frac{1}{\sqrt{(2\pi)^l\vert{}\bm{\Sigma}_\text{cg}\vert{}}} \times \exp\left[-\frac{1}{2}(\bm{\phi}-\mathbf{M}_\text{cg})^\mathrm{T} \mathbf{K}_\text{cg}(\bm{\phi}-\mathbf{M}_\text{cg})\right],   
\label{P_cgdna} 
\end{equation}where $\mathbf{M}_\text{cg} = \langle \bm{\phi} \rangle$ is the mean vector of the helical coordinates, $\bm{\Sigma }_\text{cg}$ is the covariance matrix with elements $\Sigma_\text{cg,ij} = \langle (\phi - M_\text{cg})_i(\phi - M_\text{cg})_j\rangle$, and $\mathbf{K}_\text{cg} = \bm{\Sigma}_\text{cg}^{-1}$ is the internal stiffness matrix. The parameter $l$ denotes the total number of coordinates, and $\vert{}\bm{\Sigma}_\text{cg}\vert{}$ is the determinant of the covariance matrix. The standard deviation $\sigma_{i}$ of a specific helical coordinate $\phi _{i}$ is given by the square root of the diagonal element of the covariance matrix, $\sigma_i = \sqrt{\Sigma_{\text{cg},ii}}$.

It is worth emphasising that the local parameterisation of cgNA+ at the dimer-level and its assumption of multivariate Gaussian distributions of the helical coordinates is sufficient to lead to a virtual match of the coordinate means with those obtained from atomistic simulations \cite{Sharma23b, sharma_sequencedependent_2026}.

Let  $\bm{\xi} \in \mathbb{R}^k$ be a subset of the helical coordinates $\bm{\phi }$ given by $\bm{\xi} = \mathbf{D}\bm{\phi}$, where $\mathbf{D}$ is a projection matrix from the full coordinate set $\bm{\phi }$ to the subset $\bm{\xi }$. The corresponding marginal distributions $\rho_\text{cg}(\bm{\xi})$ and $\rho_{\text{ox},\Gamma}(\bm{\xi})$ are obtained by integrating out the complementary degrees of freedom $\bm{\xi }^{\complement }$, where $\bm{\xi} \cup \bm{\xi}^\complement = \bm{\phi}$:
\begin{equation}
\rho _{\text{cg}}(\bm{\xi })=\int P_{\text{cg}}(\bm{\xi },\bm{\xi }^{\complement })\,\mathrm{d}\bm{\xi }^{\complement }.
\end{equation}
Since $P_\text{cg}(\bm{\phi})$ is a multivariate Gaussian, its marginal distribution $\rho_\text{cg}(\bm{\xi})$ is likewise Gaussian:
\begin{equation}
\rho_{\text{cg}}(\bm{\xi })=\frac{1}{\sqrt{(2\pi )^{k}|{}\bm{\mathcal{E}}_\text{cg}|{}}}\times \exp \left[-\frac{1}{2}(\bm{\xi }-\bm{\mu }_\text{cg})^{\mathrm{T}}\bm{\mathcal{K}}_\text{cg}(\bm{\xi }-\bm{\mu }_\text{cg})\right],
\end{equation}
where $\bm{\mu}_\text{cg} = \mathbf{D} \mathbf{M}_\text{cg}$ is the marginalised mean vector. The marginal covariance matrix is obtained directly by projection, $\bm{\mathcal{E}}_\text{cg} = \mathbf{D} \bm{\Sigma}_\text{cg} \mathbf{D}^\mathrm{T}$, and the effective marginal stiffness matrix is its inverse, $\bm{\mathcal{K}}_\text{cg} = \bm{\mathcal{E}}_\text{cg}^{-1}$.

To obtain the best agreement between the coordinate distributions $\rho_{\text{ox},\Gamma}(\bm{\xi})$ in oxDNA3 and $\rho_\text{cg}(\bm{\xi})$ in cgNA+, we minimise their symmetrised Kullback-Leibler divergence \cite{kullback_information_1951}, known as the Jeffreys divergence:
\begin{equation}
  J\left[\rho_{\text{ox},\Gamma},\rho_\text{cg}\right] = \frac{1}{2} D_{\text{KL}}\left[\rho_{\text{ox},\Gamma}\!\parallel\!\rho_\text{cg}\right] + \frac{1}{2} D_{\text{KL}}\left[\rho_\text{cg}\! \parallel \!\rho_{\text{ox},\Gamma}\right],
  \label{eq:symmetrized_kld}
\end{equation}
where the forward directional Kullback-Leibler divergence is defined as
\begin{equation}
  D_{\text{KL}}\left[\rho_{\text{ox},\Gamma} \!\parallel\! \rho_\text{cg}\right] = \int \rho_{\text{ox},\Gamma}(\bm{\xi})\log\left(\frac{\rho_{\text{ox},\Gamma}(\bm{\xi})}{\rho_\text{cg}(\bm{\xi})}\right) \mathrm{d}\bm{\xi}.
  \label{eq:kld}
\end{equation}

The coordinate distributions in cgNA+ ($P_\text{cg}$ in Eq.~\eqref{P_cgdna}) and their marginals $\rho_\text{cg}$ are by definition Gaussian. Assuming a multivariate Gaussian form for their oxDNA3 counterparts, the distribution is given by:
\begin{equation}
  \rho_{\text{ox},\Gamma}(\bm{\xi}) = \frac{1}{\sqrt{(2\pi)^k|\bm{\mathcal{E}}_{\text{ox}}|}}\times\exp\left[-\frac{1}{2}(\bm{\xi}-\bm{\mu}_{\text{ox}})^\mathrm{T} \bm{\mathcal{K}}_{\text{ox}}(\bm{\xi}-\bm{\mu}_{\text{ox}})\right],
\end{equation}
where $\bm{\mu}_{\text{ox}}$ and $\bm{\mathcal{E}}_{\text{ox}} = \bm{\mathcal{K}}_{\text{ox}}^{-1}$ represent the first and second moments of the distribution, respectively. Using the Gaussian integral identity, the analytical formulation of the forward directional KL divergence evaluates to:
\begin{equation}
D_{\text{KL}}\left[\rho_{\text{ox},\Gamma} \parallel \rho_\text{cg}\right] = \frac{1}{2}\left[\bm{\mathcal{K}}_{\text{ox}}^{-1} : \bm{\mathcal{K}}_\text{cg} - \log\left(\frac{|\bm{\mathcal{K}}_\text{cg}|}{|\bm{\mathcal{K}}_{\text{ox}}|}\right) - \bm{\mathbb{I}}:\bm{\mathbb{I}}\right] + \frac{1}{2}\left(\bm{\mu}_{\text{ox}}-\bm{\mu}_\text{cg}\right)^\mathrm{T} \bm{\mathcal{K}_\text{cg}}\left(\bm{\mu}_{\text{ox}}-\bm{\mu}_\text{cg}\right),
\end{equation}
where $\bm{\mathbb{I}}$ is the $k\times k$ identity matrix ($\bm{\mathbb{I}}:\bm{\mathbb{I}} = k$), and the colon operator ($:$) represents the double-dot matrix product (Frobenius inner product, equivalent to $\mathrm{Tr}(\mathbf{A}^\mathrm{T}\mathbf{B})$). By combining the forward and backward components into Eq.~\eqref{eq:symmetrized_kld}, the log-determinant terms cancel out exactly. The final objective functional simplifies to:
\begin{equation}
J\left[\rho_{\text{ox},\Gamma},\rho_\text{cg}\right] =\frac{1}{4} \left[ \bm{\mathcal{K}}_{\text{ox}}^{-1} : \bm{\mathcal{K}}_\text{cg} + \bm{\mathcal{K}}_\text{cg}^{-1} : \bm{\mathcal{K}}_{\text{ox}} - 2k \right] +\frac{1}{4} (\bm{\mu}_{\text{ox}}-\bm{\mu}_\text{cg})^\mathrm{T}(\bm{\mathcal{K}}_\text{cg} + \bm{\mathcal{K}}_{\text{ox}}) (\bm{\mu}_{\text{ox}}-\bm{\mu}_\text{cg}).
\label{eq:jeffreys_final}
\end{equation}

The mean $\bm{\mu}_{\text{ox}}$ and covariance $\bm{\mathcal{E}}_{\text{ox}}$ can be estimated numerically from oxDNA3 sampling and reweighted for different parameter values $\Gamma'$ using:
\begin{equation}
\langle O \rangle_{\Gamma'} = \frac{\langle O \mathrm{e}^{-\beta \Delta V}\rangle_{\Gamma}}{\langle \mathrm{e}^{-\beta \Delta V}\rangle_{\Gamma}},
\label{eq:Rew}
\end{equation}
where $O$ is an arbitrary coordinate observable, and $\Delta V$ is the potential energy difference mapping the parameter transition $\Gamma\to\Gamma'$ (cf. Supplementary Data Sec.~\ref{Ssec:oxdna3_potential}). 
From a practical standpoint, reweighting is essential to our approach because it eliminates the need for resampling thousands of times when scouting the parameter space during minimisation (e.g. when computing the cost function gradient). However, due to sampling noise, it is not sensitive enough to accurately extrapolate the off-diagonal elements of the covariance matrix. For this reason, we only reweight the coordinate-wise marginal variations and assume both effective stiffness matrices are strictly diagonal: $\bm{\mathcal{K}}_{\text{ox}} = \text{diag}(1/\sigma_{\text{ox},i}^2)$ and $\bm{\mathcal{K}}_{\text{cg}} = \text{diag}(1/\sigma_{\text{cg},i}^2)$, where $\sigma_{\text{ox},i}$ and $\sigma_{\text{cg},i}$ denote the standard deviations of the $i$-th marginalised helical coordinate in oxDNA3 and cgNA+, respectively.

Plugging these diagonal matrices into Eq.~\eqref{eq:jeffreys_final} decouples the dimensions, transforming the objective function into a composition of a variance mismatch penalty and a weighted mean squared error:
\begin{equation}
J\left[\rho_{\text{ox},\Gamma},\rho_\text{cg}\right] =\frac{1}{4} \sum_{i=1}^k \left[ \left( \frac{\sigma_{\text{ox},i}}{\sigma_{\text{cg},i}} \right)^2 + \left( \frac{\sigma_{\text{cg},i}}{\sigma_{\text{ox},i}} \right)^2 - 2 \right] + \frac{1}{4} \sum_{i=1}^k \left( \mu_{\text{ox},i} - \mu_{\text{cg},i} \right)^2 \left( \frac{1}{\sigma_{\text{cg},i}^2} + \frac{1}{\sigma_{\text{ox},i}^2} \right).
\label{Seq:jeffreys_diagonal}
\end{equation}

Eq.~\eqref{Seq:jeffreys_diagonal} quantifies the discrepancy between the two models for a single sequence. To parameterise oxDNA3, this discrepancy must be minimised simultaneously over a set of sequences forming the training library $\{S^\text{G}\}$ (see Sec.~\ref{sec:geocost}). Summing Eq.~\eqref{Seq:jeffreys_diagonal} over the $N_\text{G}$ sequences of the library yields the cost function of Eq.~\eqref{eq:jeffreys_diagonal}:
\begin{equation}
J_\Gamma\left(\{S^\text{G}\}\right) = \frac{1}{4} \sum_{j=1}^{N_\text{G}} \sum_{i=1}^{k} \left[ \left( \frac{\sigma^{j}_{\text{ox},i}}{\sigma^{j}_{\text{cg},i}} \right)^2 + \left( \frac{\sigma^{j}_{\text{cg},i}}{\sigma^{j}_{\text{ox},i}} \right)^2 - 2 + \left( \mu^{j}_{\text{ox},i} - \mu^{j}_{\text{cg},i} \right)^2 \left( \frac{1}{\left(\sigma^{j}_{\text{cg},i}\right)^2} + \frac{1}{\left(\sigma^{j}_{\text{ox},i}\right)^2} \right) \right],
\end{equation}
where $\mu^{j}_{\cdot,i}$ and $\sigma^{j}_{\cdot,i}$ denote the mean and standard deviation of the $i$-th helical coordinate of the $j$-th sequence and the subscript $\Gamma$ indicates that the oxDNA3 moments, and hence $J$, depend on the parameter set.

\section{Mapping to Tsukuba Reference Geometry and Helical coordinates}\label{Ssec:tsukuba}

\begin{figure}[htbp!]
\centering
\includegraphics[width=0.75\textwidth]{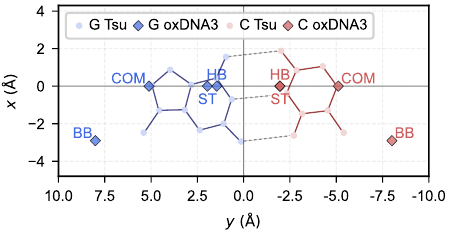}
\caption{An oxDNA3 base pair overlaid on a G--C base pair in the Tsukuba convention. This convention defines the standard reference frame for describing the geometry of DNA and RNA bases. The plotted atomic coordinates of C are obtained by rotating the corresponding Tsukuba coordinates $180^\circ$ around the $y$-axis. Each oxDNA3 nucleotide consists of four sites. (Tsu, Tsukuba; BB, backbone site; COM, centre of mass; ST, stacking site; HB, hydrogen-bonding site).}
\label{Sfig:oxdna3_nucleotide}
\end{figure}

To describe the geometry of a modelled DNA base, we map its spatial configuration to an ideal reference configuration defined by the standard Tsukuba convention. 
The mapping is defined by a rigid body transformation frame $\mathbf{p} = (\mathbf R, \mathbf r) \in SE(3)$, which translates and rotates the reference coordinates into the simulation frame. The extraction of this frame depends on the level of coarse-graining used in the simulation model:
\begin{itemize}
  \item \textbf{All-Atom Models:} Because nucleotide bases in all-atom simulations are flexible and fluctuate away from planarity, they cannot be treated as perfect rigid bodies. For a set of ideal Tsukuba reference atomic coordinates $\{A_i\}_{i=1}^m$ and their corresponding observed simulation coordinates $\{P_i\}_{i=1}^m$, the transformation frame $\textbf{p} = (\mathbf R, \mathbf r)$ must be computed using a least-squares minimum distance criterion (this is the procedure adopted in the parameterisation of cgNA+ when extracting frames from all-atoms simulations):
  \begin{equation}
    (\mathbf R, \mathbf r) = \arg\min_{\mathbf Q \in SO(3), \, \mathbf l \in \mathbb{R}^3} \sum^m_{i=1} \| P_i - \mathbf QA_i - \mathbf l \|^2
  \end{equation}
  \item \textbf{oxDNA:} In oxDNA, each nucleotide is treated as a single rigid body and a minimum-squares fitting is unnecessary.  If $\mathbf r_{\text {COM}}$ is the observed position of the centre of mass, and $\mathbf r_{\text{REF}}$ its corresponding point in Tsukuba coordinates (Supplementary Fig.~\ref{Sfig:oxdna3_nucleotide}), and if $\hat{\bm{e}}_x,\hat{\bm{e}}_z$ are the orthonormal base vector and base normal vectors, and $\hat{\bm{e}}_y=\hat{\bm{e}}_z\times \hat{\bm{e}}_x$, then $\mathbf R= \begin{pmatrix}-\hat{\bm{e}}_y&-\hat{\bm{e}}_x&-\hat{\bm{e}}_z\end{pmatrix}$, and $\mathbf r=\mathbf r_{\text{COM}}-\mathbf R\,\mathbf r_{\text{REF}}$.
\end{itemize}

We introduce the transformation matrix $\mathbf P_{\text{flip}} = \text{diag}(1,-1,-1)$, and $\mathbf R^- = \mathbf R \,\mathbf P_{\text{flip}}$. We assign the index $n$ to the $n$-th base pair along the $5^\prime$ to $3^\prime$ reading strand, the index $1,n$ to the nucleotide on the reading strand and $2,n$ to its complementary nucleotide on the antiparallel strand. The mid-base-pair frame $(\mathbf B_n, \mathbf g_n)$ is defined as:
\begin{equation}
    (\mathbf B_n, \mathbf g_n) = \left( \mathbf R_{2,n}^- \sqrt{\mathbf \Lambda_n}, \, \frac{1}{2}(\mathbf r_{1,n} + \mathbf r_{2,n}) \right),
\end{equation}
where $\mathbf \Lambda_n = (\mathbf R_{2,n}^-)^\mathrm{T} \mathbf R_{1,n}$.
Similarly, the bp-step (junction) frame $(\mathbf J_n, \mathbf t_n)$ between consecutive base pairs is given by:
\begin{equation}
    (\mathbf J_n, \mathbf t_n) = \left( \mathbf B_n \sqrt{\mathbf \Gamma_n}, \, \frac{1}{2}(\mathbf g_n + \mathbf g_{n+1}) \right),
\end{equation}
where $\mathbf \Gamma_n = \mathbf B_n^\mathrm{T} \mathbf B_{n+1}$.
The intra-base pair rotational and translational coordinates of the $n$-th step are then expressed as:
\begin{equation}
    \left( \operatorname{cay}_5^{-1}(\mathbf \Lambda_n), \, \mathbf B_n^\mathrm{T}(\mathbf r_{2,n} - \mathbf r_{1,n}) \right)
\end{equation}
and the corresponding inter-base pair step coordinates from $n$ to $n+1$ are defined by:
\begin{equation}
\label{Seq:inter_coords}
    \left( \operatorname{cay}_5^{-1}(\mathbf \Gamma_n), \, \mathbf J_n^\mathrm{T}(\mathbf g_{n+1} - \mathbf g_n) \right)
\end{equation}
where $\operatorname{cay}^{-1}_\alpha: SO(3) \to \mathbb{R}^3$ is the inverse Cayley transformation mapping a rotation matrix to its axial vector:
\begin{equation}
\operatorname{cay}^{-1}_\alpha(\mathbf R) = \frac{2\alpha}{1 + \operatorname{tr}(\mathbf R)} [\mathbf R - \mathbf R^\mathrm{T}]^\vee
\end{equation}
with the scaling parameter set to $\alpha = 5$ \cite{petkeviciute_dna_2012}, and \([\cdot]^\vee\) denoting the un-skew operation that extracts the independent components of an antisymmetric matrix into a \(3 \times 1\) vector.

Conversely, the forward Cayley transformation
\begin{equation}
\label{eq:cayley_forward}
  \operatorname{cay}_\alpha(\boldsymbol\theta)
    = \bm{\mathbb I} + \frac{4\alpha}{4\alpha^2 + \lvert\boldsymbol\theta\rvert^2}
      \left( [\boldsymbol\theta]_\times
           + \frac{1}{2\alpha}[\boldsymbol\theta]_\times^2 \right),
\end{equation}
where $[\cdot]_\times$ is the inverse of $[\cdot]^\vee$, mapping a vector to the
corresponding skew-symmetric matrix, can be used to rebuild the shape of a
duplex from its internal inter-base-pair coordinates $(\bm \theta, \bm \xi)$. Base steps are chained
together recursively as
\begin{equation}
\label{Seq:rebuild_shape}
  \mathbf{B}_{n+1} = \mathbf{B}_n\,\operatorname{cay}_5(\boldsymbol\theta_n), \quad
  \mathbf{g}_{n+1} = \mathbf{g}_n
    + \mathbf{B}_n\,\operatorname{cay}_5(\boldsymbol\theta_n)^{1/2}\,\boldsymbol\xi_n,
\end{equation}
formula obtained by inverting Eq.~\eqref{Seq:inter_coords}.

More details on how these roto-transformations are converted into helical coordinates can be found in \cite{Sharma23b, sharma_sequencedependent_2026}.

\section{phosphorus}\label{Ssec:phosphate_mapping}

oxDNA3 is a rigid-nucleotide model that describes each nucleotide as a single,
indivisible rigid body. Consequently, it lacks independent degrees of freedom for
the sugar-phosphate backbone, and chain connectivity is maintained by FENE bonds
acting directly between the backbone interaction sites of consecutive nucleotides.
For visual representation and structural analysis (e.g., estimating major and
minor groove widths), it is nevertheless convenient to reconstruct the approximate
3D position of the phosphorus atom of each phosphate group. We proceed as follows.

First, as shown in Supplementary Fig.~\ref{Sfig:phosphate_mapping}A, we extend the
ideal Tsukuba base coordinates to sugars and phosphates. To this end, we take the positions of these groups in the Arnott B-DNA fibre model~\cite{chandrasekaran_arnott_1996}, generated with 3DNA~\cite{lu_3dna_2003}, express them in the Tsukuba frame of their own nucleotide, average over all internal (i.e. not terminal) nucleotides, and project them onto the base plane. We denote by $P_p=\begin{pmatrix} x_p \\ y_p \end{pmatrix}$ the projection of the phosphorus atom.

Then, as illustrated in Fig.~\ref{Sfig:phosphate_mapping}B, to place the phosphate
group approximately midway between two bonded nucleotides, we define an adjusted
reference point, $P' = \begin{pmatrix} x \\ y \end{pmatrix}$, in the nucleotide
plane. Since $P_p$ is the projection of the nucleotide's own (5$'$) phosphate,
which links it to its 5$'$ neighbour, we consider this pair of
nucleotides, working in the frame of the nucleotide that carries the phosphate.
In an idealised base step, the frame of its 5$'$ neighbour is obtained by a
rotation by the average twist angle $-\phi$ about the $z$-axis of the Tsukuba
frame. We require that the planar projection of the midpoint between the $P'$
points of these two consecutive nucleotides coincides with $P_p$. This constraint
yields
\begin{equation}
\frac{1}{2} \left(\mathbf R(-\phi) + \bm{\mathbb{I}}\right)\begin{pmatrix} x \\ y \end{pmatrix}
= \begin{pmatrix} x_p \\ y_p \end{pmatrix},
\end{equation}
where $\mathbf R(\phi)$ is the standard 2D rotation matrix,
\begin{equation}
\mathbf R(\phi) = \begin{pmatrix} \cos\phi & -\sin\phi \\ \sin\phi & \cos\phi \end{pmatrix}.
\end{equation}
Inverting this system gives the reference point
$P'$ as a function of the projected phosphorus coordinates and the average twist:
\begin{equation}
\label{eq:P'}
\begin{split}
x &= x_p - y_p \tan\left(\frac{\phi}{2}\right), \\
y &= y_p + x_p \tan\left(\frac{\phi}{2}\right).
\end{split}
\end{equation}
For any sampled conformation, the reconstructed position of the phosphate group
between two bonded nucleotides is then computed as the average of their
respective reference points, $(P'_1 + P'_2)/2$, each expressed in the laboratory
frame. By construction, this midpoint lies on the mid-plane of the base step.
In the Arnott model, however, the phosphorus atom is displaced from this
mid-plane towards the 5$'$ nucleotide by $Z_\mathrm{p} = -0.57$~\AA{}, as
computed with 3DNA (Supplementary
Fig.~\ref{Sfig:phosphate_mapping}). We therefore assign each reference point an
out-of-plane component $z = Z_\mathrm{p}$ in the frame of its own nucleotide,
so that the reconstructed phosphate is displaced by $Z_\mathrm{p}$ from the
mid-plane of the step. Without this offset, the average minor and major groove
widths are, respectively, about 1~\AA{} larger and 1~\AA{} smaller than those
predicted by cgNA+. Consistently with the Arnott model, we use $\phi = 36^\circ$.

\begin{figure}[htbp!]
\centering
\includegraphics[width=0.85\textwidth]{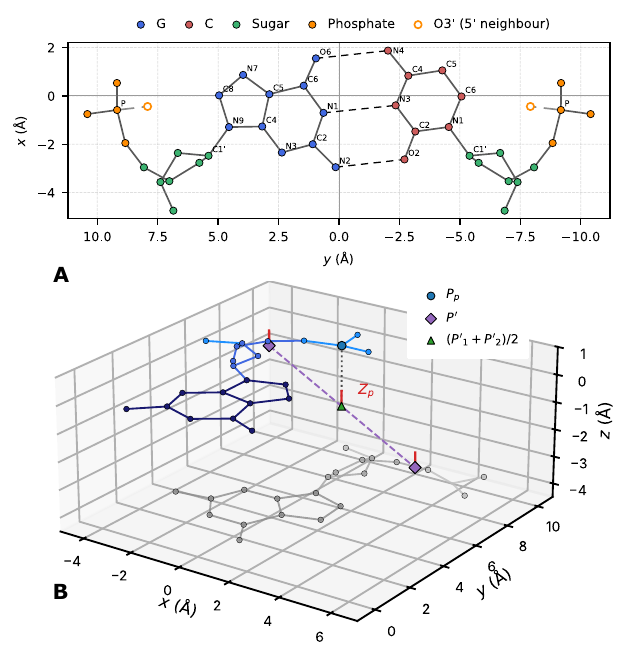}
\caption{Sketch illustrating the reconstruction of phosphate atom positions from oxDNA strands. The coordinates of the reconstructed phosphorous atoms are used to determine the major and minor grooves. (A) Tsukuba atomic coordinates with projected sugar and phosphate groups (from Arnott fibre model). (B) Reconstruction of the approximate phosphorous position. The coordinate of the phosphorous in  between two neighbouring nucleotides is obtained as the average of the positions of their reference points $P^\prime$ (Eq.~\eqref{eq:P'}).}
\label{Sfig:phosphate_mapping}
\end{figure}

\section{Training Sets and Sequences}\label{Ssec:training_sequences}

The training of oxDNA3 is twofold and comprises training for geometric objectives based on the cgNA+ model \cite{Sharma23b} and for thermodynamic objectives based on the SantaLucia nearest-neighbour model \cite{SantaLucia04}.

For the former we draw on a training library that was used in the development of cgDNA \cite{patelli_sequencedependent_2019}, a previous version of cgNA+, and also for the development of cgNA+ itself. The library consists of 16 palindromic sequences which contain all 256 tetramers on the reading strand.
All sequences in the palindromic library have CG ends to minimise fraying. Furthermore, to minimise edge artefact contamination in the cost function calculations, the terminal three base steps of the duplex configurations were consistently omitted. 

For the thermodynamic training of the melting temperatures we selected sequences that cover all possible tetramers. These are also known as De Bruijn sequence of order 4. In doing so, we created a training library consisting of 129 5-mers that include all tetramers at least twice, as well as 16 8-mers and 16 15-mers, each covering all tetramers at least twice.

We selected also 10 additional sequences among the 8-mers and 15-mers to include representative sequences from the tails of the distribution of predicted melting temperatures (see Supplementary Fig.~\ref{Sfig:Tm_8mers}).
This was achieved by dividing the temperature interval between the lowest and highest melting temperature of all 8-mers and 15-mers into 10 equal parts, then picking one sequence randomly from each of the intervals. Thus, the thermodynamic training library consists in total of 129 5-mers, 26 8-mers and 26 15-mers.

The contributions of the 5-, 8- and 15-mers to the thermodynamic cost function were first normalised by the number of members in each sublibrary to avoid a bias towards oligomers of a certain length.

The 223 bp sequence from Crithidia fasciculata used to produce the images in Fig.~\ref{fig:fasciculata}A-D is $5'$-\seqsplit{GATCCCGCCT} \seqsplit{AAAATTCCAA} \seqsplit{CCGAAAATCG} \seqsplit{CGAGGTTACT} \seqsplit{TTTTTGGAGC} \seqsplit{CCGAAAACCA} \seqsplit{CCCAAAATCA} \seqsplit{AGGAAAAATG} \seqsplit{GCCAAAAAAT} \seqsplit{GCCAAAAAAT} \seqsplit{AGCGAAAATA} \seqsplit{CCCCGAAAAT} \seqsplit{TGGCAAAAAT} \seqsplit{TAACAAAAAA} \seqsplit{TAGCGAATTT} \seqsplit{CCCTGAATTT} \seqsplit{TAGGCGAAAA} \seqsplit{AACCCCCGAA} \seqsplit{AATGGCCAAA} \seqsplit{AACGCACTGA} \seqsplit{AAATCAAAAT} \seqsplit{CTGAACGTCT} \seqsplit{CGG}-$3'$.

\section{Simulation Protocols}\label{Ssec:sim_meth}
\subsection{Molecular Dynamics Simulations and Model Parameterisation}

To sample configurations for the optimisation of helical coordinates and to assess the model's geometric properties (e.g., end-to-end distance, average helical coordinates, and pitch), we performed molecular dynamics (MD) simulations using a Brownian thermostat in the standalone oxDNA package. Unless stated otherwise, simulations were conducted at a physiological salt concentration of $\rho_s = 0.15$ M and a temperature of $T = 300$ K, matching the conditions under which cgNA+ was originally parameterised \cite{sharma_sequencedependent_2026}. 

For each geometric resampling during optimisation, we collected 500 configurations per sequence from the training library. Data were gathered over a production interval of $\Delta t = 5 \times 10^6 dt$ (with a timestep of $dt = 0.005$ in oxDNA units) after discarding an initial equilibration transient of $\Delta t = 1 \times 10^6 dt$. These windows were determined by monitoring coordinate time series alongside rolling and cumulative averages to verify convergence.

Specific sampling protocols were applied to assess the following model properties:
\begin{itemize}
    \item Single-stranded (ss) end-to-end (ete) distance: Strands of varying lengths were simulated for $\Delta t = 1 \times 10^8 dt$. System equilibration was confirmed when the ete time series reached a steady plateau. We simulated 8 independent replicas for each length and sequence; the average ete values shown in Fig. \ref{fig:ete} were generated using 8 distinct random sequences.
    \item Stacking propensities: Values for all tetramers were calculated by sampling for $\Delta t = 1 \times 10^8 dt$ at a salt concentration of $\rho_s = 0.15$ M.
    \item Model geometry assessment: Helical coordinates in Fig. \ref{fig:random_24mer} were extracted from trajectories sampled for $\Delta t = 1 \times 10^7 dt$.
    \item Fasciculata ete histograms: Data were collected for $\Delta t = 1 \times 10^8 dt$ across 8 independent replicas using the GPU backend of the standalone code. The first $4 \times 10^7$ timesteps were discarded after visual verification of the trajectories' ete time series.
    \item Sequence-dependent pitch and groove dimensions: To generate the data in Fig. \ref{fig:pitch_and_groove_hist}, we simulated 16 distinct 78-mers for $\Delta t = 1 \times 10^7 dt$. The sequences were designed by padding a De Bruijn sequence of order 5 to ensure that most pentamers were represented twice.
    \item Salt-dependent properties and elasticity: The salt-dependent geometry and elasticity presented in Figs. \ref{fig:groove_pitch_saltdep}, \ref{fig:random_moduli_lp}, and \ref{fig:lp_saltdep} were quantified using 8 random 200-mers simulated for $\Delta t = 1 \times 10^8 dt$. In contrast, the sequence-dependent persistence length in Fig. \ref{fig:seqdep_lp} was determined from simulations of 8 independent replicas for each homopolymer tract ($\Delta t = 1 \times 10^8 dt$).

    \item Cryo-EM structure comparison: All 3 replica for the structure comparison started from  the PDB ID structure 7ARE \cite{kube2020revealing, pdb_7are} which was first relaxed following the protocols described in \cite{poppleton_design_2020} further on we used $T=20 C$ and salt concentration of $\rho_s = 1$ M for the production runs. All analysis was performed using the oxDNA analysis tools \cite{poppleton_design_2020}.
\end{itemize}

\subsection{Force-Extension Simulations}

Force-extension simulations for oxDNA3 were carried out using the LAMMPS implementation of the model and 10 random sequences. To prevent denaturation and ensure more accurate force transmission into the duplex, the terminal base pairs at both ends were treated as rigid bodies, which were otherwise like the remaining parts of the strands left free to rotate and translate. For a symmetric setup, half of the total force was applied to each end of the duplex.

Each force value was simulated for $6 \times 10^8$ iteration steps with a timestep size of $dt = 0.01$ and a Langevin friction coefficient of $\gamma = 2.5$ in simulation units (corresponding to a total simulation time of 668 $\mu$s in SI units). The resulting extension was measured as the projection of the distance vector between base pairs \#11 and \#140 onto the axis of the applied force.

To fit the force-extension curve we used the following function:
\begin{eqnarray}
x(F) &=& l_0\left(1+\frac{F}{K}-\frac{k_\text{B}T}{2 F\, l_0}\left[1+y \coth y\right]\right)\nonumber\\
&&\hspace*{-0.75cm}\mbox{with}\nonumber\\
y&=&\sqrt{\frac{F\, l_0^2}{l_b\,k_\text{B}T}}
\label{ewlc}
\end{eqnarray}
and a value of $k_\text{B} T = 4.0888$ pN$\cdot$nm for $T=23^\circ$C. Here, $K$ is the stretch modulus, $l_\text{b}$ the bending persistence length and $l_0$ the contour length.

Additionally, force-extension simulations using oxDNA2 were replicated under the conditions used in Ref.~\cite{chhabra_computing_2020} to verify our simulation protocol. The corresponding fit of the force-extension curve gave $K = 2521$ pN, $l_\text{b} = 50.2$ nm, and $l_0 = 44.3$ nm, which is consistent with the values published in Ref.~\cite{chhabra_computing_2020}.

\subsection{Parameterisation of the Thermodynamics and Melting Temperatures}

Duplex and motif melting temperatures were estimated using the Virtual Move Monte Carlo (VMMC) algorithm \cite{whitelam_avoiding_2007} coupled with umbrella sampling \cite{torrie_nonphysical_1977}, as implemented in the standalone code. We sampled between $5 \times 10^8$ and $2 \times 10^9$ code steps. Because each step involves $n$ VMMC moves (where $n$ is the total number of nucleotides), this corresponds to an aggregate of $10^{10}$ to $10^{11}$ attempted VMMC moves. Unless specified otherwise, simulations used a strand concentration of $6.72 \times 10^{-4}$ M.

For the thermodynamic parameterisation, we utilised a salt concentration of $\rho_s = 500$ mM to accelerate sampling, which is otherwise slowed down by Debye-H\"uckel screening at lower ionic strengths. A total of 20,000 to 40,000 configurations were sampled per sequence.

The salt dependence of the melting temperature reported in Fig.~\ref{Sfig:average_mT_vs_q} was extrapolated via thermodynamic integration as detailed in Ref.~\cite{snodin_introducing_2015}.

\section{Further Results}\label{Ssec:further_results}

\subsection{Single-Stranded DNA}

\begin{figure*}[htbp!]
\centering
\includegraphics[width=0.95\textwidth]{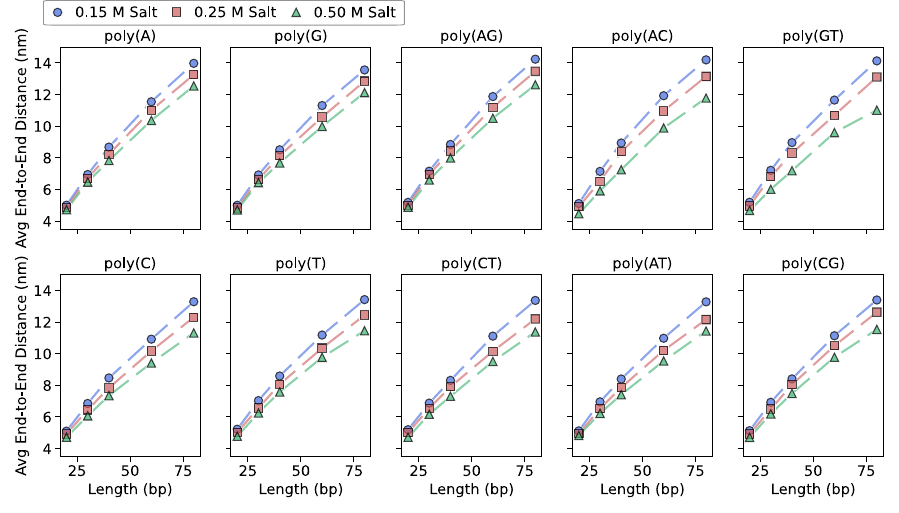}
\caption{End-to-end distance as a function of sequence length and salt concentration for all independent homopolymers. $T= 300$ K.}
\label{Sfig:ete_detailed}
\end{figure*}

Supplementary Fig.~\ref{Sfig:ete_detailed} shows the average end-to-end distance of all independent homopolymers as a function of strand length for different values of the salt concentration.

\begin{figure*}[htbp!]
\centering
\includegraphics[width=\textwidth]{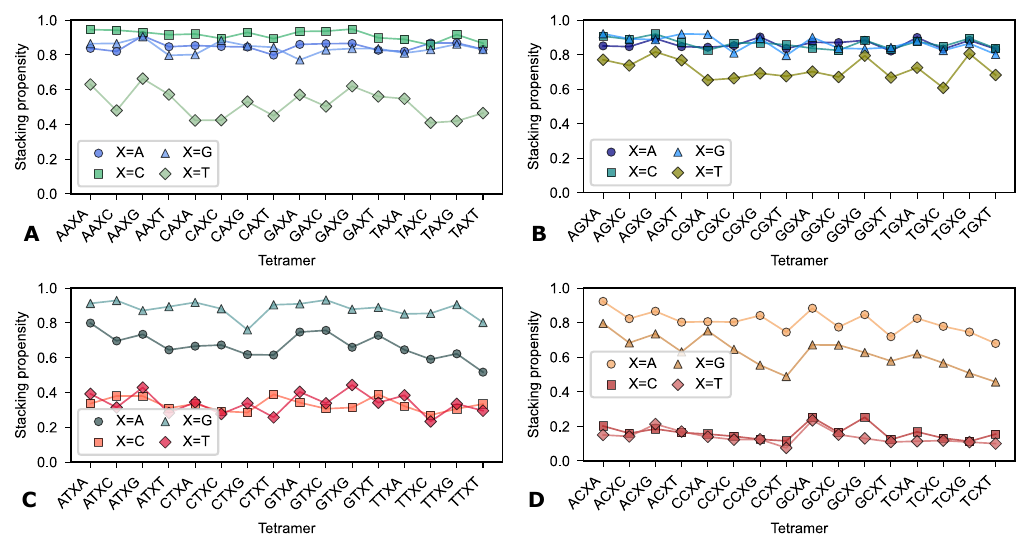}
\caption{(A-D) Details of the influence of flanking sequences on the stacking propensity in all 256 independent tetramers at temperature $T$ = 300 K and salt concentration $\rho_s$= 150 mM. Each curve represents the stacking propensity in a base step $NX, X\in\{A,C,G,T\}$ with all 16 possible flanking bases, where $N=A$ (A), $N=G$ (B), $N=T$ (C) and $N=C$ (D). }

\label{Sfig:stacking_propensity_detail}
\end{figure*}

Supplementary Fig.~\ref{Sfig:stacking_propensity_detail} provides details of the dependence of the stacking propensity on the flanking sequences. The information is complementary to the data in Fig.~\ref{fig:stacking_propensity} B, where we show the base-step-dependent distribution that we obtain by summing over all flanking sequences. It is interesting to see that while a minimum variation of 10-15\% within a tetramer is common, the stacking propensity can vary up to around as much as 40\% in some cases. 

\subsection{Double-Stranded DNA}

\begin{figure*}[htbp!]
\centering
\includegraphics[width=0.9\textwidth]{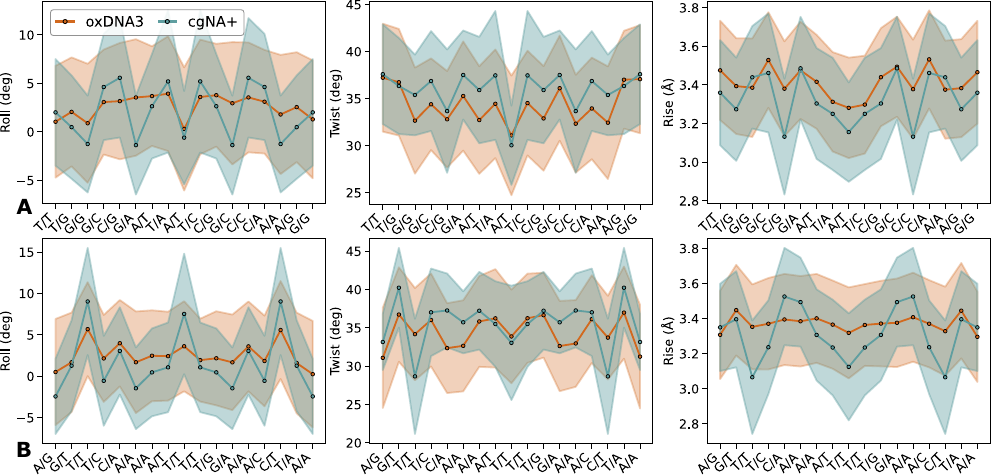}
\caption{(A,B) Helical coordinates (roll, twist, and rise) for two random sequences predicted by an oxDNA parameterisation with base-step-dependent interactions only, compared with cgNA+ predictions. In this model, the interaction parameters depend on the identity of the base-pair step but not on the flanking nucleotides, i.e. full tetramer dependence is not included.}
\label{Sfig:4d_opti}
\end{figure*}

\paragraph{Tetramer versus step dependence.}
Supplementary Fig.~\ref{Sfig:4d_opti} illustrates why several oxDNA3 parameters governing backbone, excluded-volume, stacking, and cross-stacking interactions are made dependent on the tetramer sequence context, rather than solely on the identities of the interacting nucleotides (see Supplementary Data Sec.~\ref{Ssec:interactions}).
When the dependence on the flanking nucleotides is omitted, fitting to cgNA+ yields substantially poorer agreement than that shown in Fig.~\ref{fig:random_24mer}, where the full sequence-dependent parameterisation is employed.

\begin{figure*}[htbp!]
\centering
\includegraphics[width=0.995\textwidth]{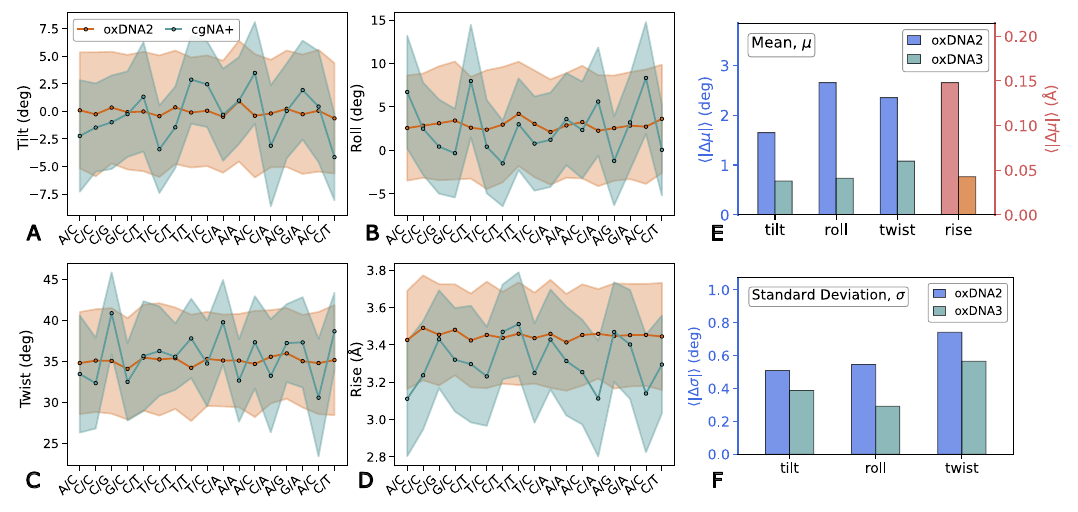}
\caption{(A-D) Helical coordinates tilt (A), roll (B), twist (C) and rise (D) of a random 24-mer duplex in oxDNA2 and cgNA+. (E,F) Average absolute deviation of the means (E) and standard deviations (F) from cgNA+ computed from 48 random 24-mers.}
\label{Sfig:internal_coords_oxdna2_vs_oxdna3}
\end{figure*}

\paragraph{Comparison to oxDNA2.} As a point of comparison, Supplementary Fig.~\ref{Sfig:internal_coords_oxdna2_vs_oxdna3} reports the helical coordinates tilt, roll, twist, and rise for a random sequence in oxDNA2 alongside the corresponding cgNA+ predictions. Although oxDNA2 contains essentially no sequence dependence in these quantities, it reproduces the average rotational degrees of freedom, namely tilt, roll, and twist, reasonably well. By contrast, the average rise in oxDNA2 is systematically slightly larger than that predicted by cgNA+.

\paragraph{Persistence lengths, additional information.} Panels A and B of Supplementary Fig.~\ref{Sfig:lp_seqdep} report the length dependence of the bending and torsional persistence lengths, $l_b$ and $l_t/2$, for all independent homopolymers. The results summarised in Fig.~\ref{fig:seqdep_lp} correspond to the asymptotic values of these quantities.
Panels C and D of Supplementary Fig.~\ref{Sfig:lp_seqdep} show how the sequence averaged values of $l_b$ and $l_t/2$ vary with salt concentration.

\begin{figure*}[htbp!]
\centering
\includegraphics[width=0.85\textwidth]{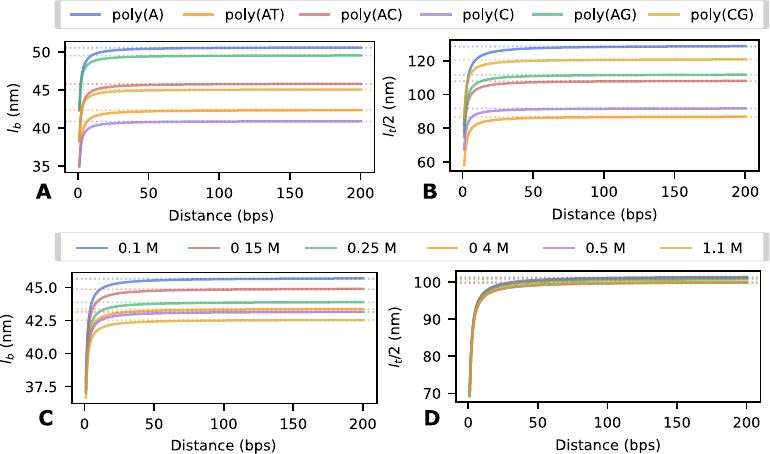}
\caption{(A,B) Length dependence of the bending persistence length $l_b$ (A) and of the torsional persistence length $l_t/2$ (B) for some homopolymers at temperature $T$ = 300 K salt concentration $\rho_s$ = 0.15 M. (C,D) Salt dependence of the bending persistence length $l_b$ (C) and of the torsional persistence length $l_t/2$ (D) averaged over eight random sequences.}
\label{Sfig:lp_seqdep}
\end{figure*}

\begin{figure}[htbp!]
\centering
\includegraphics[width=0.35\textwidth]{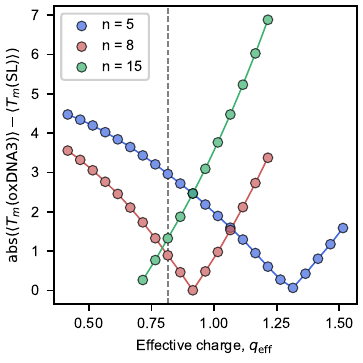}
\caption{Average difference in dsDNA melting temperature between oxDNA3 and SantaLucia's nearest-neighbour model versus effective charge $q_\mathrm{eff}$.}
\label{Sfig:average_mT_vs_q}
\end{figure}

\paragraph{Parameterisation of the electrostatics.} Supplementary Fig.~\ref{Sfig:average_mT_vs_q} reports the average difference in dsDNA melting temperature between oxDNA3 and the predictions of SantaLucia's nearest-neighbour model.
The data were obtained using the thermodynamic-integration procedure previously employed in the parameterisation of oxDNA2 (Ref.~\cite{snodin_introducing_2015}).

Each point represents an average over 40 random sequences for the 5-mers and 20 random sequences for both the 8-mers and 15-mers, at salt concentrations of $\rho_s = 0.15$, 0.25, and 0.5~M.
The discrepancies are slightly larger than those observed for oxDNA2, particularly for the shorter 5-mers. This reflects the compromise required to introduce sequence-dependent curvature and elastic properties into the model.
Nevertheless, by prioritising agreement for the 8-mers and 15-mers, an effective charge of $q_\mathrm{eff}=0.815$, identical to that used in oxDNA2, still yields very good agreement with the SantaLucia model. Furthermore, SantaLucia's model is generally considered accurate to within approximately 2~K of experimentally measured melting temperatures.
Taken together, these results indicate that reparameterising the implicit electrostatic interaction is unnecessary, and therefore support retaining the oxDNA2 electrostatic model unchanged in oxDNA3.

\begin{figure*}[htbp!]
\centering
\includegraphics[width=0.8\textwidth]{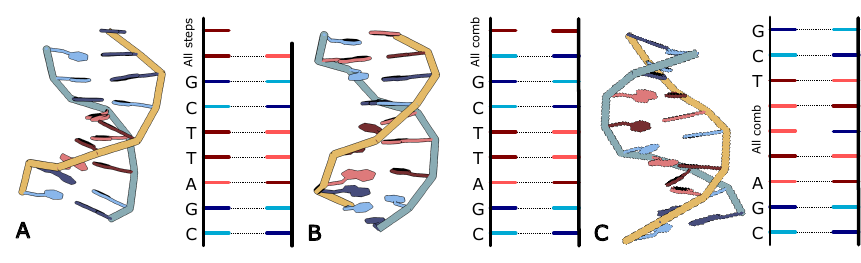}
\caption{(A-C) Non-canonical motifs considered in this work: single dangling base (A), terminal mismatch (B) and internal mismatch (C). The results reported in Supplementary Data Table~\ref{Stab:Tm_diff_motifs} are averaged over all base steps (dangling base) and base pair steps (mismatches).}
\label{Sfig:motifs}
\end{figure*}

\paragraph{Non-canonical motifs and duplex stability.} We also quantified the effect of non-canonical motifs on duplex stability. Supplementary Fig.~\ref{Sfig:motifs} depicts the three non-canonical motifs considered in this study: single dangling bases, terminal mismatches, and internal mismatches. For each motif type, melting-temperature differences were averaged over all possible sequence contexts. Specifically, terminal and internal mismatches were averaged over all mismatch identities and all combinations of flanking base pairs, while dangling ends were averaged over all four dangling-base identities and all neighbouring flanking base pairs. 

The resulting values are summarised in Supplementary Table~\ref{Stab:Tm_diff_motifs}. Overall, the agreement between oxDNA3, oxDNA, and SantaLucia's nearest-neighbour model is satisfactory.

\begin{table}[htbp!]
\centering
\begin{tabular}{|c|c|c|c|}
\hline
Motif & \hspace*{0.5cm} oxDNA3 \hspace*{0.5cm} & \hspace*{0.5cm} oxDNA \hspace*{0.5cm} & SantaLucia NN \\
\hline\hline
Dangle  & +1.9 $\pm$ 0.5  & +1.33 & +1.44 \\
\hline 
Terminal mismatch  & +4.3 $\pm$ 0.5  & +3.02 &  +2.71 \\
\hline 
Internal mismatch  & -7.9 $\pm$ 0.3  & -8.81 & -13.99 \\
\hline 
\end{tabular}
\caption{Melting temperature difference of specific non-canonical motifs in K at salt concentration $\rho_s$=0.5 M.}
\label{Stab:Tm_diff_motifs}
\end{table}

\begin{figure*}[htbp!]
\centering
\includegraphics[width=0.995\textwidth]{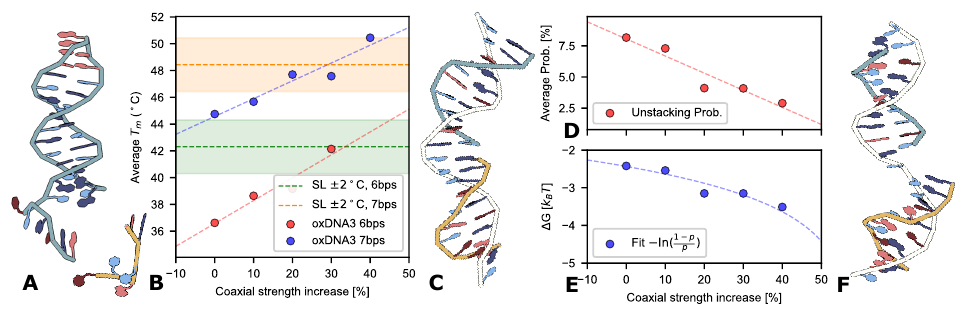}
\caption{(A) Snapshot of a nicked hairpin. (B) Melting temperature of 6- and 7-bp detachable strands located at the base of hairpins, as in (A), as a function of the coaxial-stacking strength. $\rho_s=0.5$ M. (C) Snapshot of a nicked duplex in the coaxially stacked state. (D,E) Coaxial-stacking propensity, quantified from the stacking state of the base-pair step complementary to the nick. (D) Probability that this step is unstacked as a function of the coaxial-stacking strength. (E) Free-energy difference between the stacked and unstacked states, $\rho_s=0.15$ M, $T=37 C^\circ$. (F) Snapshot of a nicked duplex in the coaxially unstacked state. SL, Santa Lucia; Prob., probability.}
\label{Sfig:coaxial_prop}
\end{figure*}

\paragraph{Parameterisation of the coaxial stacking strength.} The coaxial stacking strength in oxDNA3 has been increased by 23\% compared to oxDNA2. Supplementary Fig.~\ref{Sfig:coaxial_prop} explains the reasoning behind this decision.
We determined the melting temperature of 6 and 7 bp long ssDNA strands attached to the base of a hairpin, which is sketched in Supplementary Fig.~\ref{Sfig:coaxial_prop} A.
Upon varying the average coaxial stacking strength $\bar{k}_\mathrm{coax}$, we obtain a more or less linear change in the observed melting temperature. This is shown in Supplementary Fig.~\ref{Sfig:coaxial_prop} B. Also shown are the predictions of SantaLucia's nearest-neighbour model with a $\pm$2 K uncertainty region. For our chosen relative increase of the coaxial stacking strength of 23\% with respect to oxDNA2, we obtain a very good match with the predicted values of SantaLucia's model.

We also estimated the average coaxial stacking propensity, obtained by simulating a nicked dsDNA duplex and calculating the coaxial stacking energy between the two nucleotides opposite of the nick on the other strand. The nucleotides were considered to be coaxially stacked when the coaxial stacking energy was 20\% of its minimum value or lower.
Supplementary Fig.~\ref{Sfig:coaxial_prop} C and F display sketches of the stacked and unstacked conformation.  
The stacking propensity versus the increase in coaxial stacking strength with respect to oxDNA2 is expressed as probability to be unstacked in Supplementary Fig.~\ref{Sfig:coaxial_prop} D and relative free energies of coaxial stacking $\Delta G$ in Supplementary Fig.~\ref{Sfig:coaxial_prop} E.


\paragraph{Melting temperature distributions.} The distribution of the predicted melting temperatures of all dsDNA 8-mers in the SantaLucia nearest-neighbour model is depicted in Supplementary Fig.~\ref{Sfig:Tm_8mers}. The most common melting temperatures are found within a relatively narrow interval of 20$^\circ$ K. To prevent a bias in the thermodynamic training towards these most common melting temperatures, we grouped the sequences according to their melting temperature into 10 bins and selected an equal number of sequences from each bin.

\begin{figure}[htbp!]
\centering
\includegraphics[width=0.35\textwidth]{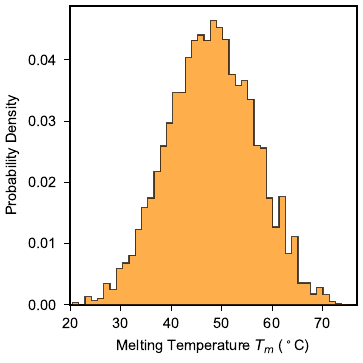}
\caption{Histogram of the melting temperature $T_m$ for all $4^8$ dsDNA 8-mers (not accounting for symmetries) at a total strand concentration of 6.72$\times$10$^{-4}$ M and salt concentration $\rho_s$=0.5 M.}
\label{Sfig:Tm_8mers}
\end{figure}







\end{document}